\documentclass[twocolumn, prx, superscriptaddress,notitlepage]{revtex4-2}
\usepackage{graphicx}
\usepackage{dcolumn}
\usepackage{bm}
\usepackage[usenames,dvipsnames]{color}
\usepackage[most]{tcolorbox}
\usepackage{multirow}
\usepackage{gensymb}
\usepackage[normalem]{ulem}
\usepackage{CJK}
\usepackage{tablefootnote}
\usepackage{footnote}
\usepackage[para]{footmisc}
\usepackage{comment}
\usepackage[colorlinks, linkcolor=blue,anchorcolor=blue,citecolor=blue,urlcolor=blue]{hyperref}
\usepackage{pifont}
\usepackage{physics}
\usepackage{natbib}
\usepackage{mathtools}
\usepackage{amsmath}
\usepackage{amsfonts}
\usepackage{amssymb}
\usepackage{amsthm}

\usepackage{algorithm}
\usepackage{algpseudocode}
\usepackage{qcircuit}

\usepackage{booktabs}
\usepackage{colortbl}
\usepackage{pgffor}
\usepackage{eso-pic}
\usepackage{pdfpages}
\makeatletter
\AtBeginDocument{\let\LS@rot\@undefined}
\makeatother

\graphicspath{{figures/}}

\newenvironment{leftabstract}{\par\noindent\bfseries\boldmath\ignorespaces}{\par\medskip}

\begin{document}

\title{\textbf{Imaging two-dimensional magnetic fields by reversing quantum scrambling}}

\author{Changhao Li}
\email{changhaoli96@gmail.com}
\affiliation{Unitary Foundation, San Francisco, CA, USA}
\author{Eliott Rosenberg}
\affiliation{Google Quantum AI, Santa Barbara, CA, USA}
\author{Ryan Byrne}
\affiliation{Google Quantum AI, Santa Barbara, CA, USA}
\author{Adrian Tan}
\affiliation{Google Quantum AI, Santa Barbara, CA, USA}
\author{William J. Zeng}
\affiliation{Unitary Foundation, San Francisco, CA, USA}
\author{Pedram Roushan}
\email{pedramr@google.com}
\affiliation{Google Quantum AI, Santa Barbara, CA, USA}

\maketitle

\begin{leftabstract}
\normalfont
\textbf{In quantum sensing, reversing unitary dynamics can retrieve scrambled information and enhance sensitivity, yet spatial imaging in dense arrays faces a competition: longer evolution improves precision while interactions spread local signals across a growing nonlocal region. Here, we implement a global echo on a superconducting qubit grid without suppressing interactions. While a local echo restricts retrieved information to a size-independent bound, our global echo extracts a uniform-field quantum Fisher information that scales quadratically with time and linearly with qubit number, reaching approximately 90\% of the non-interacting limit. To illustrate its sensing utility, we reconstruct several magnetic field patterns across a 49-qubit array. Our results demonstrate that controlled time reversal can turn chaotic many-body scrambling into an active protocol for high-resolution spatial sensing.}

\end{leftabstract}

The time evolution of a physical system can encode information about the spatial structure of its environment. As a familiar example, spin precession reveals the local magnetic field~\cite{degen2017quantum}. This relationship forms the basis of nuclear magnetic resonance (NMR) and of imaging techniques ranging from magnetic resonance imaging (MRI) to nanoscale diamond magnetometry~\cite{arai2015fourier,casola2018probing}. In these methods, applied field gradients can map position onto precession frequency, while spin echoes refocus unwanted dephasing. Higher sensitivity and resolution, however, demand packing spins more densely, making interactions between them increasingly important~\cite{zhou2020quantum}. These couplings can rapidly blur individual spin signals and obscure the spatial distribution of the field. Conventional approaches therefore seek to suppress interactions by isolating spins, applying dynamical decoupling pulses~\cite{cory1990time,zhou2020quantum,choi2020robust} or refocusing dipolar interactions with magic-echo sequences in solid-state NMR~\cite{matsui1991solid,hafner1991magic}.

\begin{figure*}
    \centering
    \includegraphics[width=0.98\linewidth]{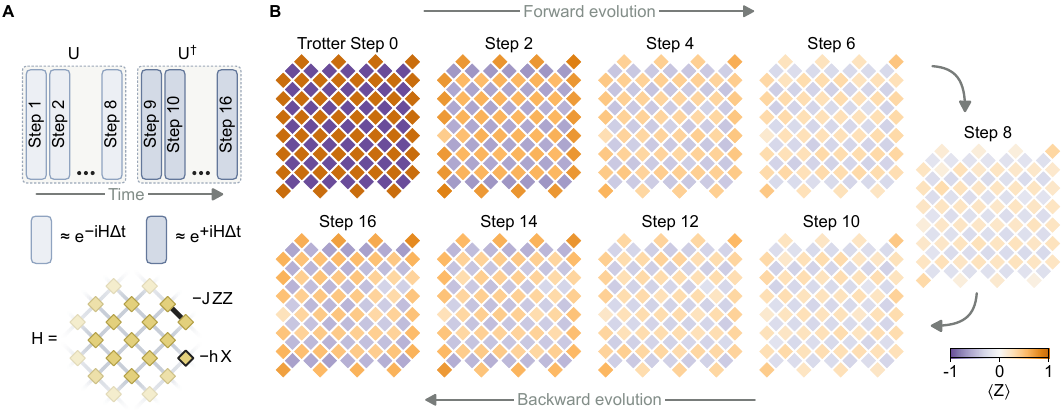}
    \caption{\textbf{Tracking scrambling and unscrambling of a checkerboard image.} 
\textbf{(A)} Schematic of the unitary evolution sequence. 
The forward evolution $U(h)$ and its reversal $U^\dagger(h)$ each comprise eight Trotter steps of duration $\Delta t = 0.2/J$.
\textbf{(B)} Neighboring qubits on a 105-qubit grid are initialized in opposite $Z$ eigenstates ($\langle Z_i\rangle = \pm 1$) and read out individually. Snapshots show $\langle Z_i\rangle$ during forward (upper row) and backward (lower row) evolution,  corrected for state-preparation and readout errors.}
    \label{fig:chessboard}
\end{figure*}

\vspace{1mm}
The time-reversibility of unitary quantum mechanics offers a way out of this challenge. Under coherent evolution, initially local information is not lost but only hidden in non-local, multi-spin correlations through quantum scrambling~\cite{lewisswan2019dynamics}. With sufficient control, reversing the dynamics can in principle retrieve it. We illustrate this quantum reversibility in its simplest form by scrambling and reviving a checkerboard image (Fig.~\ref{fig:chessboard}). Recent works across atomic, NMR, diamond electron-spin, and superconducting platforms used spin squeezing~\cite{bornet2023scalable,eckner2023realizing,franke2023quantum,wu2025spin} or time reversal~\cite{macri2016loschmidt,davis2016approaching,linnemann2016quantum,gaerttner2017measuring,colombo2022time,li2023improving,gao2025signal,li2026correlation,liang2026quantum} to enhance sensitivity. Examples include ``butterfly metrology'' for collective rotations~\cite{kobrin2024universal,ge2025information,hu2026quantum,bringewatt2026butterfly}, momentum-resolved sensing of correlated magnetic noise~\cite{gao2026nanoscale}, and out-of-time-order correlator (OTOC) probes of interactions and molecular geometry~\cite{schuster2023learning,google_otoc,google2025nmr}. Yet deterministically imaging a continuously acting two-dimensional field without suppressing interactions remains an open challenge.

\vspace{1mm}
To turn many-body time reversal into a spatial imager, we examine two distinct protocols for recovering scrambled field information. In a localized butterfly echo protocol, one can perturb a single spin just before reversal, as in OTOC measurements~\cite{swingle2016measuring,mi2021information,google_otoc}. Through interactions, fields at neighboring sites can influence the dynamics of this spin, allowing the echo to probe field information from multiple sites. In a global echo protocol, one can apply field offsets across the entire sensor array during reversal to probe the overlap between many-body states~\cite{quan2006decay,macri2016loschmidt}. This overlap can reveal field-induced changes in many-body correlations even when individual spin signals remain nearly unchanged. Spatially patterned offsets further enable field imaging analogous to Fourier encoding in MRI~\cite{arai2015fourier}.
The central questions are how the field information recovered by each protocol scales with system size and evolution time, and how interactions affect the precision of resolving fine versus coarse two-dimensional patterns.

\vspace{2mm}
\noindent\textbf{Quantification of coherence and rewindability}
\vspace{2mm}

On a superconducting qubit grid, we implement the two-dimensional transverse-field Ising model governed by the Hamiltonian:

\begin{equation}
H(h) = -J\sum_{\langle i,j\rangle} Z_i Z_j - \sum_i (h_i+\delta_i) X_i ,
\label{eq:H}
\end{equation}
where $X_i$ and $Z_i$ are Pauli operators on qubit $i$, $J$ represents the nearest-neighbor coupling strength, 
and $\delta_i$ is an independently tunable offset to the local transverse field $h_i$. We set a uniform transverse field $h_i=h=3J$ for every $i$ to induce rapid scrambling~\cite{SM} unless otherwise specified. The forward evolution $U(h)$ is programmed as a sequence of discrete Trotter steps containing single-qubit rotations and $ZZ$ coupling layers~\cite{SM}. Applying these Trotter steps in reverse order with inverted rotation angles implements the backward evolution $U^\dagger(h)$, which effectively drives the qubits backward in time (Fig.~\ref{fig:chessboard}A). To visualize the reversibility of coherent dynamics, we encode a checkerboard image of spins by preparing neighboring qubits in opposite $Z$ eigenstates and record the expectation value $\langle Z_i\rangle$ of all qubits frame-by-frame (Fig.~\ref{fig:chessboard}B). During forward evolution, image contrast rapidly decays as interactions generate entanglement and redistribute the initially local information into multi-qubit correlations. Upon reversing the dynamics, we observe a progressive revival of the image, recovering approximately half of its initial contrast at the end of the sequence~\cite{SM}. This coherent restoration demonstrates that the scrambled pattern is not lost but remains preserved within global correlations across the full processor. 

\begin{figure*}
    \centering
    \includegraphics[width=0.98\textwidth]{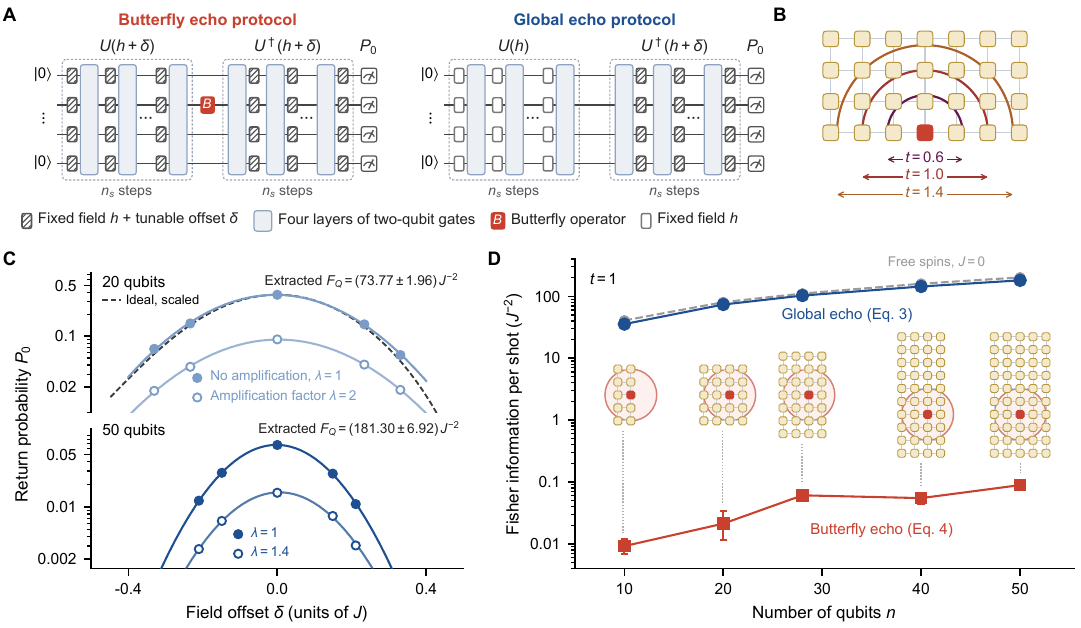}
    \caption{\textbf{Probing local field information with two echo protocols.} \textbf{(A)} Echo protocol circuits. Dashed frames enclose $n_s$ Trotter steps for each evolution $U$ and $U^\dagger$, each comprising a layer of single-qubit $X$ rotations with uniform $h$ and a gray block of two-qubit coupling gates. The red box $B$ denotes the single-qubit rotation in the butterfly echo. Final measurements yield the return probability $P_0$ to $|0\rangle^{\otimes n}$. 
    \textbf{(B)} Schematic of the light cone growth from the butterfly site (red), with arcs showing estimated wavefronts at $t = 0.6$, $1.0$, and $1.4$ in units of $1/J$. 
    \textbf{(C)} Return probability $P_0(\delta)$ for 20 and 50 qubits at $t=1$ with two noise amplification factors $\lambda$ (filled and open symbols, Methods). Solid curves are quadratic fits to $\ln P_0$ yielding $\hat\chi(\lambda)$; the dashed curve is the rescaled exact noiseless result. Error bars are smaller than markers.
   \textbf{(D)} Fisher information per shot at $t=1$ (Methods).
   Blue circles show the global echo estimate $4\hat\chi_F$ obtained by ZNE and red squares show the butterfly echo estimates. The dashed gray line connects the measured $J=0$ calibration points; insets mark the butterfly sites and light cones of radius $v_Bt$. Error bars indicate bootstrap standard deviations over randomized instances.
    }
    \label{fig:protocol}
\end{figure*}

\begin{figure*}
    \centering
    \includegraphics[width=0.96\textwidth]{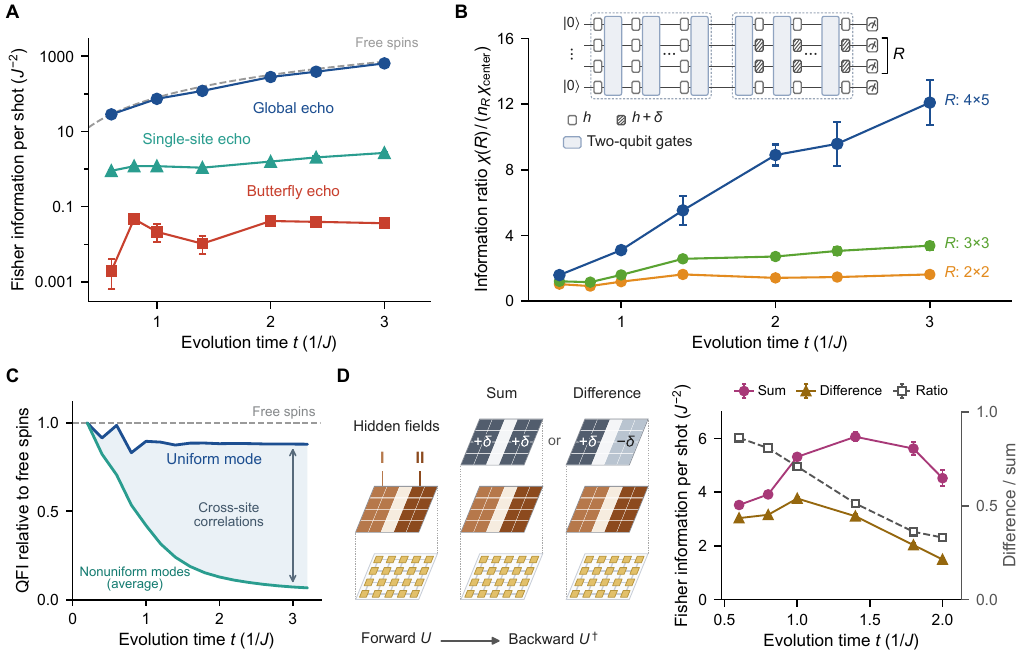}
    \caption{\textbf{Relocation of field information into collective correlations.} \textbf{(A)} Fisher information per shot versus evolution time for the free-spin reference (dashed), global echo (ZNE applied), single-site echo and butterfly echo (Methods).
    \textbf{(B)} Regional echo circuit (inset) and measured curvature $\chi(R)$ per qubit in region $R$ normalized by the single-site curvature at the center ($\lambda=1$ for $2\times2$ and $3\times3$, ZNE for the whole $4\times5$ grid). 
    \textbf{(C)} QFI relative to the free-spin value for the uniform field (blue) and averaged over 19 mutually orthogonal field patterns  (teal) simulated from noiseless circuits. The shaded gap equals $\sum_{i\ne j}g_{ij}/(19t^2)$. 
    \textbf{(D)} Blind estimation of two static fields acting on blocks I and II throughout the echo. During backward evolution, we apply probe offsets of equal (opposite) signs to estimate the sum (difference) of the two fields. The measured sweeps yield the Fisher information per shot for the sum and difference (left axis) and their ratio (difference over sum, right axis).
    All panels use the 20-qubit grid. Error bars indicate bootstrap standard deviations over randomized instances.}
    \label{fig:relocation}
\end{figure*}

\vspace{2mm}
\noindent\textbf{Measuring a field with many-body echoes}
\vspace{2mm}

The revival in Fig.~\ref{fig:chessboard} would be suppressed whenever the backward evolution fails to match the forward one, such as when a field is left unreversed. We turn this sensitivity into a measurement of the transverse field to be detected, $h$, which we estimate from the $n$-qubit state $|\psi(h)\rangle = U(h)|0\rangle^{\otimes n}$. Whereas time-reversal protocols commonly amplify a pulsed external signal~\cite{davis2016approaching,linnemann2016quantum,colombo2022time,li2023improving,gao2025signal,kobrin2024universal,ge2025information,hu2026quantum}, we detect a field acting throughout the many-body evolution, a task that can be viewed as Hamiltonian learning~\cite{wiebe2014hamiltonian,huang2023learning,haah2024learning,dutkiewicz2024advantage,hu2025ansatzfree,joshi2023trapped_ion_300} or, for site-dependent fields, spatial imaging.
A successful protocol must be highly sensitive to small variations in $h$, which we quantify using the Fisher information $F$~\cite{braunstein1994statistical,giovannetti2006quantum}.
Specifically, $F$ reveals how strongly the outcome probabilities depend on $h$, thus giving the information gained per shot.
The quantum Fisher information (QFI) $F_Q$ is the maximum Fisher information over all measurements on $|\psi(h)\rangle$. For an unbiased estimator of $h$ from $N$ independent repetitions of the experiment (shots), the standard deviation $\Delta h$ satisfies
\begin{equation} 
\Delta h \geq 1/\sqrt{NF} \geq 1/\sqrt{NF_Q}. 
\label{eq:precision_bound}
\end{equation}
Without couplings the qubits precess independently, giving us the free-spin reference $F_Q = 4nt^2$ after evolution time $t$ in units of $1/J$.

\vspace{1mm}
Next we introduce gate sequences associated with two echo protocols. 
The Trotter steps of the evolution form a first-order product formula~\cite{lloyd1996universal,Childs2021} with step size $\Delta t=0.2/J$. Each of the $n_s=t/\Delta t$ steps consists of single-qubit rotations $\exp(ih\Delta t\,X_i)$ followed by up to four layers of two-qubit coupling gates $\exp(iJ\Delta t\,Z_iZ_j)$ (Fig.~\ref{fig:protocol}A).
With the couplings present, the field information imprinted on a qubit spreads over a light cone of radius $v_Bt$, with butterfly velocity  $v_B \approx 2$ sites per unit time ~\cite{LiebRobinson1972,roberts2016lieb} (Fig.~\ref{fig:protocol}B), and a local readout of the forward state captures only a small fraction~\cite{SM}.
To recover the information, we compare two echo protocols that reverse the full dynamics and measure the return probability $P_0$ to the initial state $|0\rangle^{\otimes n}$. 
The butterfly echo protocol implements $U^\dagger(h+\delta)\,B\,U(h+\delta)$, where $\delta$ is a uniform probe field and $B$ rotates a single qubit, the butterfly site, as in protocols that extract Hamiltonian information from OTOCs~\cite{schuster2023learning,google_otoc}. The global echo protocol implements the Loschmidt echo sequence $U^\dagger(h+\delta)\,U(h)$~\cite{quan2006decay}, with the probe field $\delta$ applied to all qubits during the backward evolution only. Related protocols have also been considered in Hamiltonian learning~\cite{wiebe2014hamiltonian,dutkiewicz2024advantage} and in NMR and theoretical studies of echo decay~\cite{sanchez2020perturbation,dominguez2021decoherence,schuster2023operator}.

\vspace{1mm}
The return probability of the global echo protocol is the overlap of two states that evolved at fields differing by $\delta$,
\begin{equation}
P_0(\delta) = |\langle\psi(h+\delta)|\psi(h)\rangle|^2 \simeq 1 - \chi_F\,\delta^2, \quad \chi_F = F_Q/4.
\label{eq:P0}
\end{equation}
The faster this overlap decays with $\delta$, the more precisely $h$ can be determined, and the curvature $\chi_F$, the fidelity susceptibility, gives us $F_Q/4$~\cite{gu2010fidelity,zanardi2006ground,you2007fidelity,zanardi2008quantum}. The protocol thus measures the QFI of the forward-evolved state $|\psi(h)\rangle$.
Figure~\ref{fig:protocol}C shows $P_0(\delta)$ measured on 20 and 50 qubits with forward evolution time $t = 1$ ($n_s = 5$). We extract $\hat\chi_F$ from quadratic fits to $\ln P_0$ and mitigate noise-induced curvature loss via zero-noise extrapolation ~\cite{temme2017error,li2017efficient,giurgica2020digital} (ZNE, Methods).

\vspace{1mm}
Figure~\ref{fig:protocol}D compares the two echo protocols at $t = 1$ through the Fisher information per shot that $P_0$ carries about the field, which for the global echo equals $4\chi_F$ at small offsets (Methods). The global-echo values scale proportionally with $n$ and reach about 90\% of the free-spin value, which we calibrate on the processor by omitting the coupling gates. They agree with noiseless statevector or extrapolated references to within 3\%~\cite{SM}.

\vspace{1mm}
In Fig.~\ref{fig:protocol}D, we also plot the Fisher information about $\delta$ for the butterfly echo protocol, extracted from the binary return outcome via
\begin{equation} 
F_B(\delta) = \frac{[\partial_\delta P_0(\delta)]^2}{P_0(\delta)[1-P_0(\delta)]}.
\label{eq:butterfly_fisher}
\end{equation}
These values are more than three orders of magnitude smaller than those of the global echo at each grid size (other readouts in~\cite{SM}).
The observed low Fisher information can be understood from the limited spread of the single-qubit perturbation $B$, whose evolved form makes $P_0$ sensitive mainly to the field within the butterfly site's light cone.
Consistent with this picture, the butterfly values change when a larger grid adds qubits close to the butterfly site and remain unchanged within their uncertainty from 28 to 40 qubits, for which the added qubits lie beyond the light cone, whereas the global-echo value increases by 40\%. The Lieb-Robinson bound  based on the finite speed of information propagation formalizes this picture~\cite{LiebRobinson1972}. The QFI of the butterfly-echo state is at most $16t^2N_B^2$, where $N_B$ counts the qubits within $n_s$ sites of the butterfly site, the largest distance that the Trotterized circuit lets a perturbation reach~\cite{SM}. At fixed $t$, this bound is independent of $n$ and applies to any measurement of the butterfly-echo state~\cite{SM}. Our comparison thus shows that although a local perturbation can probe field information from multiple sites, only the global echo protocol recovers information proportional to the size of the sensor array. 

\vspace{2mm}
\noindent\textbf{Relocation of field information into correlations}
\vspace{2mm}

The size scaling in Fig.~\ref{fig:protocol}D suggests that scrambling moves field information from individual qubits into correlations between them, a mechanism we study in Fig.~\ref{fig:relocation}. 
Alongside the two echo protocols we introduce a single-site echo probing protocol, in which the offset $\delta$ acts only on the central qubit of the grid during the backward evolution~\cite{SM}. Its curvature $\chi_{\mathrm{center}}$ gives the Fisher information $4\chi_{\mathrm{center}}$ about the field on that qubit alone. In Fig.~\ref{fig:relocation}A the global echo protocol follows the quadratic growth of free spins up to $t = 3$ and retains $0.88 \pm 0.03$ of the free-spin value at $t = 2$. Over the same interval, the single-site echo protocol grows by a factor of three from $0.895 \pm 0.053$ at $t = 0.6$ to $2.68 \pm 0.17$ at $t = 3$, while the butterfly echo shows no significant growth with time.

\vspace{1mm}
The slow growth of the single-site signal reflects a loss of temporal coherence. A qubit accumulates information about its field in proportion to $t^2$ only as long as the operator $X_i$ through which the field acts retains a memory of its own past. The couplings erase this memory quickly within about two time steps~\cite{SM}, after which later contributions add incoherently. We demonstrate that the information that the single-site signal lacks resides in correlations between qubits, as regional echoes show directly (Fig.~\ref{fig:relocation}B). Here, the offset $\delta$ acts on a region $R$ of $n_R$ qubits around the center of the 20-qubit grid, and $\chi(R)$ denotes the curvature of $P_0$. Without entangling gates, $\chi(R)$ would equal $n_R\chi_{\mathrm{center}}$, which we use as a normalization in Fig.~\ref{fig:relocation}B. We observe that the normalized quantity is close to one at the shortest times and grows with both the block size and the evolution time, reaching about 12 for the whole grid at $t = 3$.

\vspace{1mm}
More generally, we consider a spatial probe pattern $\mathbf{c}$ that assigns a field offset $c_i\delta$ to each qubit $i$ during the backward evolution.
To second order in $\delta$, $P_0$ is
\begin{equation}
P_0(\delta) \simeq 1 - \chi(\textbf{c})\,\delta^2, \qquad \chi(\textbf{c}) = \sum_{i,j} c_i\,g_{ij}\,c_j ,
\label{eq:g}
\end{equation}
where $4g_{ij}$ are the QFI matrix elements of the fields on the individual qubits~\cite{liu2020quantum,Chen2022Science} (Methods). Its diagonal elements quantify the sensitivity to the field on individual qubit, while off-diagonal elements describe the correlations between them. The single-site echo protocol measures one diagonal element, $\chi_{\mathrm{center}} = g_{ii}$, while the regional and global echo protocols sum the matrix elements over a region and over the full grid, respectively. The growing ratios in Fig.~\ref{fig:relocation}B thus reflect
the net positive contribution of the off-diagonal elements,
which account for 81\% of $\chi_F$ at $t=2$ in the noiseless circuit.

\begin{figure*}
    \centering
    \includegraphics[width=1\textwidth]{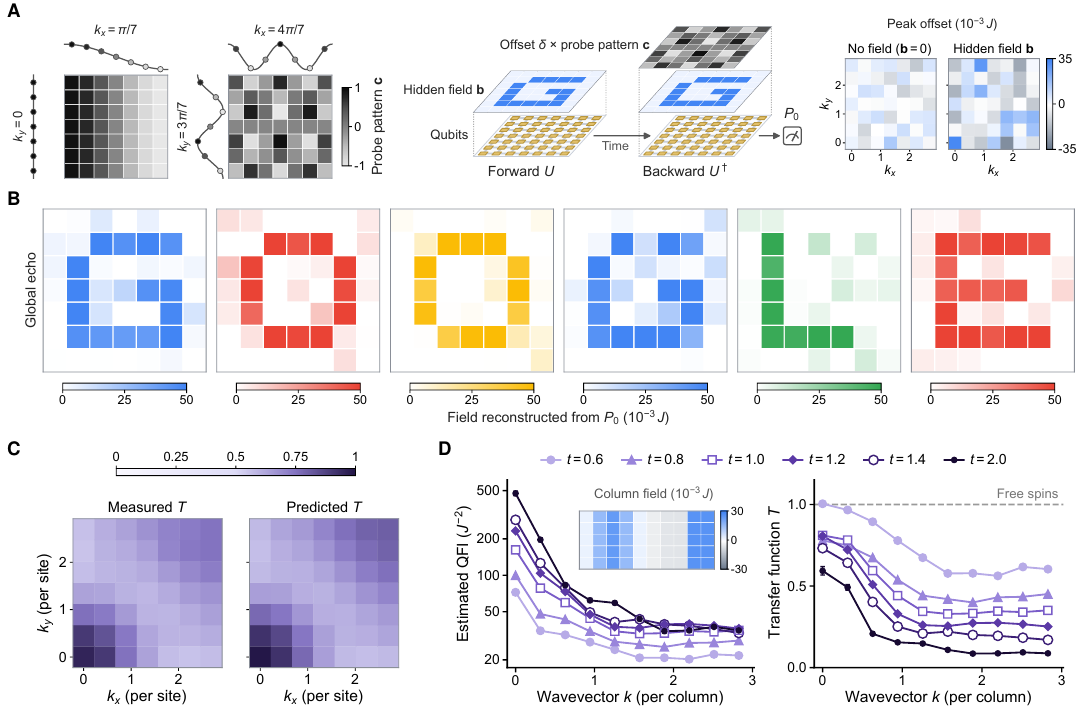}
    \caption{\textbf{Imaging local fields through scrambling.}  
    \textbf{(A)} Field imaging on a 49-qubit grid: two of the 49 cosine probe patterns with wavevector components $k_x$ and $k_y$ (left);
    the hidden field $\mathbf{b}$ acting during both halves of the global echo protocol of Fig.~\ref{fig:protocol}A, with the probe offset $\delta\mathbf{c}$ added during backward evolution (middle);
    and the fitted peak positions of $P_0(\delta)$ without and with the hidden field (right).
    \textbf{(B)}  Letter images reconstructed from the 49 peak shifts at $t=0.6$ with an applied field of $0.05J$ on each letter pixel. \textbf{(C)} Transfer function $T(k_x,k_y)$ at $t=0.6$ averaged over the six measurements in \textbf{(B)}  with the hidden field off and its prediction from $g_{ij}$ (Methods).
    \textbf{(D)} Estimated QFI $4\hat{\chi}(c_k)$ for the probe amplitude $\delta$ (left) and transfer function $T(k)$ (right) versus column wavevector $k$ on a 50-qubit grid at six evolution times ($\lambda=1$). The inset shows the hidden column field. Error bars indicate shot-noise uncertainties.
    }
    \label{fig:imaging}
\end{figure*}

\vspace{1mm}
We further show that the approximate conservation of the total transverse magnetization $\sum_i X_i$ protects the uniform-field information against scrambling. In the frame rotating with the transverse field, the coupling terms that change this total oscillate at frequency $4h$ and average out to leading order~\cite{abanin2017rigorous}, while the remaining exchange terms redistribute magnetization between neighboring qubits and conserve its total. A uniform field couples to this collective quantity and therefore accumulates information coherently, and a simple perturbation in $J/h$ predicts $\chi_F/(nt^2) \approx 0.88$ for the $n=20$ grid at $t = 2$, as measured (Methods). A field on a single qubit couples instead to the local magnetization, which the exchange terms spread across the light cone. 
As shown in Fig.~\ref{fig:relocation}C, the uniform pattern retains most of the free-spin QFI, whereas the 19 patterns orthogonal to it retain a progressively smaller fraction on average. The growing gap between the two curves arises entirely from cross-site correlations.

\vspace{1mm}
The reduced sensitivity to nonuniform patterns suggests that the difference between two fields is harder to estimate than their sum, a prediction we test in a blind experiment (Fig.~\ref{fig:relocation}D). On the 20-qubit grid we define two eight-qubit blocks I and II on opposite sides of the central column. We apply static blind fields $b_{\mathrm{I}}$ and $b_{\mathrm{II}}$ to the respective blocks during both halves of the echo and withhold their values from the analysis. We sweep the backward field offset with equal signs on the two blocks and infer the sum $b_{\mathrm{I}}+b_{\mathrm{II}}$ from the position of the $P_0$ maximum. Reversing the sign on block II gives the difference $b_{\mathrm{I}}-b_{\mathrm{II}}$ (Methods). Averaging over six evolution times, we recover the applied fields of order $3\times10^{-2}J$ to within $10^{-3}J$. 
We further observe that the Fisher information per shot peaks at intermediate times for both sum and difference probes because longer evolution enhances the sensitivity to the fields but also suffers from more noise.
By contrast, the ratio of the Fisher information for the difference to that for the sum decreases monotonically from $0.86$ at $t=0.6$ to $0.33$ at $t=2$ and agrees with the prediction from $g_{ij}$ to within $14\%$. The echo thus recovers both field components with higher precision for the sum. 

\vspace{2mm}
\noindent\textbf{Imaging fields with the global echo protocol}
\vspace{2mm}

We now extend the two-block field sensing to a complete set of patterns and reconstruct an unknown field on each qubit of a 49-qubit grid (Fig.~\ref{fig:imaging}A). The circuit is the global echo protocol of Fig.~\ref{fig:protocol}A with a static field $\textbf{b}$ with spatially hidden components $b_i$ programmed into the rotation angles of both halves and with a probe pattern in the offset $ c_i\delta$ of the backward evolution. 
As in the two-block experiment, the shift of the peak of $P_0(\delta)$ measures a weighted sum of the local fields $b_i$, with weights determined by the probe pattern $\mathbf{c}$ and the matrix $g_{ij}$ (Methods).
We use 49 probe patterns $c_{\mathbf{k}}(x,y) = \cos[k_x(x+\tfrac12)]\cos[k_y(y+\tfrac12)]$ on the qubits at integer coordinates $(x,y)$, where the components $k_x$ and $k_y$ of the wavevector $\mathbf{k}$ each take the seven values $0,\pi/7,\ldots,6\pi/7$.
Figure~\ref{fig:imaging}A (right) shows the measured peak positions in $(k_x,k_y)$ space with the hidden field switched off and on.
The difference between the two gives the peak shifts $\delta^*_{\mathbf{k}}$, whose halves approximate the Fourier coefficients of the field.
We then recover the 49 local fields $b_i$ by solving the 49 linear equations relating them to these shifts (Methods). The probe patterns thus encode spatial information in $P_0$, in analogy with gradient encoding in MRI.
Figure~\ref{fig:imaging}B shows six images reconstructed at $t = 0.6$, each with a field of $0.05J$ on the qubits that form a letter.  With a detection threshold at half the applied field, we successfully identify 77 of the 78 pixels and find no false pixel with an rms residual of $8\times10^{-3}J$.

\vspace{1mm}
To quantify our sensor's sensitivity to spatial variations in the magnetic field, we define the transfer function for each cosine mode $\mathbf{k}$ as
\begin{equation}
    T(\mathbf{k}) = \frac{\chi(c_{\mathbf{k}})}{t^2\sum_i c_{\mathbf{k},i}^2},
    \label{eq:transfer_function}
\end{equation}
where the denominator is the free-spin curvature, which reduces to $nt^2$ for the uniform mode $\mathbf{k}=0$.
$T(\mathbf{k})$ measures the QFI about the amplitude of each mode relative to its free-spin value, and it reduces to $T(\mathbf{k})=1$ for all modes for uncoupled qubits.
We extract $T(\mathbf{k})$ from the curvature of the imaging sweeps with the hidden field off.
The transfer function is a Fisher-information analogue of the modulation transfer function of an optical system, which specifies the contrast transmitted at each spatial frequency~\cite{goodman2017introduction}. On the 49-qubit grid the measured $T(\mathbf{k})$ agrees with the prediction from $g_{ij}$ to within 3\% on average (Fig.~\ref{fig:imaging}C), quantifying the attainable precision for reconstructing each spatial mode.

\vspace{1mm}
We next compare the gains from longer evolution at different spatial wavelengths. On a 50-qubit grid, we image a hidden one-dimensional column pattern at different evolution times using cosine probes that vary along the long axis of the grid (Fig.~\ref{fig:imaging}D, inset). For each wavevector $\textbf{k}$, we estimate the QFI about the probe amplitude $\delta$ from the curvature of the corresponding sweep. We observe that longer evolution initially increases the QFI for all modes (Fig.~\ref{fig:imaging}D, left). From $t=1.2$ to $t=2$, however, the QFI for the uniform mode doubles while the average over the four shortest-wavelength modes remains nearly unchanged.
We explain this difference through the time dependence of the transfer function (Fig.~\ref{fig:imaging}D, right). For a given probe pattern, the QFI is proportional to $t^2T(\textbf{k})$ as shown in equation~\ref{eq:transfer_function}. At large wavevectors, the decrease in $T(\textbf{k})$ nearly cancels the quadratic gain from longer evolution. These trends suggest probing the uniform mode at longer evolution times and the shortest-wavelength modes at intermediate times.

\vspace{1mm}
This wavelength dependence follows from the relocation of information into correlations. For a probe on a single qubit, the response weights $g_{ij}/g_{ii}$ act as a point-spread function whose extent is set by the light cone. A pattern that varies slowly on this scale approaches the uniform pattern, whereas cross-site contributions partially cancel when the field alternates within the light cone. As the light cone grows, this cancellation extends to longer wavelengths. The average $T(\textbf{k})$ over the four shortest-wavelength modes falls from about $0.6$ of the uniform value at $t=0.6$ to $0.15$ at $t=2$. 
Unlike an optical transfer function, which vanishes beyond a cutoff, the response nevertheless remains finite even at the largest wavevectors. Patterns that vary on the spatial scale of one qubit can therefore still be reconstructed, but resolving an individual mode to a given precision would require $1/T(\textbf{k})$ times as many shots as for uncoupled qubits~\cite{SM} in general.
Together, the measured transfer function and echo fidelity guide the choice of evolution time and allocation of shots for the spatial scales of interest.

\vspace{2mm}
\noindent\textbf{Conclusions and outlook}
\vspace{2mm}

In this work, we have shown that rewinding scrambled many-body dynamics recovers field information from correlations among interacting qubits and makes their array an imaging sensor. The protocol assumes only that the many-body evolution can be reversed and that field offsets can be applied with a chosen spatial pattern.
In dense ensembles of atoms or solid-state spins~\cite{gao2025signal,gao2026nanoscale}, it can therefore image external fields without suppressing the interactions between the spins. 
In analog quantum simulators~\cite{geier2024time}, it could also map stray fields and probe transport and conservation laws through the transfer function. Furthermore, observables beyond the return probability can provide a signal scalable for larger arrays. Future experiments could leverage interaction-induced entanglement~\cite{colombo2022time,li2023improving} to improve sensitivity to selected field patterns beyond that of free spins.

\section*{Methods}
\textbf{Model and echo protocols.} The implemented circuit approximates the evolution under the Hamiltonian of equation~(\ref{eq:H}) with $h = 3J$ to first order in the step $\Delta t$. A forward step begins with a rotation of each qubit by $-2h\Delta t = -1.2$~rad about the $x$-axis. The two-qubit gates follow in four layers, each acting on disjoint pairs of neighboring qubits, and each gate is a controlled-phase gate of angle $4J\Delta t = 0.8$~rad combined with single-qubit $Z$ rotations. The 10-qubit grid has two rows and needs three such layers. The backward evolution $U^\dagger(h)$ applies the inverse layers in reverse order.
For the frames of Fig.~\ref{fig:chessboard}, we write the image by flipping the qubits of one sublattice to $|1\rangle$. Before the readout we rotate each qubit about the $x$-axis by the angle that undoes the precession about the field accumulated over the steps that have not yet been reversed, so that without couplings and noise each frame would display the written image. The contrast of a frame is the average of $(-1)^{x_i+y_i}\langle Z_i\rangle$ over the qubits, where $(x_i,y_i)$ are the integer coordinates of qubit $i$ and $(-1)^{x_i+y_i}$ is the value written on it. We correct the expectation values for state-preparation and measurement errors~\cite{SM}.

The echo protocols prepare $|0\rangle^{\otimes n}$, apply a forward and a backward evolution and record the return probability $P_0$. In the global echo protocol the sequence is $U^\dagger(h+\delta)\,U(h)$ and its return probability follows equation~(\ref{eq:P0}) to leading order in $\delta$. The Fisher information about $\delta$ carried by the binary outcome of a shot, return or no return, is $F = (\partial_\delta P_0)^2/[P_0(1-P_0)]$. In the absence of noise, the limit of $F$ as $\delta \to 0$ is $4\chi_F$, the quantum Fisher information $F_Q$ of $|\psi(h)\rangle$ about $h$. The single-site and regional echo protocols add the offset on one qubit or on a block $R$ of qubits only with curvature of return probability being $\chi(R)$, and $F$ approaches $4\chi(R)$ in this limit. 

In the butterfly echo protocol the sequence is $U^\dagger(h+\delta)\,B\,U(h+\delta)$, where $B = e^{-i\phi_BX/2}$ with $\phi_B = 5\pi/6$ acts on the butterfly site. 
Since both halves use $h+\delta$, we have $\partial_\delta P_0 = \partial_h P_0$. To cancel common attenuation, we divide the measured $P_0$ by the return probability of a null circuit without $B$.
A quadratic fit to this ratio at seven offsets with $|\delta| \le 0.4J$ yields the relative slope $s$. We then report $s^2p/(1-p)$ as a finite-sweep estimate of the Fisher information per shot, with $p=P_0(0)$ from the noiseless circuit. The local readout protocol measures the qubits in the $X$, $Y$ and $Z$ bases after the forward evolution alone. For the noiseless global echo, the return measurement is optimal as $\delta \to 0$. At the finite offsets of a sweep, the Hamming weight of the measured bitstrings recovers more of the Fisher information of the state, increasingly so as the echo fidelity falls~\cite{SM}.

\textbf{Device calibration and circuit compilation.} 
We perform the experiments on a Willow processor comprising 105 frequency-tunable superconducting transmon qubits arranged on a square lattice with 182 tunable couplers connecting nearest neighbors~\cite{google_willow_qec}. Single-qubit gates are implemented using calibrated microwave pulses for rotations in the $xy$ plane and virtual $Z$ rotations. For the two-qubit interactions, we use native controlled-phase gates calibrated at target angles of $\pm 0.8$~rad. 

To suppress the coherent accumulation of gate errors along an echo circuit, we use randomized compiling. Each circuit is executed as a set of randomized instances with an identical ideal unitary. In an instance, random Pauli gates are applied to the qubits before the two-qubit layers of each step and are propagated through these layers, which reverses the sign of the controlled-phase angle on a random subset of the gates and adds single-qubit $Z$ rotations. Consecutive single-qubit gates are then merged into one gate per qubit. Between 8 and 50 instances are used for each circuit~\cite{SM}, and no dynamical decoupling is applied. During acquisition, the settings that enter one fit or one ratio are interleaved in time to reduce the effect of slow drifts of the processor.

\textbf{Curvature estimation and zero-noise extrapolation.} For the global echo protocol and for the probe patterns of the imaging experiments, we measure $P_0$ at five offsets placed symmetrically about $\delta = 0$, chosen such that $P_0$ falls to about 0.45 and 0.2 of its maximum at the inner and outer pairs. A sixth setting at a large offset, where the echo signal has decayed, records a constant background that we subtract. We pool the counts of the randomized instances and fit a parabola in $\delta$ to $\ln P_0$ by weighted least squares with binomial weights. The fit has three free parameters. The coefficient of $\delta^2$ yields the curvature $\hat\chi$, the position of the maximum is left free, and the constant absorbs the overall loss of return probability caused by gate errors. Applied to the noiseless curves of the global echo protocol, this estimator reproduces $\chi_F$ to within 2\%. A joint fit in which each randomized instance has its own position of the maximum serves as a check~\cite{SM}.  For the single-site and regional echo protocols, we extract the curvature by fitting the measured return probabilities to the noiseless curves of the corresponding circuits~\cite{SM}. We calibrate the free-spin reference by repeating the global echo without two-qubit gates.

Gate errors lower the fitted curvature in addition to the level of $P_0$. We correct this attenuation by zero-noise extrapolation~\cite{temme2017error,li2017efficient}, with the noise amplified by folding layers of the circuit~\cite{giurgica2020digital}. A folded layer $L$ is replaced by the sequence $LL^\dagger L$, which leaves the ideal unitary unchanged while its gates are executed three times. 
We fold a fraction $f$ of the occurrences of each layer in the circuit, which multiplies the number of two-qubit gates by a factor $\lambda=1+2f$~\cite{SM}.
We determine the curvature at $\lambda = 1$ and at a second value $\lambda_2$ and extrapolate linearly to zero noise, $\hat\chi_F = [\lambda_2\hat\chi(1) - \hat\chi(\lambda_2)]/(\lambda_2 - 1)$~\cite{SM}. 
We apply the extrapolation to the global-echo values of Figs.~\ref{fig:protocol}D and~\ref{fig:relocation}A and to the whole-grid ratio of Fig.~\ref{fig:relocation}B. All other quantities are reported at $\lambda = 1$ without extrapolation, as stated in the figure captions. Error bars are standard deviations over a bootstrap in which the randomized instances are resampled with replacement and each estimate is recomputed from the pooled counts.

\textbf{Numerical references.} Reference values for the noiseless circuits are obtained from exact statevector simulations for grids of up to 28 qubits. For the 40- and 50-qubit grids at $t = 1$ we use the locality of the dynamics. Extending a grid by one column changes $\chi_F$ by an increment that converges once the grid exceeds the size of the light cone, and we add this increment for each further column to the exact value of the longest simulated grid with an equal number of rows. Applied to the 28-qubit grid, this construction reproduces the exact value to within 0.1\%. The butterfly-echo references on these two grids are constructed in an analogous way~\cite{SM}. Values for continuous-time evolution are obtained by Richardson extrapolation in the step size or direct matrix-exponential propagation.

On the 49-qubit grid at $t=0.6$ in Fig.~\ref{fig:imaging}, each matrix element $g_{ij}$ depends only on the local environments within two bonds of either qubit (Proposition 3 in~\cite{SM}). We therefore construct the 49-qubit matrix from the exact matrix of a 25-qubit grid by matching these local environments.
The column-resolved matrix of the 50-qubit grid is constructed in a similar way from exact grids of up to 25 qubits. The accuracy of this construction decreases with $t$ as the light cone approaches the size of the exact grids, and its references are qualitative for $t \ge 1.4$~\cite{SM}. The butterfly velocity $v_B \approx 2$ sites per unit time is obtained from the spreading of a single-qubit perturbation in the exact simulation of the 20-qubit grid~\cite{SM}.

\textbf{Light-cone bound and conservation law.} The butterfly echo protocol prepares the state $|\psi_B\rangle = U^\dagger BU|0\rangle^{\otimes n}$, and the Fisher information of any measurement on it is bounded by its quantum Fisher information $F_Q[\psi_B]$. 
We obtain $F_Q[\psi_B] \le 16t^2N_B^2$ (Theorem 1 in~\cite{SM}), where $N_B$ is the number of qubits within $n_s$ (number of Trotter steps) sites of the butterfly site, at most $2n_s^2 + 2n_s + 1$ on a square grid of any size. For continuous-time evolution the Lieb--Robinson bound~\cite{LiebRobinson1972} yields the corresponding statement, with exponentially small contributions from outside the light cone.

We next explain details on why the global echo protocol retains most of the free-spin QFI about a uniform field despite scrambling.
For local fields $h_i$ that differ between qubits, we define $\partial U/\partial h_i = iG_iU$, and the return probability for offsets $c_i \delta $ takes the form of equation~(\ref{eq:g}) with $g_{ij} = \tfrac12\langle\{G_i,G_j\}\rangle - \langle G_i\rangle\langle G_j\rangle$ evaluated in $|\psi(h)\rangle$. The matrix $4g_{ij}$ is the quantum Fisher information matrix of the fields $h_i$~\cite{liu2020quantum}. 
For the uniform pattern, the generator $G=\sum_i G_i$ sums the total transverse magnetization $M=\sum_i X_i$ over the evolution steps, and $\chi_F=\sum_{i,j}g_{ij}=\mathrm{Var}(G)$. If $M$ were conserved, $G = tM$ and $\chi_F = t^2\,\mathrm{Var}(M) = nt^2$, the free-spin value, so that $\chi_F/(nt^2)$ quantifies the conservation of $M$. In the frame rotating with the field, the couplings separate into an exchange term that conserves $M$ and a term that changes $M$ by flipping pairs of neighboring spins, which oscillates at frequency $4h$. Eliminating the latter by a Schrieffer--Wolff transformation to second order in $J/h$ gives, for continuous-time evolution and averaged over this oscillation, $\chi_F/(nt^2) = 1 - (J/h)^2\kappa(t)$, where the coefficient $\kappa(t)$ is of order one and depends on the connectivity of the grid and on the exchange dynamics~\cite{SM}. For the 20-qubit grid at $t = 2$ this expression gives 0.879, compared with 0.880 for the exact continuous-time evolution and 0.883 for the circuit.

\textbf{Blind recovery and imaging analysis.} An external static field $b_i$ adds to $h$ during the forward half and, since it is not reversed, subtracts from it during the backward half. We emulate such a field by running the forward half at $h + b_i$ and the backward half at $h - b_i + c_i \delta $. To second order in the mismatch $c_i\delta  - 2b_i$ between the halves, $P_0 = 1 - \sum_{i,j}( c_i\delta - 2b_i)\,g_{ij}\,( c_j\delta - 2b_j)$, which is maximal at $\delta^* = 2\sum_{i,j}c_ig_{ij}b_j/\sum_{i,j}c_ig_{ij}c_j$. In the two-block experiment, $b_{\mathrm{I}}$ and $b_{\mathrm{II}}$ act on the two outer pairs of columns of the 20-qubit grid. 
We programmed the two fields with magnitudes between $0.02J$ and $0.05J$ and held them fixed across all six evolution times. We withheld the programmed values from the analysis until the field estimates had been recorded.
By the mirror symmetry of the grid, $\delta^* = b_{\mathrm{I}} + b_{\mathrm{II}}$ for a probe with equal signs on the two blocks and $\delta^* = b_{\mathrm{I}} - b_{\mathrm{II}}$ for opposite signs. We take $\delta^*$ from the parabolic fit at $\lambda = 1$ and correct it for the deviation of the curve from a parabola, calibrated on noiseless curves with known fields. 
We extract the Fisher information per shot about the field sum and difference from the measured return-probability sweeps using the calibrated response of the peak positions~\cite{SM}. We compare their ratio (difference over sum) with the ratio of the noiseless curvatures calculated from $g_{ij}$.

For imaging in Fig.~\ref{fig:imaging}, the probes are the cosine patterns $c_{\mathbf{k}}(x,y) = \cos[k_x(x+\tfrac12)]\cos[k_y(y+\tfrac12)]$ on a grid of $L_x \times L_y$ qubits with integer coordinates $(x,y)$, where $k_x$ takes the values $0, \pi/L_x, \ldots, (L_x-1)\pi/L_x$ and $k_y$ the values $0, \pi/L_y, \ldots, (L_y-1)\pi/L_y$. On the 50-qubit grid shown in Fig.~\ref{fig:imaging}D the patterns vary along the long axis only. If the patterns diagonalize $g_{ij}$, as they do for uncoupled qubits, $\delta^*_{\mathbf{k}}/2$ is the coefficient of the field along $c_{\mathbf{k}}$, and we reconstruct the image as $\hat b(x,y) = \tfrac12\sum_{\mathbf{k}}\delta^*_{\mathbf{k}}c_{\mathbf{k}}(x,y)$. The cosine patterns diagonalize $g_{ij}$ only approximately, and the fitted maximum of a sweep is displaced between randomized instances and by the deviation of the curve from a parabola. For the letters on the 49-qubit grid, we therefore fit each randomized instance separately. We obtain $\delta^*_{\mathbf{k}}$ for each pattern by averaging the eight paired differences between field-on and field-off peak positions. We then solve the linear system relating these shifts to the field using the constructed $g_{ij}$ to account for cross terms between patterns~\cite{SM}. We obtain the transfer functions in Fig.~\ref{fig:imaging}C and D from the fitted curvatures at $\lambda=1$ using equation~(\ref{eq:transfer_function}). For Fig.~\ref{fig:imaging}C, we average the 48 field-off curvatures per pattern.

\section*{Acknowledgments}
We thank Lev Ioffe and Takahiro Tsunoda for helpful discussions and insightful comments on the manuscript.
The hardware data presented in this work were taken remotely on a 105-qubit Willow processor, with access provided via Google's Quantum Engine through the Willow Early Access Program. We thank the Google Quantum AI team for providing the quantum systems and support that enabled these results. The views expressed in this work are solely those of the authors and do not reflect the policy of Google or the Google Quantum AI team.

\bibliography{main}

\onecolumngrid
\clearpage
\newcommand{\SIaddlinks}[1]{%
  \AddToShipoutPictureFG*{\AtPageLowerLeft{\csname SIlinks#1\endcsname}}%
}
\newcommand{\SIpage}[2]{\expandafter\def\csname SIlinks#1\endcsname{#2}}
\newcommand{\SItarget}[3]{%
  \put(#1bp,#2bp){\pdfdest name{SI.#3} xyz}%
}
\newcommand{\SIrect}[6]{%
  \put(#1bp,#2bp){%
    \pdfannot width #3bp height #4bp depth 0bp
      {/Subtype /Link /Border [0 0 0] /H /I /C [#5] /A <<#6>>}%
  }%
}
\newcommand{\SIgoto}[6]{%
  \SIrect{#1}{#2}{#3}{#4}{#5}{/S /GoTo /D (SI.#6)}%
}
\newcommand{\SIurl}[5]{%
  \SIrect{#1}{#2}{#3}{#4}{0 1 1}{/Type /Action /S /URI /URI (\pdfescapestring{#5})}%
}

\edef\SIpdfhash{\pdfmdfivesum file {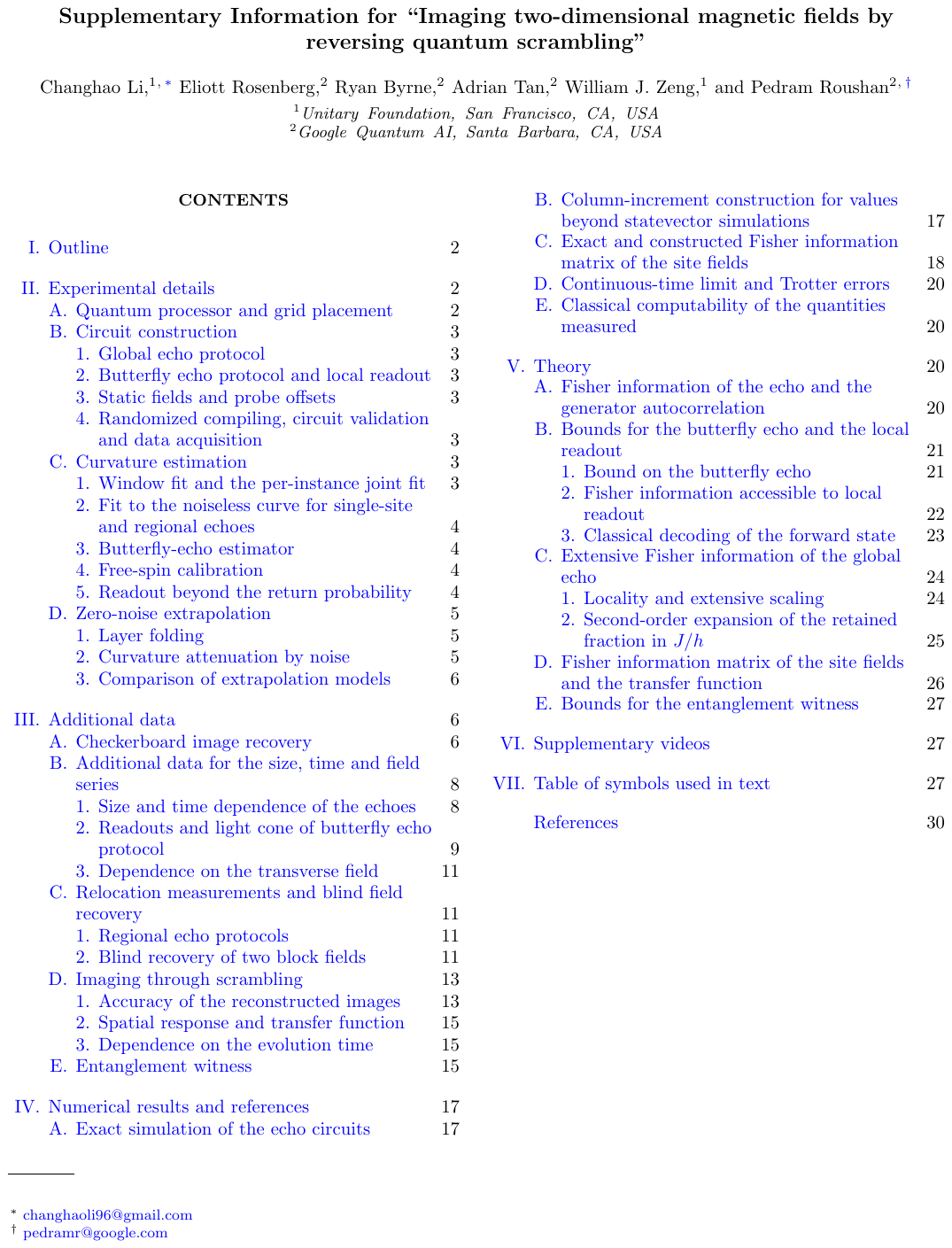}}
\def\SIlinkhash{5D3CDBA3D66BAAA15341DF38D5475885}
\ifnum\pdfstrcmp{\SIpdfhash}{\SIlinkhash}=0\relax
\SIpage{1}{%
  \SItarget{54}{91.048}{frontmatter.1}%
  \SItarget{54}{81.245}{frontmatter.2}%
  \SIgoto{138.135}{689.171}{6.460}{12.387}{1 0 0}{frontmatter.1}%
  \SIgoto{539.474}{689.171}{6.032}{12.387}{1 0 0}{frontmatter.2}%
  \SIgoto{53.004}{604.112}{56.842}{8.911}{1 0 0}{section*.3}%
  \SIgoto{53.004}{580.066}{114.349}{10.848}{1 0 0}{section*.4}%
  \SIgoto{75.198}{568.264}{188.903}{10.848}{1 0 0}{section*.5}%
  \SIgoto{75.198}{558.4}{104.415}{8.8}{1 0 0}{section*.6}%
  \SIgoto{90.059}{544.661}{104.539}{10.848}{1 0 0}{section*.7}%
  \SIgoto{90.059}{532.859}{194.604}{10.848}{1 0 0}{section*.8}%
  \SIgoto{90.059}{521.057}{142.826}{10.849}{1 0 0}{section*.9}%
  \SIgoto{90.059}{509.256}{210.018}{10.848}{1 0 0}{section*.10}%
  \SIgoto{53.004}{497.799}{140.169}{10.848}{1 0 0}{section*.10}%
  \SIgoto{75.198}{487.934}{109.673}{8.800}{1 0 0}{section*.11}%
  \SIgoto{90.059}{474.195}{191.698}{10.848}{1 0 0}{section*.12}%
  \SIgoto{90.059}{462.393}{210.018}{10.849}{1 0 0}{section*.13}%
  \SIgoto{53.004}{450.936}{136.045}{10.849}{1 0 0}{section*.13}%
  \SIgoto{90.059}{439.135}{120.465}{10.848}{1 0 0}{section*.14}%
  \SIgoto{90.059}{427.333}{103.584}{10.848}{1 0 0}{section*.15}%
  \SIgoto{90.059}{415.531}{184.088}{10.848}{1 0 0}{section*.16}%
  \SIgoto{75.198}{403.729}{122.679}{10.849}{1 0 0}{section*.17}%
  \SIgoto{90.059}{391.928}{71.399}{10.848}{1 0 0}{section*.18}%
  \SIgoto{90.059}{380.126}{150.492}{10.848}{1 0 0}{section*.19}%
  \SIgoto{90.059}{368.324}{172.686}{10.848}{1 0 0}{section*.20}%
  \SIgoto{53.004}{348.152}{93.095}{8.911}{1 0 0}{section*.21}%
  \SIgoto{75.198}{334.413}{144.819}{10.849}{1 0 0}{section*.22}%
  \SIgoto{75.198}{322.612}{224.879}{10.848}{1 0 0}{section*.23}%
  \SIgoto{53.004}{313.092}{62.432}{8.646}{1 0 0}{section*.23}%
  \SIgoto{90.059}{299.353}{186.413}{10.848}{1 0 0}{section*.24}%
  \SIgoto{90.059}{287.551}{210.018}{10.848}{1 0 0}{section*.25}%
  \SIgoto{53.004}{276.094}{87.007}{10.848}{1 0 0}{section*.25}%
  \SIgoto{90.059}{264.292}{166.183}{10.849}{1 0 0}{section*.26}%
  \SIgoto{75.198}{254.428}{224.879}{8.911}{1 0 0}{section*.27}%
  \SIgoto{53.004}{241.034}{75.079}{10.350}{1 0 0}{section*.27}%
  \SIgoto{90.059}{229.232}{117.394}{10.848}{1 0 0}{section*.28}%
  \SIgoto{90.059}{217.43}{159.209}{10.848}{1 0 0}{section*.29}%
  \SIgoto{75.198}{205.628}{139.837}{10.849}{1 0 0}{section*.30}%
  \SIgoto{90.059}{193.827}{177.972}{10.848}{1 0 0}{section*.31}%
  \SIgoto{90.059}{182.025}{180.241}{10.848}{1 0 0}{section*.32}%
  \SIgoto{90.059}{170.223}{163.250}{10.848}{1 0 0}{section*.33}%
  \SIgoto{75.198}{158.421}{112.302}{10.849}{1 0 0}{section*.34}%
  \SIgoto{53.004}{138.25}{165.601}{8.911}{1 0 0}{section*.35}%
  \SIgoto{75.198}{126.448}{176.533}{8.911}{1 0 0}{section*.36}%
  \SIurl{61.472}{77.747}{93.968}{10.460}{mailto:changhaoli96@gmail.com}%
  \SIurl{61.472}{67.945}{80.574}{11.795}{mailto:pedramr@google.com}%
  \SIgoto{338.212}{630.087}{224.879}{8.911}{1 0 0}{section*.37}%
  \SIgoto{316.017}{616.693}{173.738}{10.848}{1 0 0}{section*.37}%
  \SIgoto{338.212}{607.173}{224.879}{8.911}{1 0 0}{section*.38}%
  \SIgoto{316.017}{595.716}{140.474}{8.911}{1 0 0}{section*.38}%
  \SIgoto{338.212}{584.259}{195.047}{8.911}{1 0 0}{section*.39}%
  \SIgoto{338.212}{570.865}{224.879}{10.848}{1 0 0}{section*.40}%
  \SIgoto{316.017}{561.345}{80.089}{8.911}{1 0 0}{section*.40}%
  \SIgoto{316.017}{537.988}{55.487}{10.848}{1 0 0}{section*.41}%
  \SIgoto{338.212}{528.468}{224.879}{8.911}{1 0 0}{section*.42}%
  \SIgoto{316.017}{515.074}{149.579}{10.848}{1 0 0}{section*.42}%
  \SIgoto{338.212}{503.617}{224.879}{10.848}{1 0 0}{section*.43}%
  \SIgoto{316.017}{494.097}{72.285}{8.911}{1 0 0}{section*.43}%
  \SIgoto{353.073}{480.703}{137.540}{10.848}{1 0 0}{section*.44}%
  \SIgoto{353.073}{471.183}{210.018}{8.911}{1 0 0}{section*.45}%
  \SIgoto{316.017}{459.726}{84.517}{8.911}{1 0 0}{section*.45}%
  \SIgoto{353.073}{446.332}{183.258}{10.848}{1 0 0}{section*.46}%
  \SIgoto{338.212}{434.875}{224.879}{10.848}{1 0 0}{section*.47}%
  \SIgoto{316.017}{425.355}{58.144}{8.911}{1 0 0}{section*.47}%
  \SIgoto{353.073}{411.961}{144.542}{10.848}{1 0 0}{section*.48}%
  \SIgoto{353.073}{400.504}{210.018}{10.848}{1 0 0}{section*.49}%
  \SIgoto{316.017}{388.493}{116.388}{11.955}{1 0 0}{section*.49}%
  \SIgoto{338.212}{379.527}{224.879}{8.911}{1 0 0}{section*.50}%
  \SIgoto{316.017}{368.07}{148.195}{8.911}{1 0 0}{section*.50}%
  \SIgoto{338.212}{354.676}{178.249}{10.848}{1 0 0}{section*.51}%
  \SIgoto{316.017}{333.256}{119.746}{10.848}{1 0 0}{section*.52}%
  \SIgoto{316.017}{311.836}{152.761}{10.848}{1 0 0}{section*.53}%
  \SIgoto{316.017}{292.354}{70.071}{8.911}{1 0 0}{section*.54}%
}
\SIpage{2}{%
  \SItarget{54}{450.807}{figure.1}%
  \SItarget{143.199}{303.894}{section*.3}%
  \SItarget{360.271}{740.423}{section*.4}%
  \SItarget{336.959}{706.687}{section*.5}%
  \SIgoto{126.559}{227.901}{9.464}{10.848}{1 0 0}{section*.4}%
  \SIgoto{248.839}{204.987}{13.339}{10.848}{1 0 0}{section*.21}%
  \SIgoto{128.167}{172.553}{13.062}{8.911}{1 0 0}{section*.35}%
  \SIgoto{74.285}{136.245}{9.465}{10.848}{1 0 0}{section*.41}%
  \SIgoto{130.459}{78.959}{13.062}{10.849}{1 0 0}{section*.52}%
  \SIgoto{163.924}{78.959}{16.936}{10.849}{1 0 0}{section*.53}%
  \SIgoto{391.097}{637.583}{6.974}{8.413}{0 1 0}{cite.google_willow_qec}%
  \SIgoto{438.541}{623.635}{6.974}{11.955}{1 0 0}{figure.1}%
  \SIgoto{473.664}{385.945}{6.974}{10.848}{1 0 0}{figure.1}%
  \SIgoto{356.293}{273.176}{24.824}{11.955}{1 0 0}{section*.10}%
}
\SIpage{3}{%
  \SItarget{330.049}{614.682}{section*.10}%
  \SItarget{379.292}{200.26}{section*.11}%
  \SItarget{349.862}{175.448}{section*.12}%
  \SItarget{119.146}{740.423}{section*.6}%
  \SItarget{128.11}{715.133}{section*.7}%
  \SItarget{87.265}{342.598}{section*.8}%
  \SItarget{109.558}{141.554}{section*.9}%
  \SIgoto{148.537}{597.556}{6.974}{8.413}{0 1 0}{cite.foxen2020demonstrating}%
  \SIgoto{111.396}{164.224}{22.472}{11.955}{1 0 0}{section*.22}%
  \SIgoto{537.677}{566.956}{6.974}{8.413}{0 1 0}{cite.wallman2016noise}%
  \SIgoto{550.582}{566.956}{6.974}{8.413}{0 1 0}{cite.hashim2021randomized}%
  \SIgoto{461.015}{392.431}{22.194}{12.593}{1 0 0}{section*.36}%
}
\SIpage{4}{%
  \SItarget{62.448}{364.545}{section*.13}%
  \SItarget{382.447}{740.423}{section*.14}%
  \SItarget{390.327}{359.501}{section*.15}%
  \SItarget{356.042}{221.097}{section*.16}%
  \SIgoto{412.731}{460.817}{6.974}{8.413}{0 1 0}{cite.filippov2026beyond}%
  \SIgoto{413.707}{378.681}{18.182}{10.848}{1 0 0}{section*.43}%
  \SIgoto{505.708}{251.734}{22.057}{10.849}{1 0 0}{section*.23}%
  \SIgoto{415.893}{138.182}{18.597}{8.911}{1 0 0}{section*.42}%
  \SIgoto{392.675}{112.777}{6.974}{11.955}{1 0 0}{figure.2}%
}
\SIpage{5}{%
  \SItarget{54}{577.37}{figure.2}%
  \SItarget{372.057}{481.417}{section*.17}%
  \SItarget{404.735}{456.239}{section*.18}%
  \SItarget{368.632}{210.184}{section*.19}%
  \SIgoto{247.488}{421.641}{6.974}{11.955}{1 0 0}{figure.2}%
  \SIgoto{167.559}{160.467}{6.974}{11.955}{1 0 0}{figure.2}%
  \SIgoto{499.239}{418.608}{6.974}{8.412}{0 1 0}{cite.giurgica2020digital}%
  \SIgoto{371.952}{407.15}{6.974}{8.413}{0 1 0}{cite.temme2017error}%
  \SIgoto{381.915}{407.15}{6.974}{8.413}{0 1 0}{cite.kim2023evidence}%
  \SIgoto{419.176}{158.605}{22.056}{11.955}{1 0 0}{section*.23}%
  \SIgoto{445.02}{135.691}{6.974}{11.955}{1 0 0}{figure.3}%
}
\SIpage{6}{%
  \SItarget{54}{451.833}{figure.3}%
  \SItarget{96.202}{209.951}{section*.20}%
  \SItarget{374.838}{487.599}{section*.21}%
  \SItarget{359.955}{462.648}{section*.22}%
  \SIgoto{104.886}{149.639}{11.956}{8.413}{0 1 0}{cite.suchsland2026quantum}%
  \SIgoto{78.447}{112.777}{6.974}{11.955}{1 0 0}{figure.3}%
  \SIgoto{492.633}{657.733}{24.825}{11.956}{1 0 0}{section*.10}%
}
\SIpage{7}{%
  \SItarget{81.104}{183.357}{equation.3}%
  \SItarget{380.096}{108.338}{equation.4}%
  \SItarget{54}{401.633}{figure.4}%
  \SIgoto{507.951}{367.511}{6.600}{10.959}{1 0 0}{equation.4}%
  \SIgoto{273.956}{66.949}{6.974}{11.955}{1 0 0}{equation.3}%
  \SIgoto{501.492}{283.825}{11.955}{8.413}{0 1 0}{cite.bravyi2021mitigating}%
  \SIgoto{328.803}{123.426}{11.955}{8.413}{0 1 0}{cite.zhong2013fisher}%
}
\SIpage{8}{%
  \SItarget{329.494}{464.017}{section*.23}%
  \SItarget{352.518}{428.523}{section*.24}%
  \SItarget{317.014}{739.925}{table.1}%
  \SIgoto{94.491}{691.039}{6.973}{10.848}{1 0 0}{figure.4}%
  \SIgoto{281.48}{667.572}{6.974}{11.955}{1 0 0}{figure.4}%
  \SIgoto{97.258}{644.658}{6.974}{11.955}{1 0 0}{figure.4}%
  \SIgoto{255.152}{377.908}{6.974}{11.955}{1 0 0}{figure.4}%
  \SIgoto{203.166}{158.605}{5.591}{11.955}{1 0 0}{table.1}%
  \SIgoto{392.785}{487.819}{13.062}{8.911}{1 0 0}{section*.52}%
  \SIgoto{441.885}{366.185}{6.974}{10.848}{1 0 0}{figure.5}%
  \SIgoto{430.279}{331.26}{6.974}{11.955}{1 0 0}{figure.6}%
  \SIgoto{478.747}{263.071}{6.974}{10.849}{1 0 0}{figure.6}%
  \SIgoto{442.645}{170.462}{6.974}{11.955}{1 0 0}{figure.7}%
  \SIgoto{398.603}{113.331}{6.974}{10.848}{1 0 0}{figure.8}%
  \SIgoto{393.539}{90.416}{6.974}{10.849}{1 0 0}{figure.8}%
}
\SIpage{9}{%
  \SItarget{54}{391.198}{figure.5}%
  \SItarget{317.014}{413.147}{figure.6}%
  \SItarget{317.014}{146.576}{figure.7}%
  \SItarget{69.211}{153.492}{section*.25}%
  \SIgoto{73.766}{225.095}{6.974}{10.848}{1 0 0}{figure.8}%
  \SIgoto{179.396}{78.406}{6.974}{11.955}{1 0 0}{figure.9}%
}
\SIpage{10}{%
  \SItarget{54}{577.161}{figure.8}%
  \SIgoto{91.418}{443.053}{18.183}{12.315}{1 0 0}{section*.43}%
  \SIgoto{113.826}{351.757}{6.974}{11.955}{1 0 0}{figure.9}%
  \SIgoto{129.748}{305.569}{6.974}{12.315}{1 0 0}{theorem.1}%
  \SIgoto{175.028}{305.569}{9.465}{12.315}{1 0 0}{section*.41}%
  \SIgoto{182.595}{147.148}{6.974}{11.955}{1 0 0}{figure.9}%
  \SIgoto{387.128}{409.042}{6.974}{11.955}{1 0 0}{figure.9}%
  \SIgoto{517.608}{291.192}{11.955}{12.941}{1 0 0}{figure.10}%
  \SIgoto{413.55}{253.541}{18.182}{11.955}{1 0 0}{section*.43}%
  \SIgoto{481.551}{196.256}{11.955}{11.955}{1 0 0}{figure.10}%
  \SIgoto{533.977}{127.514}{22.472}{11.955}{1 0 0}{section*.22}%
  \SIgoto{540.066}{66.949}{11.955}{11.955}{1 0 0}{figure.10}%
}
\SIpage{11}{%
  \SItarget{384.417}{81.893}{equation.5}%
  \SItarget{54}{389.015}{figure.9}%
  \SItarget{361.629}{703.835}{section*.26}%
  \SItarget{334.143}{423.282}{section*.27}%
  \SItarget{384.74}{387.537}{section*.28}%
  \SItarget{365.392}{164.269}{section*.29}%
  \SIgoto{264.091}{170.616}{22.195}{10.848}{1 0 0}{section*.36}%
  \SIgoto{447.055}{629.789}{11.955}{10.848}{1 0 0}{figure.11}%
  \SIgoto{441.373}{571.95}{11.955}{11.955}{1 0 0}{figure.11}%
  \SIgoto{516.159}{514.665}{11.955}{12.593}{1 0 0}{figure.11}%
  \SIgoto{500.595}{480.294}{11.955}{11.955}{1 0 0}{figure.11}%
  \SIgoto{358.183}{347.862}{11.956}{10.848}{1 0 0}{figure.12}%
}
\SIpage{12}{%
  \SItarget{54}{529.789}{figure.10}%
  \SItarget{54}{286.066}{figure.11}%
  \SIgoto{200.682}{188.986}{11.955}{10.848}{1 0 0}{figure.13}%
  \SIgoto{362.296}{188.986}{11.955}{10.848}{1 0 0}{figure.13}%
  \SIgoto{402.384}{188.986}{11.955}{10.848}{1 0 0}{figure.13}%
  \SIgoto{471.116}{119.69}{6.974}{11.956}{1 0 0}{equation.5}%
}
\SIpage{13}{%
  \SItarget{54}{407.035}{figure.12}%
  \SItarget{363.064}{587.28}{section*.30}%
  \SItarget{356.919}{499.139}{section*.31}%
  \SIgoto{372.769}{435.623}{11.956}{11.955}{1 0 0}{figure.14}%
}
\SIpage{14}{%
  \SItarget{54}{567.82}{figure.13}%
  \SItarget{54}{210.817}{figure.14}%
  \SIgoto{96}{122.454}{11.955}{10.848}{1 0 0}{figure.15}%
}
\SIpage{15}{%
  \SItarget{91.916}{670.068}{section*.32}%
  \SItarget{363.158}{740.423}{section*.33}%
  \SItarget{378.442}{347.614}{section*.34}%
  \SIgoto{216.698}{584.125}{11.955}{11.955}{1 0 0}{figure.16}%
  \SIgoto{159.687}{365.905}{11.955}{11.955}{1 0 0}{figure.17}%
  \SIgoto{169.662}{239.341}{11.955}{11.955}{1 0 0}{figure.17}%
  \SIgoto{173.164}{193.513}{21.919}{11.955}{1 0 0}{section*.38}%
  \SIgoto{176.374}{170.062}{11.955}{11.955}{1 0 0}{figure.17}%
  \SIgoto{493.201}{666.23}{11.956}{11.955}{1 0 0}{figure.18}%
  \SIgoto{358.595}{539.958}{11.955}{11.955}{1 0 0}{figure.19}%
  \SIgoto{417.296}{539.958}{6.974}{11.955}{1 0 0}{equation.4}%
  \SIgoto{467.173}{413.93}{18.597}{11.955}{1 0 0}{section*.42}%
  \SIgoto{402.277}{368.102}{6.974}{11.955}{1 0 0}{figure.2}%
  \SIgoto{531.147}{264.454}{11.955}{8.413}{0 1 0}{cite.macri2016loschmidt}%
  \SIgoto{548.368}{264.454}{11.956}{8.413}{0 1 0}{cite.gaerttner2017measuring}%
  \SIgoto{340.615}{250.506}{11.956}{11.955}{1 0 0}{figure.20}%
  \SIgoto{470.099}{195.712}{11.956}{8.413}{0 1 0}{cite.pezze2009entanglement}%
  \SIgoto{487.48}{195.712}{11.955}{8.413}{0 1 0}{cite.hyllus2012fisher}%
  \SIgoto{373.748}{161.341}{11.955}{8.412}{0 1 0}{cite.hyllus2012fisher}%
  \SIgoto{390.438}{161.341}{11.956}{8.412}{0 1 0}{cite.toth2012multipartite}%
  \SIgoto{348.429}{136.489}{11.956}{10.848}{1 0 0}{figure.20}%
}
\SIpage{16}{%
  \SItarget{54}{426.658}{figure.15}%
  \SItarget{54}{167.635}{figure.16}%
  \SIgoto{352.015}{316.82}{11.955}{8.413}{0 1 0}{cite.gaerttner2018relating}%
  \SIgoto{337.797}{291.415}{17.905}{11.955}{1 0 0}{section*.51}%
  \SIgoto{397.711}{291.415}{11.956}{11.955}{1 0 0}{figure.20}%
  \SIgoto{354.773}{199.759}{17.905}{11.955}{1 0 0}{section*.51}%
}
\SIpage{17}{%
  \SItarget{54}{576.82}{figure.17}%
  \SItarget{90.426}{472.212}{section*.35}%
  \SItarget{80.744}{435.168}{section*.36}%
  \SItarget{331.304}{289.048}{section*.37}%
  \SIgoto{451.973}{543.196}{11.208}{9.963}{1 0 0}{figure.14}%
  \SIgoto{109.64}{149.098}{6.973}{11.955}{1 0 0}{equation.4}%
  \SIgoto{76.109}{69.44}{11.955}{8.412}{0 1 0}{cite.roberts2016lieb}%
  \SIgoto{538.267}{390.076}{22.057}{10.848}{1 0 0}{section*.23}%
  \SIgoto{340.232}{309.323}{11.955}{11.955}{1 0 0}{figure.10}%
  \SIgoto{397.803}{181.519}{18.321}{11.955}{1 0 0}{section*.47}%
  \SIgoto{349.094}{147.148}{11.956}{11.955}{1 0 0}{figure.21}%
}
\SIpage{18}{%
  \SItarget{54}{335.962}{figure.18}%
  \SItarget{317.014}{561.292}{figure.19}%
  \SItarget{331.577}{198.039}{section*.38}%
  \SIgoto{490.364}{383.553}{11.955}{10.849}{1 0 0}{figure.21}%
  \SIgoto{469.193}{89.863}{22.195}{11.955}{1 0 0}{section*.36}%
}
\SIpage{19}{%
  \SItarget{54}{339.514}{figure.20}%
  \SItarget{317.014}{503.442}{figure.21}%
  \SIgoto{129.55}{101.32}{6.974}{11.955}{1 0 0}{proposition.3}%
  \SIgoto{462.717}{252.971}{21.780}{11.956}{1 0 0}{section*.37}%
}
\SIpage{20}{%
  \SItarget{390.219}{317.843}{equation.6}%
  \SItarget{395.142}{176.945}{equation.7}%
  \SItarget{70.244}{659.821}{section*.39}%
  \SItarget{72.759}{186.038}{section*.40}%
  \SItarget{405.936}{512.669}{section*.41}%
  \SItarget{338.793}{488.035}{section*.42}%
  \SIgoto{184.109}{692.658}{11.955}{10.848}{1 0 0}{figure.17}%
  \SIgoto{116.986}{542.226}{11.955}{8.413}{0 1 0}{cite.Childs2021}%
  \SIgoto{133.411}{542.226}{11.955}{8.413}{0 1 0}{cite.endo2019mitigating}%
  \SIgoto{263.063}{539.736}{11.955}{12.592}{1 0 0}{figure.11}%
  \SIgoto{139.815}{482.45}{18.321}{12.593}{1 0 0}{section*.47}%
  \SIgoto{207.132}{321.435}{11.955}{11.955}{1 0 0}{figure.11}%
  \SIgoto{538.129}{715.019}{18.320}{11.955}{1 0 0}{section*.47}%
  \SIgoto{424.702}{557.111}{11.956}{8.413}{0 1 0}{cite.vovrosh2026simulating}%
  \SIgoto{460.555}{545.654}{11.955}{8.413}{0 1 0}{cite.begusic2025sparse}%
  \SIgoto{476.046}{545.654}{11.955}{8.413}{0 1 0}{cite.rudolph2025pauli}%
  \SIgoto{503.718}{429.03}{11.955}{8.413}{0 1 0}{cite.pang2014quantum}%
  \SIgoto{441.864}{261.949}{11.955}{8.412}{0 1 0}{cite.braunstein1994statistical}%
  \SIgoto{541.722}{250.492}{11.956}{8.412}{0 1 0}{cite.zanardi2008quantum}%
}
\SIpage{21}{%
  \SItarget{388.536}{261.932}{equation.10}%
  \SItarget{398.222}{81.893}{equation.11}%
  \SItarget{286.351}{374.986}{equation.8}%
  \SItarget{334.69}{467.158}{equation.9}%
  \SItarget{54}{582.998}{figure.22}%
  \SItarget{328.128}{740.423}{section*.43}%
  \SItarget{375.213}{705.329}{section*.44}%
  \SItarget{317.014}{157.946}{theorem.1}%
  \SIgoto{240.412}{461.744}{11.955}{8.413}{0 1 0}{cite.prosen2002general}%
  \SIgoto{257.598}{461.744}{11.955}{8.413}{0 1 0}{cite.gorin2006dynamics}%
  \SIgoto{136.433}{181.519}{11.956}{11.955}{1 0 0}{figure.22}%
  \SIgoto{138.558}{69.44}{11.955}{8.412}{0 1 0}{cite.mazur1969non}%
  \SIgoto{154.609}{69.44}{11.955}{8.412}{0 1 0}{cite.suzuki1971ergodicity}%
  \SIgoto{209.404}{66.949}{18.320}{11.955}{1 0 0}{section*.47}%
  \SIgoto{328.659}{633.87}{11.956}{8.413}{0 1 0}{cite.braunstein1994statistical}%
  \SIgoto{485.238}{131.545}{7.085}{11.955}{1 0 0}{equation.9}%
}
\SIpage{22}{%
  \SItarget{114.354}{654.977}{equation.12}%
  \SItarget{340.399}{350.766}{section*.45}%
  \SIgoto{182.518}{481.257}{11.955}{11.956}{1 0 0}{equation.11}%
  \SIgoto{164.374}{407.061}{11.955}{8.413}{0 1 0}{cite.swingle2016measuring}%
  \SIgoto{196.992}{281.034}{11.955}{8.413}{0 1 0}{cite.google_otoc}%
  \SIgoto{132.413}{244.172}{11.955}{11.955}{1 0 0}{equation.12}%
  \SIgoto{450.908}{726.116}{6.974}{12.315}{1 0 0}{theorem.1}%
  \SIgoto{396.128}{703.811}{11.955}{8.413}{0 1 0}{cite.LiebRobinson1972}%
  \SIgoto{507.635}{703.811}{11.955}{8.413}{0 1 0}{cite.BHV2006}%
  \SIgoto{490.319}{488.053}{11.955}{8.412}{0 1 0}{cite.roberts2016lieb}%
  \SIgoto{340.232}{370.992}{6.974}{11.955}{1 0 0}{figure.9}%
  \SIgoto{475.388}{276.622}{6.974}{11.955}{1 0 0}{equation.4}%
  \SIgoto{405.156}{265.718}{6.973}{10.848}{1 0 0}{theorem.1}%
  \SIgoto{416.587}{234.248}{7.085}{10.849}{1 0 0}{theorem.1}%
}
\SIpage{23}{%
  \SItarget{317.014}{460.146}{figure.23}%
  \SItarget{91.386}{301.762}{section*.46}%
  \SIgoto{119.716}{728.966}{11.956}{8.413}{0 1 0}{cite.petz2011introduction}%
  \SIgoto{281.48}{507.2}{11.955}{12.592}{1 0 0}{figure.19}%
  \SIgoto{183.975}{406.111}{11.955}{8.413}{0 1 0}{cite.gessner2019metrological}%
  \SIgoto{210.434}{335.432}{11.955}{10.848}{1 0 0}{figure.23}%
  \SIgoto{380.588}{239.775}{11.955}{11.955}{1 0 0}{figure.23}%
}
\SIpage{24}{%
  \SItarget{54}{192.856}{proposition.3}%
  \SItarget{55.712}{318.18}{section*.47}%
  \SItarget{109.076}{293.546}{section*.48}%
  \SIgoto{275.945}{600.448}{11.956}{11.955}{1 0 0}{figure.23}%
  \SIgoto{178.561}{485.878}{6.974}{11.955}{1 0 0}{equation.7}%
  \SIgoto{255.477}{166.455}{7.085}{11.955}{1 0 0}{equation.9}%
  \SIgoto{284.248}{79.939}{11.955}{13.301}{1 0 0}{equation.10}%
  \SIgoto{553.35}{715.572}{6.974}{10.848}{1 0 0}{theorem.1}%
  \SIgoto{344.578}{463.905}{11.955}{8.413}{0 1 0}{cite.Shi2024}%
  \SIgoto{362.359}{136.245}{18.182}{10.848}{1 0 0}{section*.43}%
  \SIgoto{523.019}{103.811}{11.955}{8.413}{0 1 0}{cite.BHV2006}%
}
\SIpage{25}{%
  \SItarget{72.462}{385.071}{equation.17}%
  \SItarget{317.014}{442.785}{figure.24}%
  \SItarget{58.423}{740.423}{section*.49}%
  \SIgoto{74.351}{516.222}{11.956}{8.413}{0 1 0}{cite.schrieffer1966relation}%
  \SIgoto{90.939}{516.222}{11.955}{8.413}{0 1 0}{cite.bravyi2011schrieffer}%
  \SIgoto{75.852}{504.765}{11.955}{8.413}{0 1 0}{cite.abanin2017rigorous}%
  \SIgoto{286.462}{298.462}{6.973}{11.955}{1 0 0}{equation.8}%
  \SIgoto{259.545}{287.005}{11.955}{11.955}{1 0 0}{equation.17}%
  \SIgoto{167.558}{148.453}{11.955}{11.956}{1 0 0}{equation.17}%
  \SIgoto{407.454}{181.519}{11.955}{11.955}{1 0 0}{figure.24}%
  \SIgoto{514.609}{124.788}{11.955}{10.848}{1 0 0}{figure.24}%
}
\SIpage{26}{%
  \SItarget{65.666}{325.828}{equation.21}%
  \SItarget{113.359}{147.112}{equation.22}%
  \SItarget{354.528}{518.502}{equation.23}%
  \SItarget{56.156}{570.036}{section*.50}%
  \SIgoto{173.685}{600.448}{11.955}{11.955}{1 0 0}{figure.24}%
  \SIgoto{257.028}{403.573}{18.597}{12.453}{1 0 0}{section*.42}%
  \SIgoto{114.307}{372.19}{11.955}{8.413}{0 1 0}{cite.liu2020quantum}%
  \SIgoto{271.263}{346.786}{6.973}{11.955}{1 0 0}{equation.6}%
  \SIgoto{77.357}{158.466}{11.955}{11.955}{1 0 0}{equation.21}%
  \SIgoto{547.261}{726.476}{11.956}{11.955}{1 0 0}{equation.22}%
  \SIgoto{354.761}{692.105}{22.610}{11.955}{1 0 0}{section*.30}%
  \SIgoto{360.573}{297.541}{11.955}{11.955}{1 0 0}{equation.23}%
  \SIgoto{503.792}{250.81}{18.320}{12.593}{1 0 0}{section*.47}%
  \SIgoto{417.458}{112.777}{22.610}{11.955}{1 0 0}{section*.30}%
  \SIgoto{390.925}{92.354}{11.956}{8.413}{0 1 0}{cite.goodman2017introduction}%
}
\SIpage{27}{%
  \SItarget{99.656}{352.121}{equation.25}%
  \SItarget{89.659}{266.067}{equation.26}%
  \SItarget{79.908}{495.149}{section*.51}%
  \SItarget{356.146}{501.059}{section*.52}%
  \SItarget{329.33}{213.15}{section*.53}%
  \SIgoto{197.684}{715.019}{11.955}{11.955}{1 0 0}{equation.22}%
  \SIgoto{132.802}{669.191}{6.974}{11.955}{1 0 0}{equation.7}%
  \SIgoto{97.298}{456.124}{21.780}{10.849}{1 0 0}{section*.34}%
  \SIgoto{275.53}{375.925}{21.78}{12.388}{1 0 0}{section*.34}%
  \SIgoto{269.308}{366.405}{11.955}{8.413}{0 1 0}{cite.braunstein1994statistical}%
  \SIgoto{79.29}{188.817}{11.955}{12.315}{1 0 0}{equation.25}%
  \SIgoto{153.785}{180.211}{11.955}{8.413}{0 1 0}{cite.gaerttner2018relating}%
  \SIgoto{170.228}{180.211}{11.956}{8.413}{0 1 0}{cite.rath2021quantum}%
  \SIgoto{497.183}{728.966}{11.955}{8.413}{0 1 0}{cite.gaerttner2018relating}%
  \SIgoto{528.938}{692.105}{11.955}{11.955}{1 0 0}{equation.26}%
  \SIgoto{530.118}{522.74}{11.955}{8.413}{0 1 0}{cite.hyllus2012fisher}%
  \SIgoto{545.601}{522.74}{11.955}{8.413}{0 1 0}{cite.toth2012multipartite}%
  \SIgoto{335.998}{164.605}{9.465}{8.911}{1 0 0}{table.2}%
  \SIgoto{366.163}{164.605}{13.339}{8.911}{1 0 0}{table.3}%
}
\SIpage{28}{%
  \SItarget{54}{638.304}{table.2}%
}
\SIpage{29}{%
  \SItarget{54}{669.832}{table.3}%
}
\SIpage{30}{%
  \SItarget{317.014}{93.225}{cite.BHV2006}%
  \SItarget{317.014}{595.342}{cite.Childs2021}%
  \SItarget{317.014}{124.608}{cite.LiebRobinson1972}%
  \SItarget{317.014}{459.352}{cite.begusic2025sparse}%
  \SItarget{317.014}{354.745}{cite.braunstein1994statistical}%
  \SItarget{54}{281.519}{cite.bravyi2021mitigating}%
  \SItarget{317.014}{563.96}{cite.endo2019mitigating}%
  \SItarget{58.608}{543.039}{cite.filippov2026beyond}%
  \SItarget{58.608}{679.029}{cite.foxen2020demonstrating}%
  \SItarget{54}{176.912}{cite.gaerttner2017measuring}%
  \SItarget{317.014}{668.568}{cite.gaerttner2018relating}%
  \SItarget{58.608}{490.735}{cite.giurgica2020digital}%
  \SItarget{317.014}{155.99}{cite.google_otoc}%
  \SItarget{58.608}{710.411}{cite.google_willow_qec}%
  \SItarget{317.014}{260.598}{cite.gorin2006dynamics}%
  \SItarget{58.608}{616.264}{cite.hashim2021randomized}%
  \SItarget{54}{93.225}{cite.hyllus2012fisher}%
  \SItarget{58.608}{375.666}{cite.kim2023evidence}%
  \SItarget{54}{208.294}{cite.macri2016loschmidt}%
  \SItarget{317.014}{229.215}{cite.mazur1969non}%
  \SItarget{317.014}{386.127}{cite.pang2014quantum}%
  \SItarget{54}{124.608}{cite.pezze2009entanglement}%
  \SItarget{317.014}{291.98}{cite.prosen2002general}%
  \SItarget{317.014}{626.725}{cite.roberts2016lieb}%
  \SItarget{317.014}{427.97}{cite.rudolph2025pauli}%
  \SItarget{54}{323.362}{cite.suchsland2026quantum}%
  \SItarget{317.014}{208.294}{cite.suzuki1971ergodicity}%
  \SItarget{317.014}{187.372}{cite.swingle2016measuring}%
  \SItarget{58.608}{438.431}{cite.temme2017error}%
  \SItarget{317.014}{689.489}{cite.toth2012multipartite}%
  \SItarget{317.014}{532.578}{cite.vovrosh2026simulating}%
  \SItarget{58.608}{647.646}{cite.wallman2016noise}%
  \SItarget{317.014}{323.362}{cite.zanardi2008quantum}%
  \SItarget{54}{239.676}{cite.zhong2013fisher}%
  \SItarget{185.756}{741.42}{section*.54}%
  \SIurl{249.06}{686.75}{51.017}{9.962}{https://doi.org/10.1038/s41586-024-08449-y}%
  \SIurl{53.004}{675.791}{62.806}{10.959}{https://doi.org/10.1038/s41586-024-08449-y}%
  \SIurl{119.195}{644.408}{178.322}{10.959}{https://doi.org/10.1103/PhysRevLett.125.120504}%
  \SIurl{272.82}{623.985}{27.257}{9.963}{https://doi.org/10.1103/PhysRevA.94.052325}%
  \SIurl{53.004}{613.026}{149.319}{10.959}{https://doi.org/10.1103/PhysRevA.94.052325}%
  \SIurl{171.517}{550.76}{128.560}{9.962}{https://doi.org/10.1103/PhysRevX.11.041039}%
  \SIurl{53.004}{539.801}{45.911}{10.959}{https://doi.org/10.1103/PhysRevX.11.041039}%
  \SIurl{99.406}{519.377}{200.671}{9.963}{https://doi.org/10.48550/arXiv.2612.16619}%
  \SIurl{53.004}{510.66}{247.073}{8.219}{https://doi.org/10.48550/arXiv.2612.16619}%
  \SIurl{53.004}{497.958}{141.764}{10.959}{https://doi.org/10.48550/arXiv.2612.16619}%
  \SIurl{228.95}{497.958}{71.127}{10.959}{https://arxiv.org/abs/2612.16619}%
  \SIurl{53.004}{487.497}{61.782}{10.959}{https://arxiv.org/abs/2612.16619}%
  \SIurl{150.937}{456.613}{149.140}{9.962}{https://doi.org/10.1109/QCE49297.2020.00045}%
  \SIurl{53.004}{445.654}{218.313}{10.959}{https://doi.org/10.1109/QCE49297.2020.00045}%
  \SIurl{231.73}{414.77}{68.347}{9.962}{https://doi.org/10.1103/PhysRevLett.119.180509}%
  \SIurl{53.004}{403.811}{129.611}{10.959}{https://doi.org/10.1103/PhysRevLett.119.180509}%
  \SIurl{275.38}{383.387}{24.697}{9.963}{https://doi.org/10.1103/PhysRevX.7.021050}%
  \SIurl{53.004}{372.428}{146.574}{10.959}{https://doi.org/10.1103/PhysRevX.7.021050}%
  \SIurl{248.384}{331.083}{51.693}{9.963}{https://doi.org/10.1038/s41586-023-06096-3}%
  \SIurl{53.004}{320.125}{62.806}{10.958}{https://doi.org/10.1038/s41586-023-06096-3}%
  \SIurl{228.95}{288.742}{71.127}{10.959}{https://arxiv.org/abs/2609.31934}%
  \SIurl{53.004}{278.281}{61.782}{10.959}{https://arxiv.org/abs/2609.31934}%
  \SIurl{160.67}{247.397}{139.407}{9.963}{https://doi.org/10.1103/PhysRevA.103.042605}%
  \SIurl{53.004}{236.438}{45.911}{10.959}{https://doi.org/10.1103/PhysRevA.103.042605}%
  \SIurl{71.324}{205.056}{153.192}{10.959}{https://doi.org/10.1103/PhysRevA.87.022337}%
  \SIurl{172.044}{184.633}{128.033}{9.962}{https://doi.org/10.1103/PhysRevA.94.010102}%
  \SIurl{53.004}{173.674}{45.911}{10.959}{https://doi.org/10.1103/PhysRevA.94.010102}%
  \SIurl{199.765}{132.329}{100.312}{9.962}{https://doi.org/10.1038/nphys4119}%
  \SIurl{53.004}{121.37}{45.911}{10.959}{https://doi.org/10.1038/nphys4119}%
  \SIurl{198.71}{100.946}{101.367}{9.963}{https://doi.org/10.1103/PhysRevLett.102.100401}%
  \SIurl{53.004}{89.988}{98.175}{10.958}{https://doi.org/10.1103/PhysRevLett.102.100401}%
  \SIurl{371.462}{686.252}{153.192}{10.958}{https://doi.org/10.1103/PhysRevA.85.022321}%
  \SIurl{379.415}{665.33}{153.192}{10.959}{https://doi.org/10.1103/PhysRevA.85.022322}%
  \SIurl{429.883}{634.446}{133.208}{9.962}{https://doi.org/10.1103/PhysRevLett.120.040402}%
  \SIurl{316.017}{623.487}{76.629}{10.959}{https://doi.org/10.1103/PhysRevLett.120.040402}%
  \SIurl{527.642}{603.064}{35.449}{9.962}{https://doi.org/10.1103/PhysRevLett.117.091602}%
  \SIurl{316.017}{592.105}{161.744}{10.959}{https://doi.org/10.1103/PhysRevLett.117.091602}%
  \SIurl{538.393}{571.681}{24.698}{9.963}{https://doi.org/10.1103/PhysRevX.11.011020}%
  \SIurl{316.017}{560.722}{151.880}{10.959}{https://doi.org/10.1103/PhysRevX.11.011020}%
  \SIurl{334.338}{529.34}{153.192}{10.959}{https://doi.org/10.1103/PhysRevA.99.012334}%
  \SIurl{538.393}{467.073}{24.698}{9.963}{https://doi.org/10.1103/x4gs-g63p}%
  \SIurl{316.017}{456.115}{175.452}{10.958}{https://doi.org/10.1103/x4gs-g63p}%
  \SIurl{367.666}{424.732}{133.495}{10.959}{https://doi.org/10.1103/PRXQuantum.6.020302}%
  \SIurl{489.705}{393.848}{73.386}{9.963}{https://doi.org/10.1103/6vd7-l9bn}%
  \SIurl{316.017}{382.889}{76.629}{10.959}{https://doi.org/10.1103/6vd7-l9bn}%
  \SIurl{467.509}{362.466}{95.582}{9.962}{https://doi.org/10.1103/PhysRevA.90.022117}%
  \SIurl{316.017}{351.507}{76.629}{10.959}{https://doi.org/10.1103/PhysRevA.90.022117}%
  \SIurl{494.227}{331.083}{68.864}{9.963}{https://doi.org/10.1103/PhysRevLett.72.3439}%
  \SIurl{316.017}{320.125}{115.092}{10.958}{https://doi.org/10.1103/PhysRevLett.72.3439}%
  \SIurl{334.338}{288.742}{153.192}{10.959}{https://doi.org/10.1103/PhysRevA.78.042105}%
  \SIurl{472.089}{268.319}{91.002}{9.962}{https://doi.org/10.1103/PhysRevE.65.036208}%
  \SIurl{316.017}{257.36}{76.629}{10.959}{https://doi.org/10.1103/PhysRevE.65.036208}%
  \SIurl{531.175}{236.936}{31.916}{9.963}{https://doi.org/10.1016/j.physrep.2006.09.003}%
  \SIurl{316.017}{225.978}{114.506}{10.958}{https://doi.org/10.1016/j.physrep.2006.09.003}%
  \SIurl{371.1}{205.056}{94.696}{10.959}{https://doi.org/10.1016/0031-8914(69)90185-2}%
  \SIurl{412.594}{184.134}{94.695}{10.959}{https://doi.org/10.1016/0031-8914(71)90226-6}%
  \SIurl{334.338}{152.752}{153.192}{10.959}{https://doi.org/10.1103/PhysRevA.94.040302}%
  \SIurl{356.608}{121.37}{97.029}{10.959}{https://doi.org/10.1038/s41586-025-09526-6}%
  \SIurl{436.738}{100.946}{126.353}{9.963}{https://doi.org/10.1007/BF01645779}%
  \SIurl{316.017}{89.988}{128.938}{10.958}{https://doi.org/10.1007/BF01645779}%
}
\SIpage{31}{%
  \SItarget{54}{646.276}{cite.Shi2024}%
  \SItarget{317.014}{729.963}{cite.abanin2017rigorous}%
  \SItarget{54}{583.512}{cite.bravyi2011schrieffer}%
  \SItarget{54}{677.659}{cite.gessner2019metrological}%
  \SItarget{317.014}{646.276}{cite.goodman2017introduction}%
  \SItarget{317.014}{688.12}{cite.liu2020quantum}%
  \SItarget{54}{719.502}{cite.petz2011introduction}%
  \SItarget{317.014}{625.355}{cite.rath2021quantum}%
  \SItarget{54}{614.894}{cite.schrieffer1966relation}%
  \SIurl{184.282}{727.223}{115.795}{9.963}{https://doi.org/10.1103/PhysRevLett.97.050401}%
  \SIurl{53.004}{716.264}{76.629}{10.959}{https://doi.org/10.1103/PhysRevLett.97.050401}%
  \SIurl{133.623}{695.841}{163.894}{9.962}{https://doi.org/10.1142/9789814338745_0015}%
  \SIurl{182.184}{653.998}{117.893}{9.962}{https://doi.org/10.1103/PhysRevLett.122.090503}%
  \SIurl{53.004}{643.039}{76.629}{10.959}{https://doi.org/10.1103/PhysRevLett.122.090503}%
  \SIurl{71.324}{611.656}{179.951}{10.959}{https://doi.org/10.1103/PhysRevLett.132.100803}%
  \SIurl{209.673}{591.233}{90.404}{9.963}{https://doi.org/10.1103/PhysRev.149.491}%
  \SIurl{53.004}{580.274}{62.806}{10.959}{https://doi.org/10.1103/PhysRev.149.491}%
  \SIurl{334.338}{726.725}{145.154}{10.959}{https://doi.org/10.1016/j.aop.2011.06.004}%
  \SIurl{539.084}{695.841}{24.007}{9.962}{https://doi.org/10.1007/s00220-017-2930-x}%
  \SIurl{316.017}{684.882}{238.226}{10.959}{https://doi.org/10.1007/s00220-017-2930-x}%
  \SIurl{354.935}{653.998}{208.156}{9.962}{https://doi.org/10.1088/1751-8121/ab5d4d}%
  \SIurl{316.017}{643.039}{92.871}{10.959}{https://doi.org/10.1088/1751-8121/ab5d4d}%
  \SIurl{363.83}{590.735}{179.952}{10.959}{https://doi.org/10.1103/PhysRevLett.127.260501}%
}
\else
  \PackageWarningNoLine{SI links}{The SI PDF has changed. Regenerate si_links.tex before enabling its links}
  \renewcommand{\SIaddlinks}[1]{}
\fi

\pdfximage{supp_v1.pdf}
\edef\SIpages{\the\pdflastximagepages}


\section*{Supplementary material}

# Supplementary Information for “Imaging two-dimensional magnetic fields by reversing quantum scrambling”


Changhao Li,[1,*] Eliott Rosenberg,[2] Ryan Byrne,[2] Adrian Tan,[2] William J. Zeng,[1] and Pedram Roushan[2,†]

[1] *Unitary Foundation, San Francisco, CA, USA*
[2] *Google Quantum AI, Santa Barbara, CA, USA*


## CONTENTS




[*] changhaoli96@gmail.com
[†] pedramr@google.com

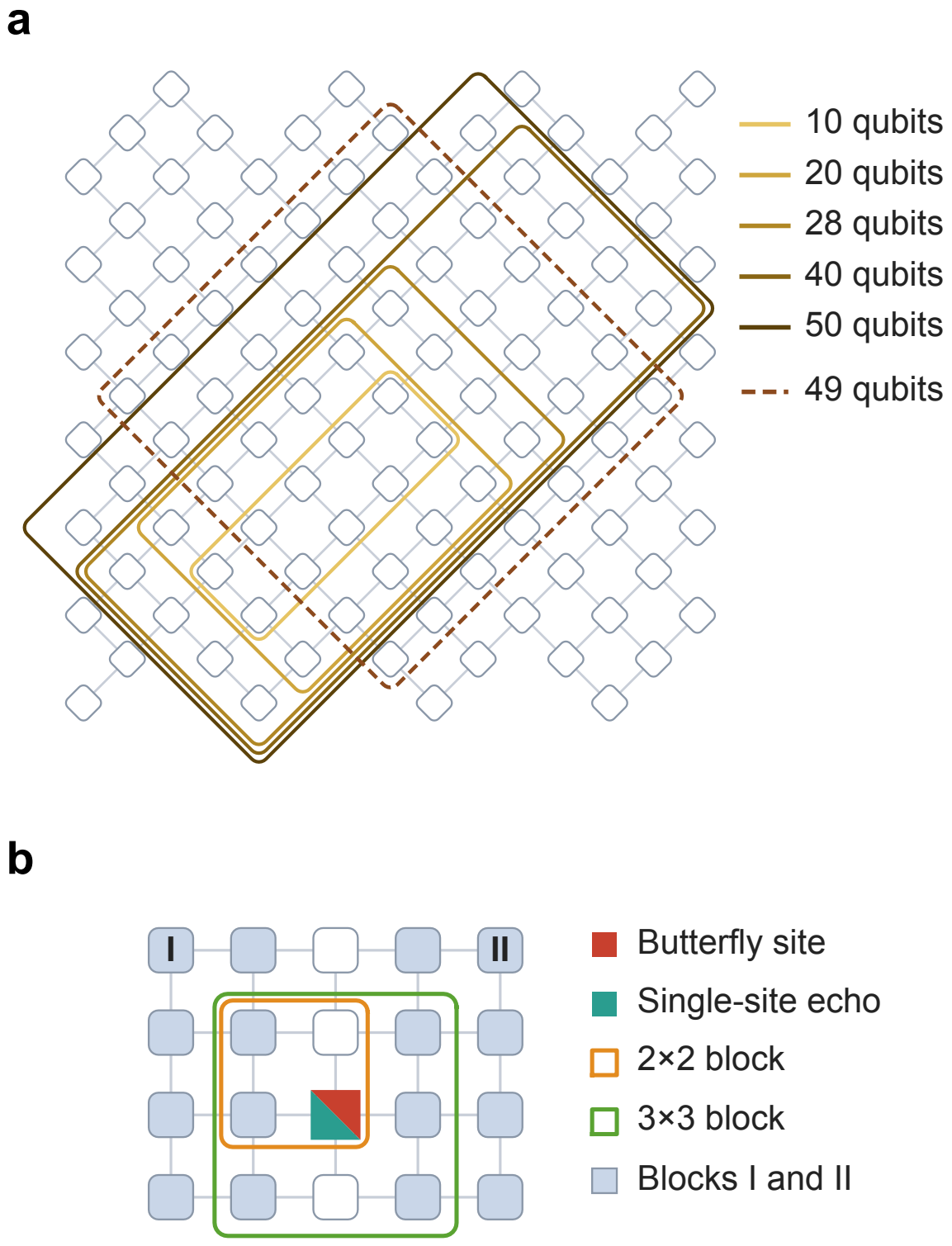


FIG. 1. **Processor layout and grids.** **a**, Qubits (squares) and couplers (lines) of the processor with the five nested grids of 10 to 50 qubits and the 49-qubit grid (dashed). **b**, The 20-qubit grid with the butterfly site, the qubit of the single-site echo, the $2 \times 2$ and $3 \times 3$ blocks of the regional echoes and the blocks I and II of the two-block probes.

# I. OUTLINE

This Supplementary Information is organized as follows. In Section II we describe the processor layout and circuit implementation, then explain the curvature estimators and zero-noise extrapolation. Section III presents additional data on checkerboard recovery, echo scaling, spatial field reconstruction and the entanglement witness. In Section IV we describe the statevector simulations, the construction of references for larger grids, and the comparison with continuous-time evolution. In Section V we derive locality bounds for the butterfly echo protocol and local readout and relate the global echo response to magnetization correlations. We connect the Fisher information matrix of the site fields to the imaging transfer function and derive bounds for the entanglement witness. Sections VI and VII provide the supplementary video captions and the table of symbols.

# II. EXPERIMENTAL DETAILS

## A. Quantum processor and grid placement

The Willow processor consists of 105 frequency-tunable superconducting transmon qubits arranged on a square lattice [1], with 182 tunable couplers connecting nearest neighbors (Fig. 1a). On this processor during the experimental period, the energy relaxation time at the idle operating frequencies had a mean of $T_1 \approx 70\,\mu\mathrm{s}$ (median $74\,\mu\mathrm{s}$). Under simultaneous operation, the single-qubit Pauli error from randomized benchmarking (RB) is 0.044% mean (0.038% median). For the native controlled-phase gates $\mathrm{cphase}(\pm 0.8\,\mathrm{rad})$ benchmarked by parallel two-qubit cross-entropy benchmarking (XEB), the inferred two-qubit gate Pauli error (obtained by removing the single-qubit RB error layer from the two-qubit XEB cycle error and scaling average gate error to Pauli error) is 0.29% mean (0.25% median) (0.30% mean / 0.27% median for $+0.8\,\mathrm{rad}$ and 0.27% mean / 0.22% median for $-0.8\,\mathrm{rad}$). The simultaneous readout assignment error averaged over $|0\rangle$ and $|1\rangle$ across all 105 qubits is 0.83% mean (0.73% median).

For the size series we run the echoes on five nested rectangular grids with dimensions $2 \times 5$, $4 \times 5$, $4 \times 7$, $4 \times 10$ and $5 \times 10$. The 49-qubit grid of the imaging experiments has seven rows of seven qubits, and the frames of main-text Fig. 1 use all 105 qubits. Figure 1b shows the regions of the 20-qubit grid. The butterfly site coincides with the qubit of the single-site echo, and this qubit is also the butterfly site on the grids of 10, 28 and 40 qubits. On the 50-qubit grid we shift the butterfly site by one row to allow the perturbation to spread into two rows on either side (main-text Fig. 2D). Throughout this work, we use $t$ to denote the forward evolution time in units of $1/J$.

We run each circuit as a set of randomized instances (Section II B 4). For the main-text figures, the global echoes of the size series use 50 instances, most other sweeps 24 or 25, and the letters of main-text Fig. 4B and the frames of main-text Fig. 1 use 8. Each instance is measured with 2,000 to 48,000 shots at each setting. Without layer folding, an echo with $n_s$ steps in each half applies $2n_s$ two-qubit gates on each coupler, which amounts to 850 gates on the 85 couplers of the 50-qubit grid at $t = 1$ and to 2,912 gates in the last frame of main-text Fig. 1. At amplification factor $\lambda = 1$ the return probability at zero offset, $P_0(0)$, ranges from 0.74 on 10 qubits at $t = 1$ to 0.003 on 50 qubits at $t = 2$. These values correspond to a loss of 0.2% to 0.4% per two-qubit gate if the entire loss is attributed to these gates. This attribution overestimates their error, since the echoes without couplings already lose 5% to 23% of the shots. Unless a caption states otherwise, error bars are the bootstrap standard deviations defined in Methods.

## B. Circuit construction

### *1. Global echo protocol*

Methods defines one step of the circuit as a rotation of each qubit about the $x$-axis followed by the coupling gates $e^{iJ\Delta t\, Z_i Z_j}$ on all couplers. Up to a global phase,

$$e^{iJ\Delta t\, Z_i Z_j} = e^{iJ\Delta t\, Z_i}\, e^{iJ\Delta t\, Z_j}\, \mathrm{CPHASE}_{ij}(4J\Delta t), \quad (1)$$

where $\mathrm{CPHASE}_{ij}(4J\Delta t)$ multiplies the state $|11\rangle$ of the two qubits by $e^{4iJ\Delta t}$ [2]. A qubit with $z_i$ neighbors thus accumulates the rotation $e^{iz_i J\Delta t\, Z_i}$ in each step. The coupling gates of a step commute, and we execute them in four layers. The couplers along the rows of a grid alternate between two of these layers and the couplers along the columns between the other two, so that the gates of a layer act on disjoint pairs of qubits. The 10-qubit grid has two rows and needs one layer for the couplers along its columns, which leaves three layers.

After the merging of single-qubit gates described in Methods, an echo with $n_s$ steps in each half consists of $2n_s+1$ layers of single-qubit gates that alternate with $2n_s$ blocks of two-qubit layers. Note that the two coupling blocks at the turning point cancel in the ideal circuit, but we execute both in the experiment. At $\delta = 0$ the ideal circuit is the identity while all of its gates are executed, and $P_0(0)$ therefore measures the accumulated effect of the errors. These include the readout errors, for which we apply no correction. The offset $\delta$ enters only through the angle $2(h+\delta)\Delta t$ of the backward $X$ rotations, so that the circuits of a sweep contain identical two-qubit gates.

### *2. Butterfly echo protocol and local readout*

In the butterfly echo protocol the rotation $B$ is merged into the layer of single-qubit gates between the two halves. The butterfly circuit and the null circuit of a randomized instance therefore differ in one single-qubit gate on the butterfly site and contain identical two-qubit gates.

The local readout protocol only has the forward half alone, which consists of $n_s+1$ layers of single-qubit gates and $n_s$ blocks of two-qubit layers, and the rotation into the measurement basis is merged into the last layer. The frames of main-text Fig. 1 are circuits of this type, in which the backward frames add a part of the backward half (Section III A).

### *3. Static fields and probe offsets*

We implement the static field $b_i$ and the probe offset $c_i\delta$ by adjusting the $X$ rotation angles of the global echo circuit (Methods). The static field acts during both halves and the probe offset acts only during backward evolution. Both changes leave the two-qubit gates unchanged and require no additional gates. In the two-block experiment we set both quantities to zero in the column separating the blocks. We choose the offset ranges for the regional, two-block and imaging sweeps from their predicted curvatures so that they span comparable ranges of $P_0/P_0(0)$. For the single-site echo protocol we use a fixed set of offsets extending to $|\delta| = 2J$ at all evolution times to resolve its smaller curvature.

### *4. Randomized compiling, circuit validation and data acquisition*

Methods describes the randomized compiling [3, 4]. We draw a new set of random Pauli gates for each Trotter step and use that set for all three executions in each folded sequence $LL^\dagger L$. On average, half of the controlled-phase gates of an instance have a reversed angle. An instance uses identical random gates at all offsets of a sweep, at both values of $\lambda$ and in the butterfly and null circuits. Each randomized instance thus provides a complete sweep with its own peak position in the joint fit and is resampled as a whole in the bootstrap (Methods). The echoes without qubit couplings contain no two-qubit gates and are not randomized.

On the 10- and 20-qubit grids we validated the compiled circuits by simulation. The return probabilities of compiled instances, including folded circuits, agree with the reference simulation (Section IV A) within $10^{-8}$. For the larger grids we tested the functions that generate the circuits in this way on grids of 9 to 25 qubits, and we verified the numbers of two-qubit gates and of layers in each compiled circuit.

To reduce the effect of processor drift on the fitted maxima used for imaging we group all offsets of one probe pattern in a batch for a few randomized instances at a time. We use this grouping on the 49-qubit grid and on the 50-qubit grid at $t \geq 0.8$. When the offsets of an echo with two-qubit gates span multiple batches we randomize their order or reverse it between passes to reduce distortions of the sweep. We interleave the butterfly and null circuits within batches. We also interleave the two values of $\lambda$ within batches except on the 10- and 20-qubit grids at $t = 1$ where they alternate between blocks of batches.

## C. Curvature estimation

### *1. Window fit and the per-instance joint fit*

We quantify the bias from the finite sweep range by fitting a parabola to the noiseless $\ln P_0$ at the five experimental offsets and comparing the fitted curvature with the exact curvature at zero offset. On the 20-qubit grid it returns between 0.991 and 1.012 of $\chi_F$ at seven evolution times from $t = 0.6$ to 3, and on the 10- and 28-qubit grids at $t = 1$ it returns 1.014 and 1.010 of $\chi_F$. The bias

can also be dependent on probe patterns. For example, for noiseless cosine sweeps on the 20-qubit grid at $t = 0.6$ the ratio of fitted to exact curvature ranges from 1.005 to 1.020 for $|\mathbf{k}| < 2$ rad per site and takes values of 0.91 and 0.95 for the two probes with $|\mathbf{k}| \geq 3$ rad per site.

The fit of the pooled counts assumes one position of the maximum for all randomized instances. In the joint fit each instance has its own signal level and its own position of the maximum, while the curvature and the background are common to all instances. On the 20-qubit grid at $t = 2$ and $\lambda = 1$ the positions of the 50 instances scatter with a standard deviation of $0.014J$, above their shot-noise error of about $0.001J$. Over the five grids at $t = 1$ and the 20-qubit grid at five further evolution times, this standard deviation lies between $0.014J$ and $0.031J$ at $\lambda = 1$. We attribute the displacements to coherent gate errors, which each set of random Pauli gates transforms differently. Pooling instances with displaced maxima broadens the curve. For a Gaussian curve the relative reduction of the curvature is, to leading order, twice the product of the curvature and the variance of the positions, which amounts to 1% to 5% here. In line with this estimate, the joint fit returns a curvature 0.3% to 3.7% above that of the pooled fit at $\lambda = 1$. After the extrapolation to zero noise the two fits differ by 0.2% to 5.4%. In each sweep this difference is smaller than the uncertainty of the pooled value, and neither fit is consistently closer to the noiseless references. We report the pooled fit.

### *2. Fit to the noiseless curve for single-site and regional echoes*

The return probability of the single-site echo stays well above zero even at large offsets and is asymmetric in $\delta$. A quadratic fit to $\ln P_0$ therefore describes the measured sweep poorly. For the single-site and regional echoes, we compute the noiseless return probability on a dense grid of offsets extending beyond the measured range and interpolate between the calculated points.

We fit the measured return probabilities to this curve by weighted least squares using binomial uncertainties. The fit has four free parameters, which determine the amplitude, the constant background, the position of the maximum and the rescaling of the $\delta$ axis. We obtain the measured curvature by multiplying the noiseless curvature by the square of the fitted rescaling factor. This procedure assumes that gate errors preserve the shape of the curve after these adjustments and avoids the bias from approximating $\ln P_0$ by a parabola. For the single-site echo protocol, $P_0$ varies slowly over the measured range, so the fitted rescaling factor is strongly correlated with the background. Its curvature $\chi_{\mathrm{center}}$ is therefore less precise than that of the region echo protocols, with relative uncertainties of 3% to 7%.

### *3. Butterfly-echo estimator*

The return probability of the butterfly echo protocol is $P_0 = |\langle\psi(h+\delta)|B|\psi(h+\delta)\rangle|^2$. Since $B = \cos(\phi_B/2)I - i\sin(\phi_B/2)X_a$,

$$P_0 = \cos^2(\phi_B/2) + \sin^2(\phi_B/2)\,\langle X_a\rangle^2, \tag{2}$$

where the expectation value refers to $|\psi(h+\delta)\rangle$. The butterfly echo protocol thus reads one local expectation value of the forward state, and $\delta$ enters through $\langle X_a\rangle^2$ alone. We use $\phi_B = 5\pi/6$ in the sweeps of main-text Figs. 2D and 3A. The noiseless return probability $p = P_0(0)$ ranges from 0.076 to 0.097 at this angle. A $\pi$ rotation would give $P_0(0) = \langle X_a\rangle^2$ between 0.009 and 0.032. At zero offset we divide the measured butterfly return probability by that of the null circuit and find a ratio 0.007 to 0.021 above the noiseless value $p$ (uncertainties of 0.003 to 0.006). This excess is 7% to 25% of $p$ and is comparable to the ideal return probability $\langle X_a\rangle^2$ at $\phi_B = \pi$. We attribute it to a background from gate errors that remains after normalization by the null circuit.

In a noiseless echo, a $\pi$ rotation maximizes the Fisher information about $\langle X_a\rangle^2$ obtained from the return probability (see also Ref. [5]). For our field sweeps, increasing the rotation angle from $5\pi/6$ to $\pi$ would increase the Fisher information per shot about $\delta$ by a factor of $1 + \cot^2(5\pi/12)/\langle X_a\rangle^2$ in the limit $\delta \to 0$. This factor ranges from 3 to 9 across the seven evolution times on the 20-qubit grid in main-text Fig. 3A. The resulting Fisher information is at most $4\chi_F/90$ at each of these times. The bound in Section V B applies to any choice of $B$.

### *4. Free-spin calibration*

Without two-qubit gates the echo factorizes into single qubits. Each qubit is rotated about the $x$-axis by $-2h\Delta t$ in each forward step and by $2(h+\delta)\Delta t$ in each backward step, which leaves a net rotation by $2\delta t$. Hence $P_0 = \cos^{2n}(t\delta)$ for any $h$, with the curvature $nt^2$ at $\delta \to 0$. These echoes benchmark the fit together with the single-qubit rotations and the readout. Section III B reports their results.

### *5. Readout beyond the return probability*

The return probability groups all nonzero bitstrings into a single outcome. At finite offsets the relative frequencies of these bitstrings can change with $\delta$ and carry information that this grouping discards. In the Gaussian model of Section V A the Fisher information from the return probability approaches $4\chi_F$ as $\delta \to 0$ for $P_0(0) = 1$ (Fig. 2a). It falls to 58% and 31% of this value at $\chi_F\delta^2 = 1$ and 2 respectively. These offsets are close to the inner and outer points of the experimental sweeps. A lower $P_0(0)$ further reduces the information near zero offset.

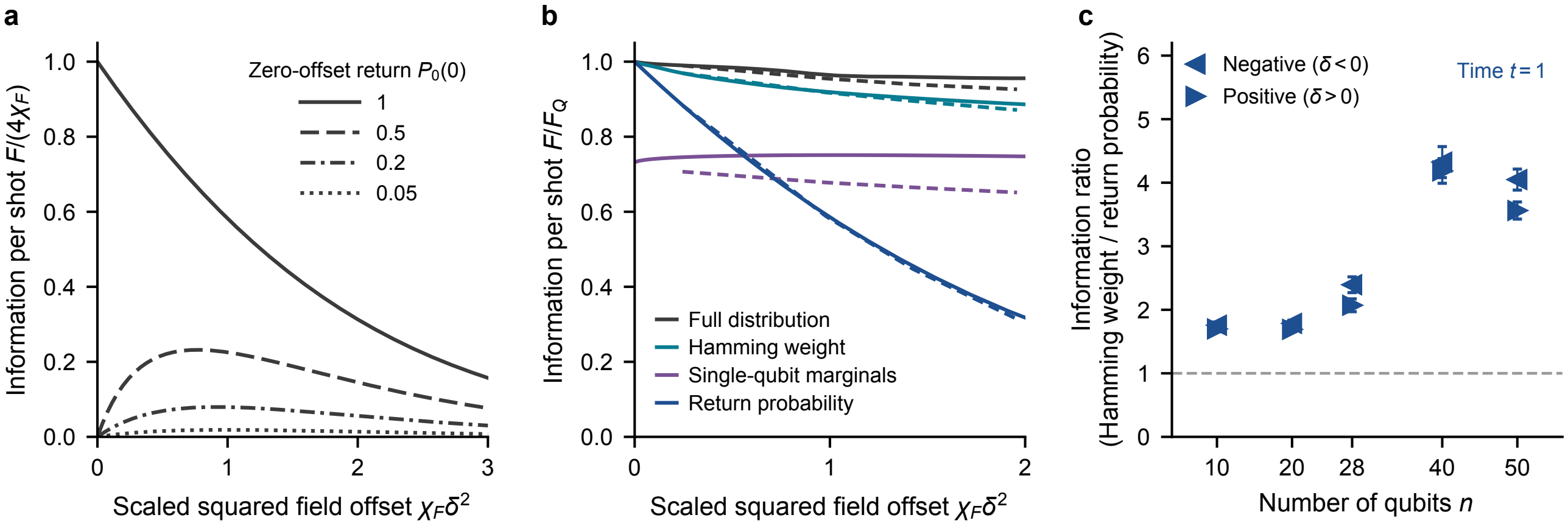


FIG. 2. **Readouts of the global echo protocol.** **a**, Fisher information per shot from the return probability in units of $4\chi_F$ for four values of $P_0(0)$ in the Gaussian model $P_0(\delta) = P_0(0)e^{-\chi_F\delta^2}$. **b**, Fisher information per shot for four readouts of the noiseless 20-qubit circuit at $t = 2$ normalized by the quantum Fisher information at each offset. Solid and dashed lines show positive and negative offsets respectively. **c**, Measured ratio of Hamming-weight to return-probability information at $t = 1$ and $\lambda = 1$ from measurements at the two outermost offsets on each side of the sweep. Error bars show bootstrap standard deviations over randomized instances.

We recover much of this information by counting the ones in each bitstring to obtain its Hamming weight. In the noiseless 20-qubit circuit at $t = 2$ the Hamming-weight distribution captures 87% to 92% of the quantum Fisher information at the sweep offsets (Fig. 2b). This is close to the 93% to 96% obtained from the full bitstring distribution. The single-qubit marginals combined with their covariance capture 65% to 75%.

We experimentally compare the two readouts between the outermost pair of offsets on each side of the sweep. For two offsets $\delta_1$ and $\delta_2$ we estimate the Fisher information per shot as

$$\frac{2}{(\delta_2 - \delta_1)^2} \sum_o \frac{\left[P(o \mid \delta_2) - P(o \mid \delta_1)\right]^2}{P(o \mid \delta_2) + P(o \mid \delta_1)},$$

where $P(o \mid \delta)$ is the probability of outcome $o$ at offset $\delta$. This estimate approaches the Fisher information as the separation between the offsets tends to zero. At $t = 1$ and $\lambda = 1$ the ratio of Hamming-weight to return-probability information is 1.7 to 1.8 on 10 and 20 qubits and 3.6 to 4.3 on 40 and 50 qubits (Fig. 2c). This can be explained by the following. When all-zero returns are rare the binary Fisher information is approximately $(\partial_\delta P_0)^2/P_0$. For a Gaussian return curve $P_0(\delta) = P_0(0)e^{-\hat{\chi}\delta^2}$ this expression is proportional to $P_0(0)$ at fixed offset and curvature. The Hamming-weight readout can still extract information from shots that fail to return because the relative frequencies of different nonzero weights vary with $\delta$. The main-text global-echo results use the return probability.

## D. Zero-noise extrapolation

### *1. Layer folding*

Methods defines the folding of a layer [6] and the extrapolation [7–9]. Each layer of a Trotter step occurs $2n_s$ times in an echo. We fold a fraction $f$ of these occurrences of each layer, where $1/f$ is an integer that divides $2n_s$, which gives the noise amplification factor $\lambda = 1 + 2f$. We execute a folded two-qubit layer three times with alternating signs of its angles and a folded layer of $X$ rotations as separate layers of rotations. Folding multiplies the number of two-qubit gates by $\lambda$ exactly and the number of layers by $\lambda$ within 5%.

For the zero-noise extrapolation, besides the no amplification case ($\lambda = 1$), we choose the second amplification factor $\lambda_2 = 2$ on the 10- and 20-qubit grids at $t = 1$. For the other grid sizes and evolution times, we choose the allowed value closest to 1.4. On the 20-qubit grid, this gives $\lambda_2 = 4/3$ at $t = 0.6$ and 2.4, and $\lambda_2 = 9/7$ at $t = 1.4$.

### *2. Curvature attenuation by noise*

At $\lambda = 1$ the fitted curvature lies 3% to 28% below the noiseless value (Section III B). We simulate echoes at $t = 2$ with a fixed probability of a Pauli error on each qubit after each circuit step (Fig. 3a). The fitted curvature decreases with the error probability. Three-point linear fits extrapolate to within 0.5% of the noiseless curvature on 9, 12 and 16 qubits and to $1.031 \pm 0.025$ times the noiseless curvature on 20 qubits. A fit to the lowest two error probabilities mimics extrapolation from $\lambda = 1$ and $\lambda = 2$ and gives $1.024 \pm 0.030$ times the noiseless curvature

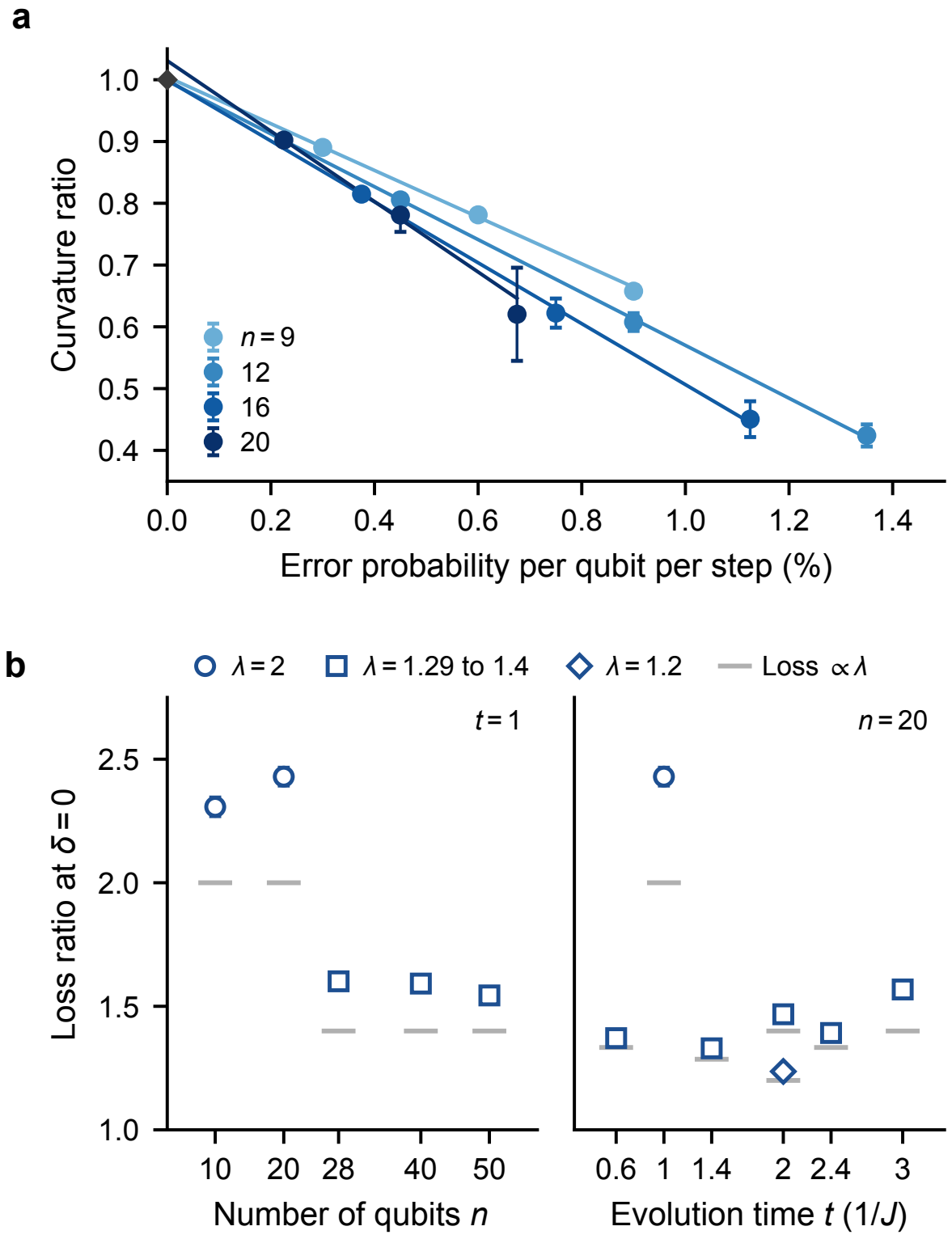


FIG. 3. **Curvature attenuation and noise amplification.** **a**, Fitted curvature relative to its noiseless value for simulations with stochastic Pauli errors at $t = 2$. Lines are weighted linear fits to the three nonzero error probabilities extrapolated to zero. The diamond marks the noiseless value. Error bars show standard errors over groups of error realizations. **b**, Measured zero-offset return loss $-\ln P_0(0)$ at noise amplification $\lambda$ relative to its value at $\lambda = 1$. Gray bars mark the reference for loss proportional to $\lambda$. Error bars are bootstrap standard deviations over randomized instances.

on 20 qubits. Linear extrapolation thus corrects most of the curvature attenuation caused by stochastic Pauli errors in these simulations. To first order in the error probability, the shape of the sweep changes only through the shots that return to $|0\rangle^{\otimes n}$ despite an error. Since the fitted curvature decreases, their return probability depends on $\delta$ more weakly than the ideal curve.

#### 3. *Comparison of extrapolation models*

The accuracy of zero-noise extrapolation depends on the information dynamics of the circuit and the choice of observable [10]. To test whether folding amplifies noise in proportion to $\lambda$ on the processor we compare the measured loss $-\ln P_0(0)$ at each $\lambda$ with its value at $\lambda = 1$ (Fig. 3b). Stochastic gate errors would multiply it by at most $\lambda$, since folding does not amplify readout errors. The measured loss grows faster. At $\lambda = 2$ its ratio to the loss at $\lambda = 1$ exceeds $\lambda$ by 15% and 21%. At $\lambda = 1.4$ the excess is 10% to 14% on the grids of 28 to 50 qubits and on 20 qubits at $t = 3$. In the other sweeps on 20 qubits it is 3% to 5%. The excess grows with $\lambda$. Additional sweeps at $\lambda = 1.4$ on the 10- and 20-qubit grids at $t = 1$ show an excess of 4% and 1%, compared with 15% and 21% at $\lambda = 2$. A possible origin is the coherent addition of gate errors within a folded layer, whose three executions share their random Pauli gates (Section II B 4).

As an alternative we extrapolate the curvature linearly in the measured loss, which replaces $\lambda_2$ by the loss ratio. On the five grids at $t = 1$ this extrapolation returns values 0.1% to 2.0% below the noiseless references, whereas the extrapolation in $\lambda$ returns values up to 2.9% above them. On 20 qubits the two extrapolations differ by less than 4% up to $t = 2.4$ and by 9% at $t = 3$. We use the extrapolation in $\lambda$ in this work. These differences indicate the size of its systematic uncertainty, which the error bars do not include. The extrapolation multiplies the statistical error of the curvature at $\lambda = 1$ by $\lambda_2/(\lambda_2 - 1)$, which grows as $\lambda_2$ approaches one. The choice of $\lambda_2$ balances this factor against the excess loss.

## III. ADDITIONAL DATA

### A. Checkerboard image recovery

Figure 1 of the main text shows the expectation value $\langle Z_i \rangle$ of each qubit while a checkerboard image is scrambled and recovered on the 105-qubit processor. Here we describe how these frames are measured and corrected, present the purity and the local quantum Fisher information obtained from them, and report the recovered image on smaller grids and at other evolution times.

The image assigns to the qubit $i$ at the integer coordinates $(x_i, y_i)$ the sign $(-1)^{x_i+y_i}$, which alternates between neighboring qubits. We write it by preparing the qubits with the sign $-1$ in $|1\rangle$ and the others in $|0\rangle$, and then apply the Trotter steps of duration $\Delta t = 0.2/J$ at the field $h = 3J$ defined in Methods. A forward frame stops after $n_f$ forward steps, with $n_f = 0, 1, \ldots, n_s$, and a backward frame applies all $n_s$ forward steps followed by $n_b$ backward steps. Each frame is a separate circuit that ends with the readout of all qubits. On the processor we use $n_s = 8$, which gives 17 frames with the turning point at $t = n_s \Delta t = 1.6$. The 105 qubits are connected by 182 couplers, so that the last frame contains 2,912 two-qubit gates.

We note that without couplings each forward step rotates a qubit by $-2h\Delta t$ about the $x$-axis, and this precession would modulate $\langle Z_i \rangle$ from frame to frame. Before the readout we therefore rotate each qubit about the $x$-axis by the angle that undoes the precession of the steps not yet reversed, which number $n_f$ in a forward frame and $n_s - n_b$ in a backward frame. With the couplings switched off, each frame would then display the written image, so that any change of the image originates from the couplings or from errors. We measure each frame in the $X$, $Y$ and $Z$ bases, which gives the Bloch vector

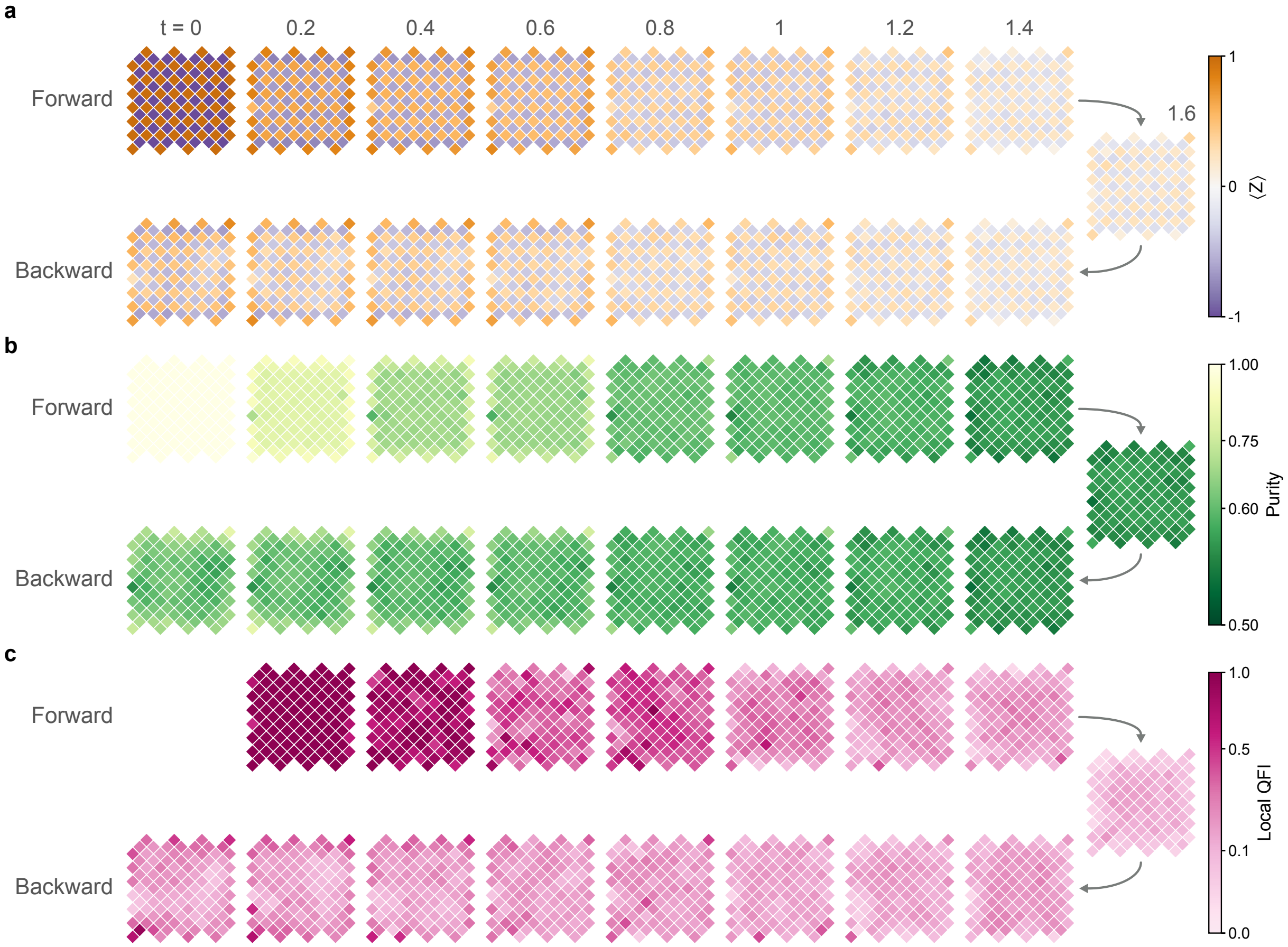


FIG. 4. **Image, single-qubit purity and local QFI on the 105-qubit processor.** **a**, Expectation value $\langle Z_i \rangle$ of each qubit after the readout rotation described in the text. **b**, Purity of the single-qubit states. **c**, Local QFI of equation (4) in units of the free-spin value. In each panel the upper row holds the forward frames, labeled by their evolution time in units of $1/J$, the frame at the right is the turning point at $t = 1.6$, and the lower row holds the backward frames, each placed under the forward frame that it would reproduce under a perfect reversal. Each qubit is drawn as a diamond on the processor layout rotated by $45^\circ$. Values are corrected for SPAM errors. In **c**, values above one are drawn at the top of the color scale, and the first frame is left empty because no field has acted.

$\mathbf{r}_i = (\langle X_i \rangle, \langle Y_i \rangle, \langle Z_i \rangle)$ of each qubit. Each circuit is executed as 8 randomized instances with 4,000 shots per instance.

State-preparation and measurement (SPAM) errors reduce the measured expectation values and we describe them for qubit $i$ by the probability $p_{0,i}$ of reading 1 when the qubit is in $|0\rangle$ and the probability $p_{1,i}$ of reading 0 when it is in $|1\rangle$. A measured expectation value of a Pauli operator $\sigma$ is then related to the true one by

$$\langle \sigma \rangle_{\text{meas}} = (1 - p_{0,i} - p_{1,i}) \langle \sigma \rangle + (p_{1,i} - p_{0,i}). \tag{3}$$

The frame with $n_f = 0$ contains no evolution and gives, for each qubit, the error for the state in which it was prepared. This error is about 0.3% for $|0\rangle$ and between 1.3% and 1.7% for $|1\rangle$, where it includes the gate that flips the qubit. We infer the other error probability by assuming that each qubit's $|1\rangle$ error exceeds its $|0\rangle$ error by the measured difference of approximately 0.01 between the two sublattice averages. We then invert equation (3) for the three components of $\mathbf{r}_i$ in all frames [11]. The correction raises the contrast of the last frame by 0.9% to 2.0% of its value.

Then, from the corrected Bloch vectors we obtain the image, the single-qubit purity and the local QFI. The contrast of a frame is the average of $(-1)^{x_i+y_i} \langle Z_i \rangle$ over the qubits and is one for the written image. The purity of the reduced single-qubit state is $\operatorname{Tr} \rho_i^2 = (1 + |\mathbf{r}_i|^2)/2$. To estimate the local QFI for a uniform field, we add $\delta_{\text{f}}$ to $h$ during the forward steps and measure the Bloch vectors $\mathbf{r}_i^{\pm}$ at $\delta_{\text{f}} = \pm\delta_{\text{f},0}$, with $\delta_{\text{f},0} = 0.03J$ and 15,000 shots per randomized instance. We use $(\mathbf{r}_i^+ + \mathbf{r}_i^-)/2$ for the Bloch vector at zero field offset and $(\mathbf{r}_i^+ - \mathbf{r}_i^-)/(2\delta_{\text{f},0})$ for its derivative with respect to $\delta_{\text{f}}$. The single-qubit QFI is [12]

$$F_i = |\partial_{\delta_{\text{f}}} \mathbf{r}_i|^2 + \frac{(\mathbf{r}_i \cdot \partial_{\delta_{\text{f}}} \mathbf{r}_i)^2}{1 - |\mathbf{r}_i|^2}. \tag{4}$$

We subtract the contribution of shot noise to the squared

quantities and quote $F_i$ in units of its value for free spins, which is $4(n_f \Delta t)^2$ in a forward frame and $4t^2$ in a backward frame.

Figure 4 shows the three quantities across the processor. The contrast falls from 1 to 0.22 at the turning point and recovers to 0.49 in the last frame (Fig. 4a). The mean purity decreases from 1 to 0.55 and returns to 0.63 (Fig. 4b), indicating nearly maximally mixed single-qubit states at the turning point. In separate measurements with $n_s = 10$ on grids of 20 to 105 qubits, we find turning-point mean purities between 0.51 and 0.53, close to 0.516 for the noiseless 20-qubit circuit. We remark that the recovery during backward evolution and the comparison with noiseless dynamics support entanglement generated by coherent dynamics as a source of this local mixing. The ideal circuit gives equal single-qubit purities for the checkerboard state and the $|0\rangle^{\otimes n}$ state used in the main-text echoes. Flipping one sublattice reverses $J$, and the resulting circuit is related to the original by complex conjugation and local $Z$ gates. The corresponding values of $\langle Z_i \rangle$ differ by the checkerboard sign $(-1)^{x_i+y_i}$.

We can also compare each backward frame with the forward frame after $n_s - n_b$ steps that ideal reversal would reproduce. The backward circuit contains $2n_b$ additional steps, and their contrast ratio decreases from 0.97 at $n_b = 1$ to 0.49 at $n_b = 8$. In the last frame, the mean contrast is 0.45 for qubits with four neighbors, 0.54–0.59 for two or three, and 0.75 for one. This trend is consistent with the higher two-qubit gate counts on more connected qubits.

The local QFI follows a similar pattern (Fig. 4c). After the first step, it exceeds the free-spin value on 99 of the 105 qubits, with a mean of 2.4. The couplings produce this enhancement by transferring the field response of neighboring qubits to each qubit. The mean then falls to 0.09 at the turning point and recovers to $0.21 \pm 0.01$ in the last frame. Across the 105 qubits in the last frame, the local QFI correlates with the squared recovered contrast $[(-1)^{x_i+y_i}\langle Z_i \rangle]^2$, with a correlation coefficient of 0.80. This relation is consistent with a field response reduced along with the recovered contrast, since the local QFI is quadratic in that response. The ratio of the mean local QFI to the mean squared contrast is 0.84. This is close to the range 0.85–0.87 returned by our estimator for a perfect reversal in the noiseless 20-qubit circuit. Even for perfect reversal, the estimator remains below one because the difference between the two field values misses information carried by terms quadratic in $\delta_{\mathrm{f}}$.

We repeated the measurement on smaller grids and at different evolution times (Table I). The recovered contrast decreases with the evolution time and with the number of qubits. The 49- and 50-qubit grids differ in shape and recover equal contrasts within their uncertainties. The dependence on the grid size at a fixed time arises because the recovery of a qubit is limited by the gate errors inside its light cone, which extends into the added qubits. The 20 qubits of the smallest grid accordingly recover a contrast of 0.58 when the sequence runs on them alone and about 0.33 when it runs on the whole processor with $t = 2$. We also provide related Supplementary Videos as in Sec. VI.

TABLE I. **Recovered contrast of the checkerboard image.** Contrast of the last frame for an evolution time $t$ with $n_s$ steps in each half on a grid of $n$ qubits, together with the number of two-qubit gates in that frame. Values are SPAM-corrected and the uncertainties are standard errors over the 8 randomized instances.

| $t$ | $n_s$ | $n$ | two-qubit gates | recovered contrast |
| --- | --- | --- | --- | --- |
| 1.0 | 5 | 20 | 310 | 0.832(5) |
| 1.0 | 5 | 50 | 850 | 0.778(5) |
| 1.6 | 8 | 105 | 2,912 | 0.487(3) |
| 2.0 | 10 | 20 | 620 | 0.579(4) |
| 2.0 | 10 | 49 | 1,680 | 0.430(5) |
| 2.0 | 10 | 50 | 1,700 | 0.429(6) |
| 2.0 | 10 | 63 | 2,200 | 0.411(5) |
| 2.0 | 10 | 105 | 3,640 | 0.363(5) |
| 3.0 | 15 | 49 | 2,520 | 0.149(3) |
| 3.0 | 15 | 105 | 5,460 | 0.111(4) |

## B. Additional data for the size, time and field series

### 1. Size and time dependence of the echoes

We obtain the global-echo values of main-text Figs. 2D and 3A from sweeps of the return probability at two noise amplification factors. Figure 5 shows the sweeps at $\lambda = 1$ with their return probability at zero offset, $P_0(0)$ ranging from 0.74 to 0.067. We extrapolate the fitted curvature linearly to zero noise (Fig. 6). At $\lambda = 1$, the curvature remains 5% to 12% below the noiseless value across the five grids while $P_0(0)$ decreases by a factor of eleven. On 20 qubits at $t = 3$, the curvature deficit reaches 28%. Gate errors mainly reduce the return probability while largely preserving the sweep shape, allowing curvature measurements at 50 qubits. As shown in Fig. 6, the extrapolated values agree with the noiseless references within 3% on the five grids and within 5% at the six evolution times except at $t = 1.4$, where the value is 12% low with an uncertainty of 12%.

We also calibrate the free-spin value $nt^2$ with echoes that omit the two-qubit gates (Methods). The fitted curvatures agree with $nt^2$ within 2% on the five grids and at four evolution times (Fig. 7). The parabolic fit to the exact curve $\cos^{2n}(t\delta)$ yields a curvature between 1.006 and 1.029 times $nt^2$.

We obtain the butterfly-echo values of main-text Figs. 2D and 3A from the relative slope $s$ defined in Methods. Figure 8a shows the return probabilities of the butterfly circuit and of the null circuit on 28 qubits at $t = 1$, and Fig. 8b shows their ratio with the quadratic fit. We apply the quadratic fit to the noiseless ratio over the experimental offset range. This gives $s = -0.80$, con-

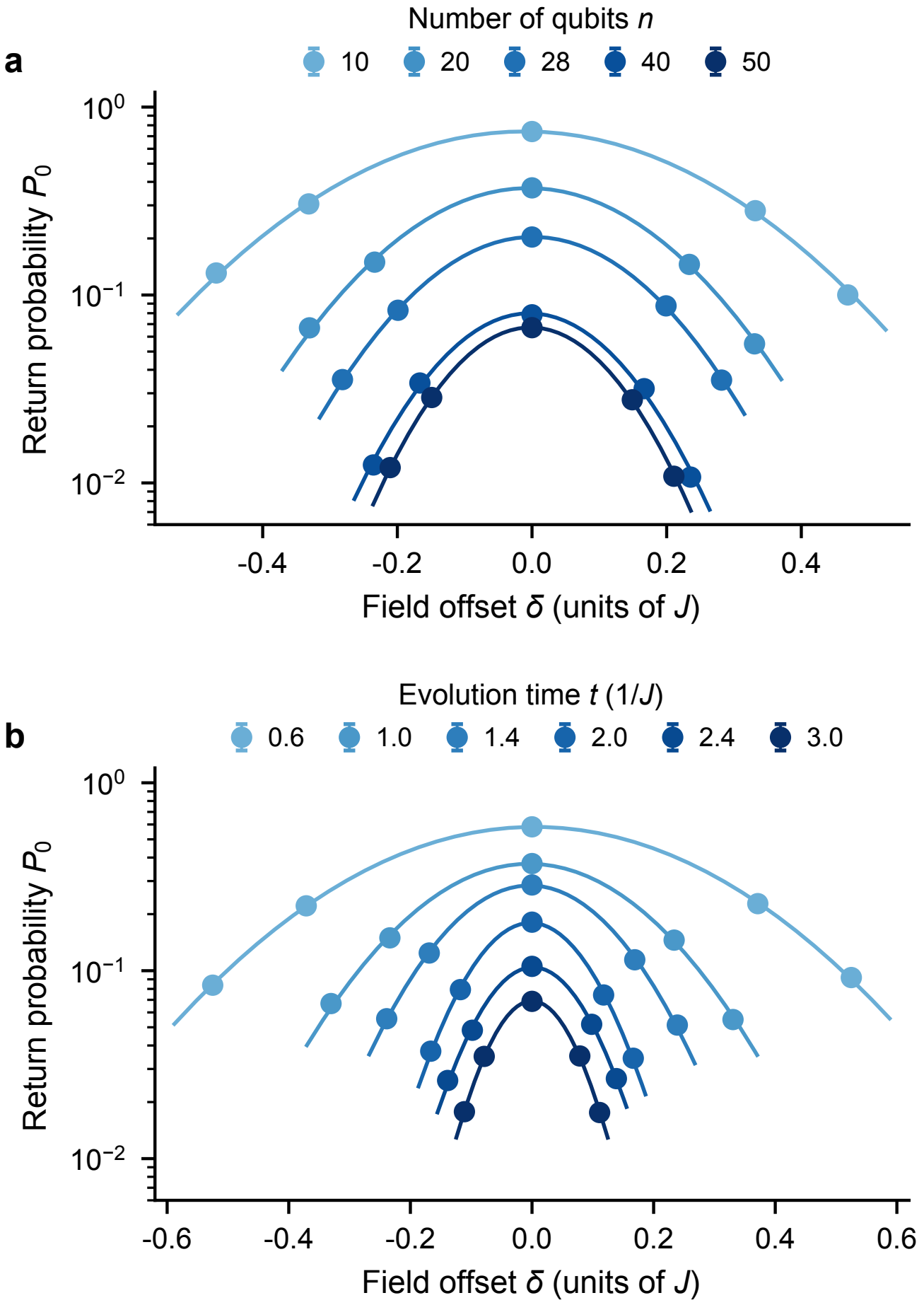


FIG. 5. **Return-probability sweeps of the global echo protocol.** **a**, Return probability $P_0$ against the field offset $\delta$ (in units of $J$) on the grids of $n = 10$ to 50 qubits at $t = 1$. **b**, The 20-qubit grid at six evolution times. All sweeps are taken at $\lambda = 1$. Lines are parabolic fits to $\ln P_0$ after subtracting independently measured background. The shot-noise error bars are smaller than the markers.

sistent with the measured $-0.84 \pm 0.09$. On the five grids the measured slopes agree with the noiseless ones within 12%. As shown in main-text Fig. 3A, we further measured various evolution times on the 20-qubit grid. In Fig. 8c, we show that these slopes follow the oscillation of the noiseless values and reach between 0.62 and 1.05 of them. Since the Fisher information is quadratic in $s$, the values in main-text Fig. 3A lie below the noiseless ones by up to a factor of 2.6.

### *2. Readouts and light cone of butterfly echo protocol*

The return probability is one of many measurements on the state $|\psi_B\rangle$ of the butterfly echo protocol, and we examine how far the comparison of main-text Fig. 2D depends on this choice (Fig. 9). For noiseless circuits at $t = 1$ and $\delta = 0$ we compute the Fisher information per

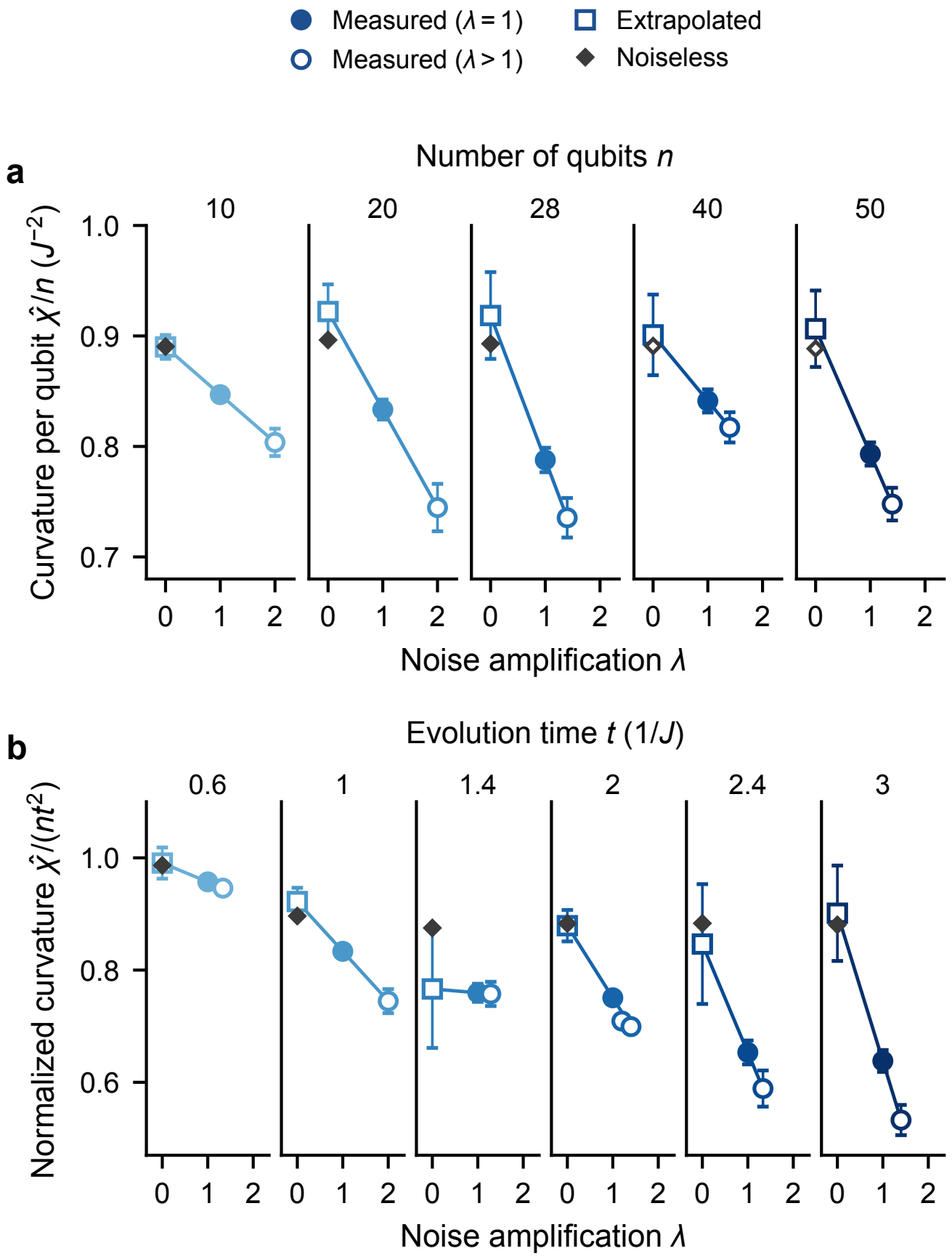


FIG. 6. **Extrapolation of the curvature to zero noise.** **a**, Fitted curvature of the global echo divided by $n$ against the noise amplification factor $\lambda$ at $t = 1$. **b**, Fitted curvature divided by $nt^2$ on the 20-qubit grid at six evolution times (three $\lambda$ values measured for $t = 2$). Circles are measured values, filled at $\lambda = 1$. Squares are the linear extrapolations to $\lambda = 0$. Diamonds are noiseless values, open where they are constructed from smaller grids. Error bars are standard deviations over a bootstrap of the randomized instances.

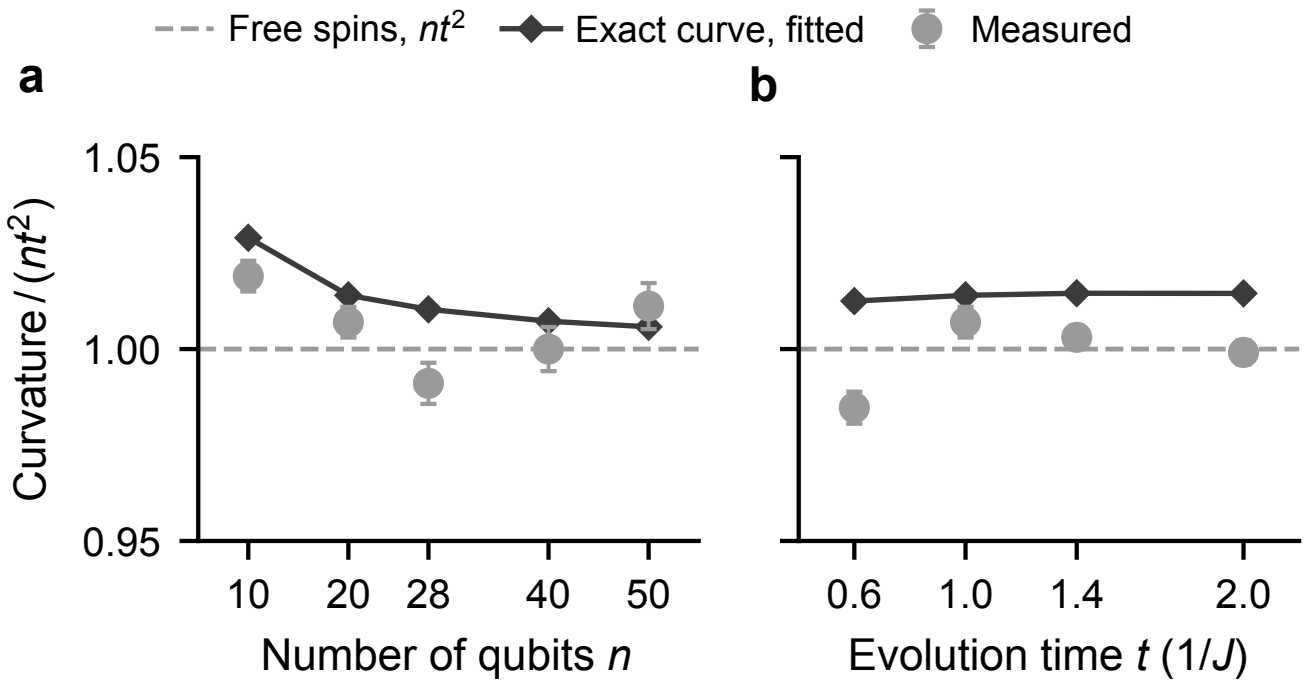


FIG. 7. **Free-spin calibration.** Fitted curvature of the echo without two-qubit gates divided by $nt^2$. **a**, The five grids at $t = 1$. **b**, The 20-qubit grid at four evolution times. Circles are measured values with shot-noise error bars. Diamonds show the parabolic fit applied to the exact curve $\cos^{2n}(t\delta)$.

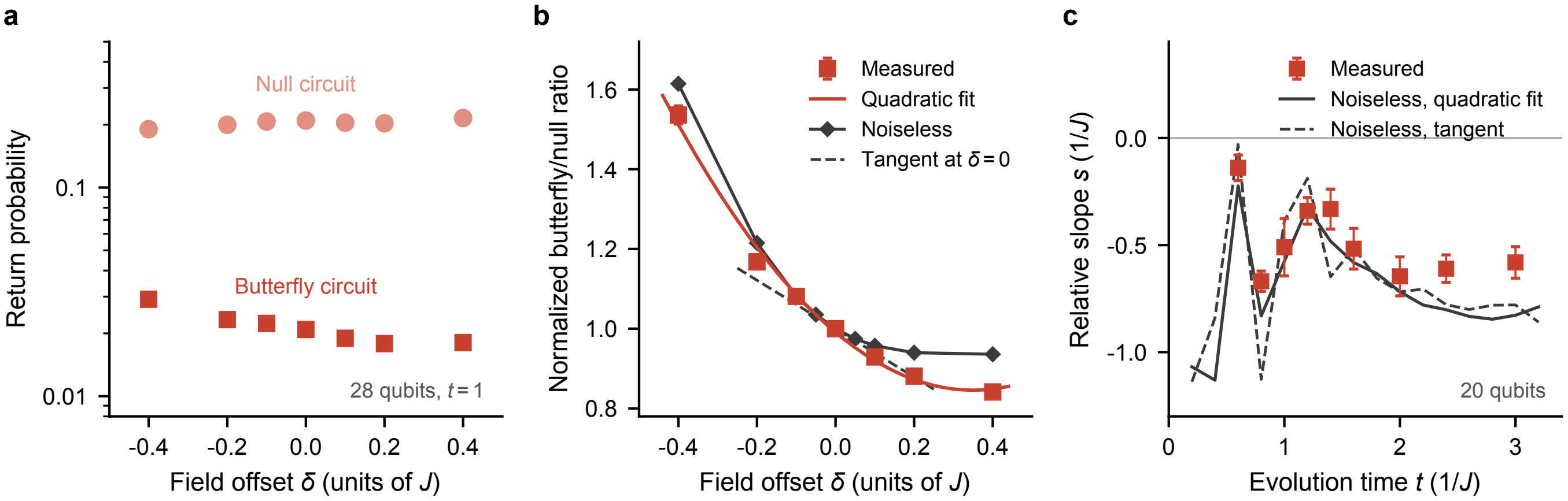


FIG. 8. **Relative slope of the butterfly echo.** **a**, Return probabilities of the butterfly circuit and of the null circuit on the 28-qubit grid at $t = 1$. **b**, Their ratio normalized to its value at $\delta = 0$, with the quadratic fit, the noiseless values (diamonds) and the tangent of the noiseless curve at $\delta = 0$ (dashed). **c**, Relative slope $s$ on the 20-qubit grid, with noiseless estimates from quadratic fits to the ratios (solid) and tangents around $\delta = 0$ (dashed). Error bars are binomial standard errors in **a**, propagated shot-noise errors in **b**, and bootstrap standard deviations over randomized instances in **c**.

shot of the number of ones in a bitstring, that of the full distribution of the bitstrings and the quantum Fisher information $F_Q[\psi_B]$, the upper limit of any measurement (Section V B). On the 20-qubit grid $4\chi_F$ exceeds $F_Q[\psi_B]$ by a factor of 5.8, the value of the full distribution by 8.7 and that of the number of ones by 24. For the return probability this factor amounts to more than three orders of magnitude. Beyond 20 qubits we construct these three values from exact results on smaller grids. On the grids with four rows $F_Q[\psi_B]$ increases by 5% from 20 to 28 qubits and by 0.3% from 28 to 40 qubits, whereas $4\chi_F$ doubles (Fig. 9b). The constructed reference on the 50-qubit grid gives a ratio of 12 between $4\chi_F$ and $F_Q[\psi_B]$. The global echo protocol thus holds more information than any readout of the butterfly echo protocol. At fixed depth, Theorem 1 in Sec. V bounds $F_Q[\psi_B]$ independently of $n$.

The noiseless comparison shows that the butterfly bitstrings carry more information about the field offset than the all-zero return probability. In the experiment, circuit errors also produce flipped bits. We use the null circuit, which ideally returns all zeros, as a reference for these errors. First, we test how well the null-circuit errors account for the measured distribution of the number of ones. We flip each bit in a noiseless butterfly output wherever a measured null bitstring has a one. On 20 qubits at $\delta = 0$, this reduces the total variation distance to the measured distribution from 0.30 to 0.02 without adjustable parameters (Fig. 9a). Second, we use the null circuit to estimate the field response of individual qubits. For each qubit $j$ within three sites of the butterfly site, we estimate the corrected flip probability as $(1 - \langle Z_j \rangle_{\text{butterfly}} / \langle Z_j \rangle_{\text{null}})/2$. A quadratic fit over seven offsets gives its value and slope at $\delta = 0$. We estimate the Fisher information of each qubit from these quantities, subtracting the slope variance from the squared slope. The sum of these marginal estimates, which neglects correlations, ranges from 0.20 to 0.30 across the five grids and agrees with the noiseless values of 0.19 and 0.25 on 10 and 20 qubits. It is 3 to 22 times the information from the butterfly return probability and remains more than two orders of magnitude below the global-echo value $4\hat{\chi}_F$ (Fig. 9b).

The readout qubit by qubit also provides an image of how far the butterfly perturbation spreads. To map its light cone, we measure the butterfly and null circuits at $\delta = 0$ on all 105 qubits, with the butterfly site near the center of the processor. We vary the number of steps in each half from $n_s = 1$ to 8 and use 12 randomized instances of each circuit with 10,000 shots per instance. We divide the corrected flip probabilities by $\sin^2(\phi_B/2)$ to estimate those for a full flip at the butterfly site $a$, corresponding to the state $U^\dagger X_a U |0\rangle^{\otimes n}$ (Fig. 10a).

The flip probability vanishes outside the cone of the circuit. The operator $U^\dagger B U$ acts within $n_s$ sites of the butterfly site (Section V B), so that a qubit farther away cannot be flipped. For $t \leq 1.4$, the measured mean outside the cone is consistent with zero and stays below 0.002 in magnitude. At $t = 1.6$, the cone covers all 105 qubits. Within the cone, the flip probability falls steeply with distance from the butterfly site (Fig. 10b). For $t \leq 0.6$, the cone contains at most 25 qubits, and exact simulations restricted to these qubits reproduce the measured averages at each distance within 4%. Normalization by the null circuit removes the attenuation of $\langle Z_j \rangle$ common to both circuits. Residual readout asymmetry lowers the inferred flip probabilities by 1% to 2% (Section III A). Summing the flip probabilities over the processor gives the mean number of flipped qubits, which grows from 1.1 at $t = 0.2$ to $6.1 \pm 0.3$ at $t = 1.6$.

We define the front as the distance at which the average flip probability falls through a fixed level (Fig. 10c).

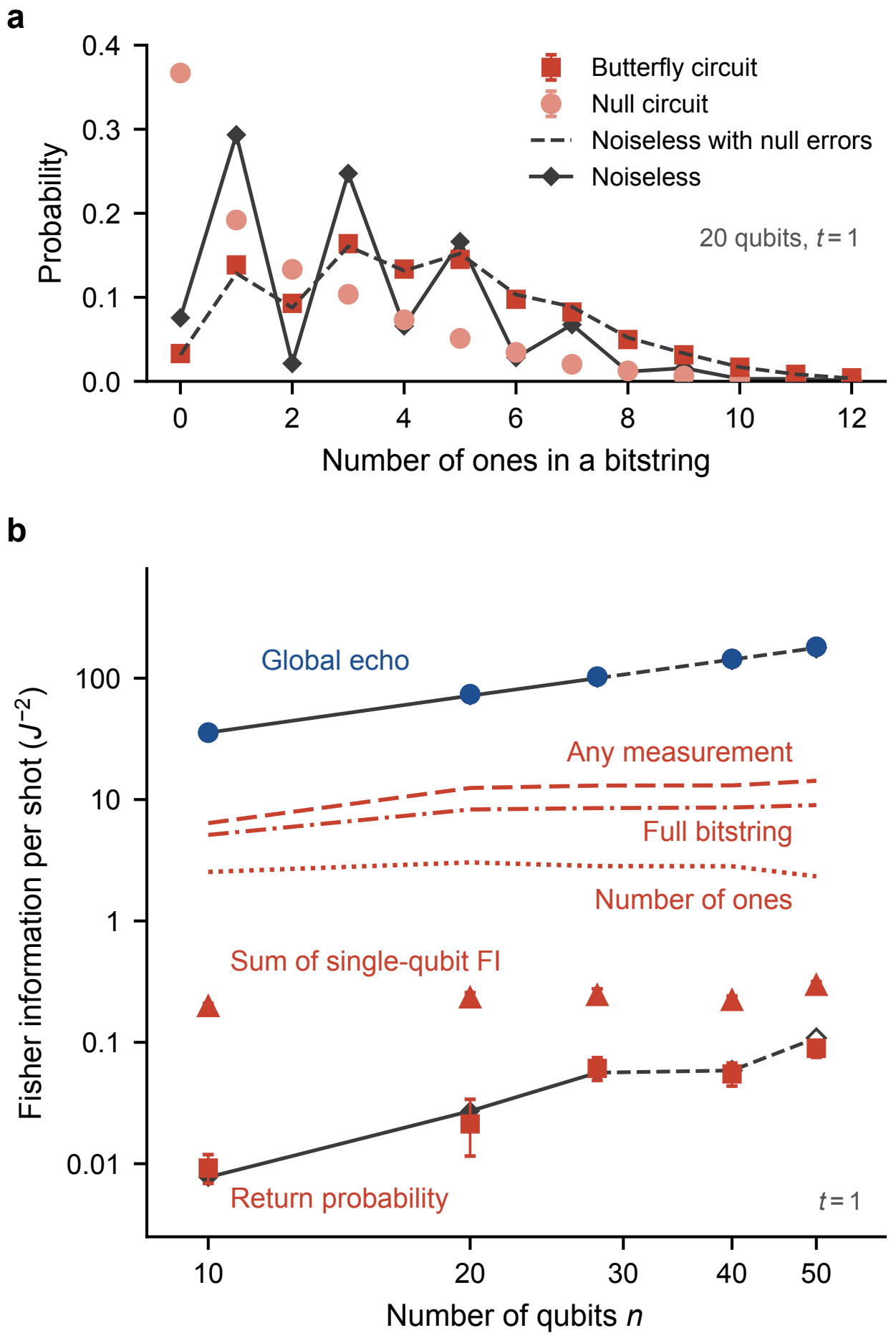


FIG. 9. **Readouts of the butterfly echo protocol at $t = 1$. a**, Distribution of the number of ones in a bitstring on the 20-qubit grid at $\delta = 0$ for the butterfly circuit (squares) and the null circuit (circles), with the noiseless butterfly circuit (diamonds) and its combination with the errors of the null circuit (dashed). **b**, Fisher information per shot. Circles and squares show the global and butterfly echo results from return probability measurements in main-text Fig. 2D. Dark solid lines connect exact results through 28 qubits, and dark dashed lines extend to extrapolated values at 40 and 50 qubits (open diamonds). Triangles show the summed single-qubit marginal Fisher information within three sites of the butterfly site. Red curves show noiseless values at $\delta = 0$, exact through 20 qubits and constructed beyond. Error bars are standard deviations over a bootstrap of the randomized instances.

For $t \geq 0.6$, the front advances approximately linearly. At the level 0.05 used to define $v_B$ in Section IV A, it moves at about 1.7 sites per unit time. At all three levels, the front advances at less than half the maximum speed of five sites per unit time allowed by the circuit. The perturbation can therefore reach well beyond the front, where it produces only a weak flip response. At $t = 1$, the mean flip probability is below 1% at four sites from the butterfly site, the nearest distance to the columns added when going from 28 to 40 qubits. This weak response is consistent with the small change in butterfly-echo Fisher information between the two grids (main-text Fig. 2D).

### 3. Dependence on the transverse field

The measurements above use $h = 3J$. To test the role of the field, we repeat the global, single-site and $3 \times 3$ regional echoes at $h = 1.5J$, $2J$ and $5J$ on the 20-qubit grid at $t = 2$, as shown in Fig. 11. In continuous time the retained fraction $\chi_F/(nt^2)$ increases monotonically with $h$, as its expansion in $J/h$ predicts (Methods). The circuit follows this trend up to $h \approx 3J$ and stays at 0.88 up to $5J$. We measure $0.35 \pm 0.02$ at $1.5J$ and 0.86 to 0.87 at the larger fields (Fig. 11a). Each value lies within two standard deviations of the noiseless circuit. In this panel we rescale each extrapolated curvature by the ratio of $\chi_F$ to the value that the fit returns on the noiseless curve. The curvature $\chi_{\text{center}}$ of the single-site echo protocol stays between 0.09 and 0.14 of $t^2$ (Fig. 11b). The ratio $\chi(R)/(n_R \, \chi_{\text{center}})$ for the $3 \times 3$ block exceeds one at all four fields, showing that the information about the field on a single qubit remains small (Fig. 11c). The low retained fraction at $1.5J$ matches our prediction that the approximately conserved transverse magnetization protects the uniform-field response, which requires $h \gg J$.

## C. Relocation measurements and blind field recovery

### 1. Regional echo protocols

Figure 12 shows the sweeps of the regional echoes of main-text Fig. 3B at $t = 1$ and $t = 2$ with their fits (Methods). At both times the $3 \times 3$ echo has a narrower peak than the single-site echo protocol, indicating greater sensitivity to a common field offset on the block. At $t = 2$ the fitted curvature is $0.83 \pm 0.02$ and $0.79 \pm 0.02$ of the noiseless value for the $2 \times 2$ and $3 \times 3$ blocks and $0.93 \pm 0.06$ for the single qubit. The blocks thus appear more strongly attenuated by noise than the single qubit, by about two standard deviations at this time. We report the regional echoes at $\lambda = 1$, and the block ratios in main-text Fig. 3B lie 11% to 20% below the noiseless ratios for $t \geq 2$. For the whole grid we divide the noise-extrapolated $\hat{\chi}_F$ of main-text Fig. 3A by $n\chi_{\text{center}}$, and this ratio lies within about 10% of the noiseless one.

### 2. Blind recovery of two block fields

The blind experiment of main-text Fig. 3D uses one pair of fields at all six evolution times. In units of $10^{-3}J$, which we use for all fields below in this subsection, the applied values are

$$b_{\text{I}} = -25.1, \quad b_{\text{II}} = -39.6 \tag{5}$$

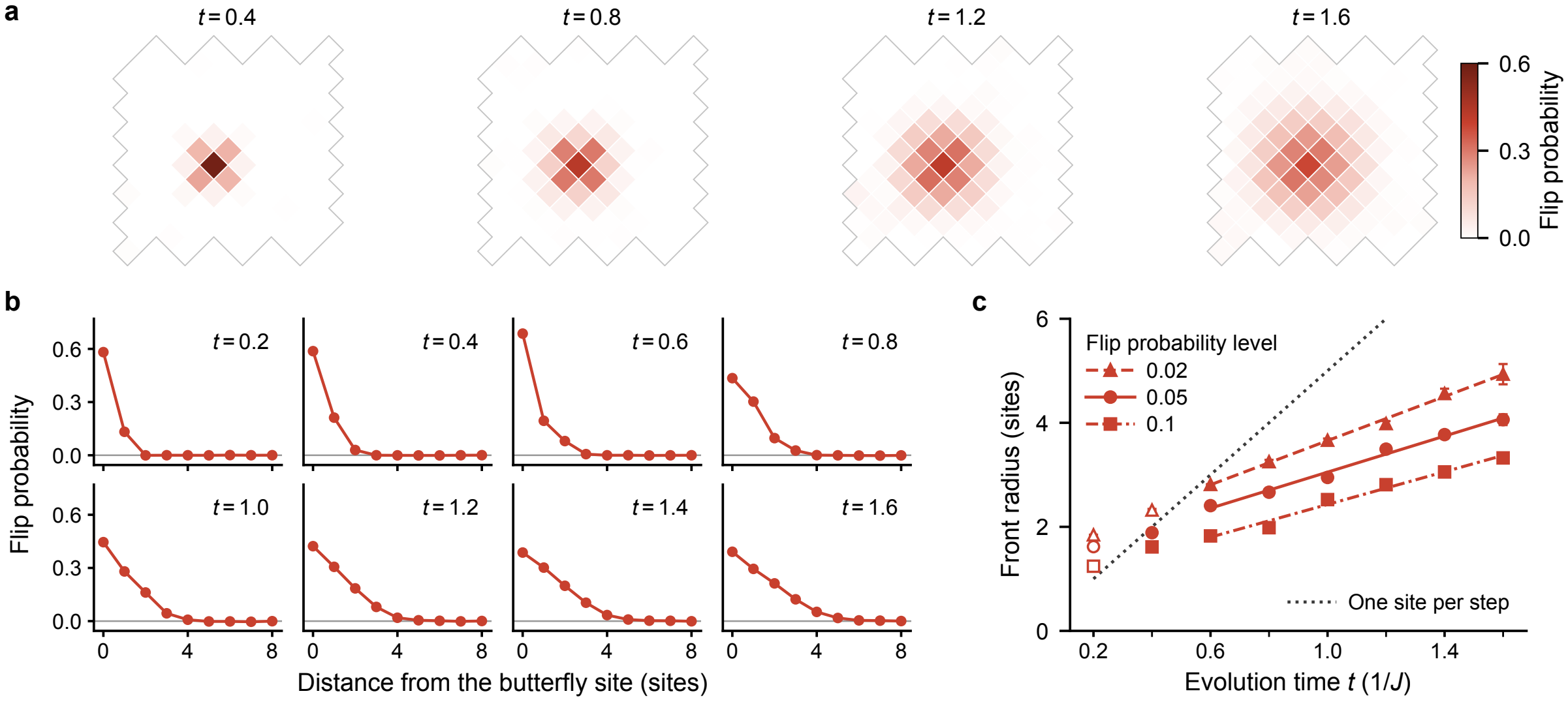


FIG. 10. **Light cone of the butterfly echo protocol on the processor.** **a**, Measured probability that an $X$-flip of the butterfly site flips a qubit for each of the 105 qubits, inferred from butterfly echo with $R_x(5\pi/6)$ at $\delta = 0$. Negative values are drawn white. **b**, Measured flip probability averaged over the qubits at each distance from the butterfly site (in sites) at different evolution times. **c**, Measured distance at which this average falls through 0.02, 0.05 and 0.1. Red lines show linear fits over $0.6 \leq t \leq 1.6$, where all three interpolated front positions lie within the circuit light cone. The dotted line marks one site per step with open markers lying beyond it. Error bars are standard deviations over a bootstrap of the randomized instances.

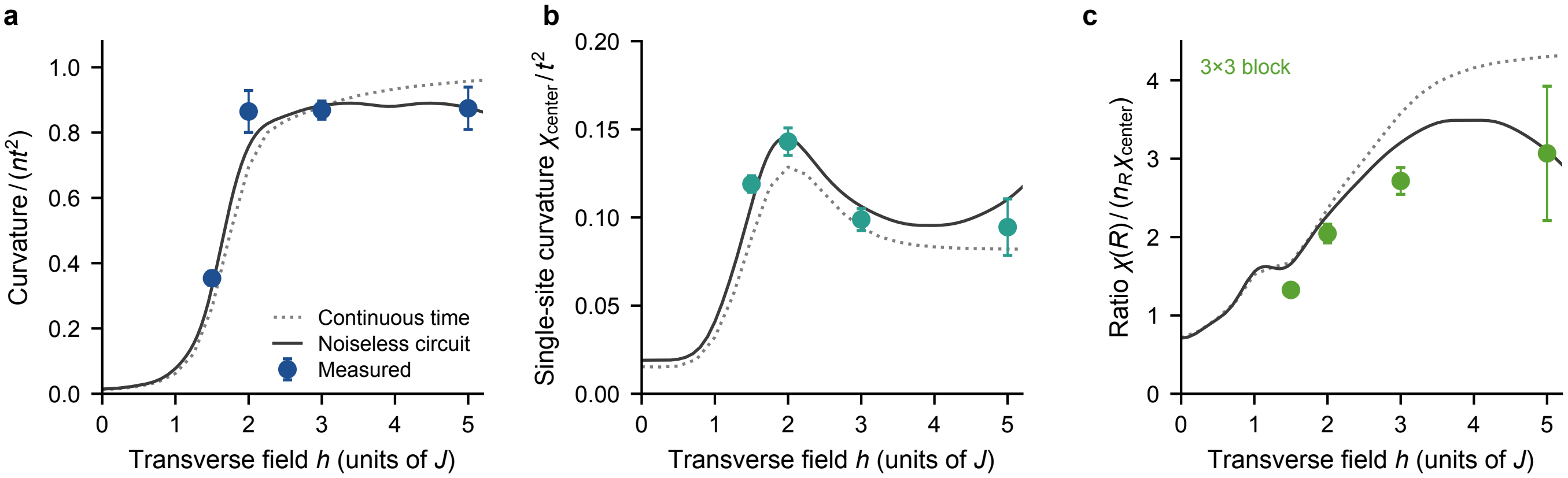


FIG. 11. **Dependence on the transverse field.** Echoes measured on the 20-qubit grid at $t = 2$ against the transverse field $h$ (in units of $J$). **a**, Curvature of the global echo extrapolated to zero noise and divided by $nt^2$. **b**, Curvature $\chi_{\text{center}}$ of the single-site echo protocol divided by $t^2$ at $\lambda = 1$. **c**, Ratio $\chi(R)/(n_R\,\chi_{\text{center}})$ for the $3 \times 3$ block at $\lambda = 1$. Solid lines are values of the noiseless circuit and the dotted lines are continuous-time evolution. Error bars are standard deviations over a bootstrap of the randomized instances.

At $t = 1$, the fitted curves in Fig. 13a peak at $\delta = -70.3$ for the equal-sign probe and $\delta = +11.8$ for the opposite-sign probe. Even at zero field, a parabolic fit to the asymmetric equal-sign sweep can place the peak up to 9 from zero. Before unblinding, we used noiseless sweeps with known test fields to calibrate each probe. We subtract its fitted zero-field peak position, then invert the cubic dependence of the remaining shift on the field sum or difference. In noiseless simulations at the applied fields, this calibration reduces the largest error in either estimate from 7.9 to at most 0.2.

Figures 13b and 13c show the corrected estimations. All the recovered sums, differences and fields lie within 1.4 standard deviations of the applied values. The root-mean-square deviation of the recovered fields is 1.8, and their averages over the six evolution times give us $b_{\mathrm{I}} = -25.2 \pm 0.9$ and $b_{\mathrm{II}} = -38.7 \pm 1.0$, in good agreement with the applied fields in equation (5). With the applied fields held fixed, the fitted peak positions vary across randomized instances, more for the equal-sign probe than for the opposite-sign probe. These shifts mimic changes in the applied fields and are consistent with instance-

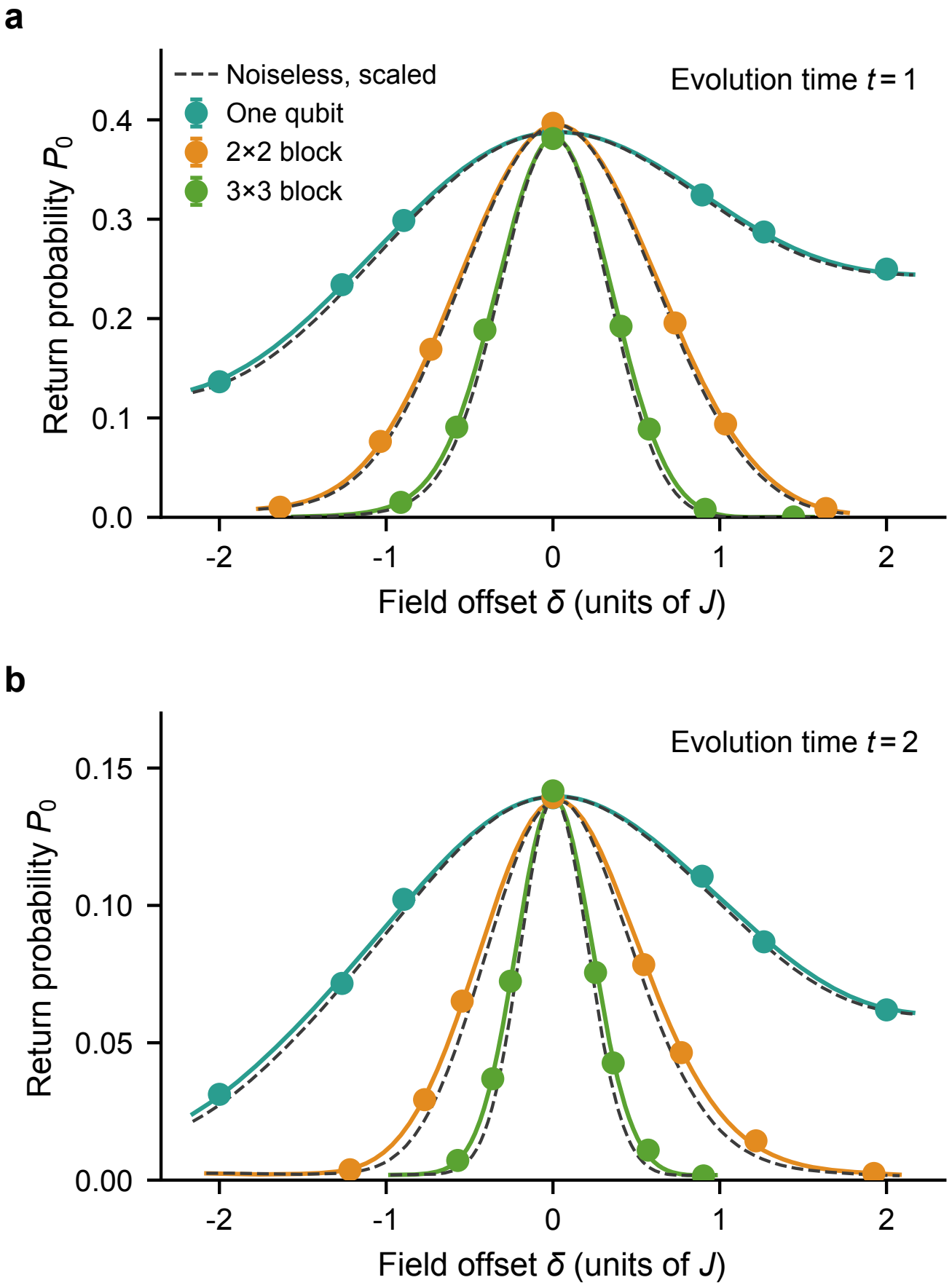


FIG. 12. **Regional echoes on the 20-qubit grid.** Measured return probability against the field offset $\delta$ applied to one qubit, to a $2 \times 2$ block or to a $3 \times 3$ block at $\lambda = 1$. **a**, $t = 1$. **b**, $t = 2$. Solid lines are fits to the noiseless curves and dashed lines are the noiseless curves scaled to the measured level. Error bars are smaller than the markers.

dependent gate errors. Bootstrapping the randomized instances (Methods) gives uncertainties in the recovered field sum and difference roughly four to nine times those expected from shot noise alone.

To obtain the Fisher information per shot in main-text Fig. 3D, for each probe, we use the calibrated dependence of the peak position on the field sum or difference. At each offset, we compute the Fisher information matrix of the binary return outcome for this field combination, the peak height, the curvature and the background. We average these matrices over offsets with weights proportional to the number of shots. To account for the uncertainty in the other three fitted parameters, we invert the resulting matrix and take the reciprocal of the diagonal element corresponding to the field sum or difference.

Main-text Fig. 3D shows that the field difference becomes harder to estimate relative to the field sum as the evolution time increases, as predicted from $g_{ij}$. Reversing the probe sign on block II changes the sign of the cross-block contributions to the curvature while leaving the contributions within each block unchanged. Positive correlations between the two blocks therefore enhance the sensitivity to the sum and reduce the sensitivity to the difference. In noiseless simulations, the opposite-sign probe leaves the common field uncompensated. The resulting sweep departs from a parabola, and its fitted peak shifts less in response to a change in the field difference, lowering the inferred ratio. On the processor, gate errors flatten the equal-sign peak more strongly, making the field sum harder to estimate. This raises the measured ratio and partly offsets the loss of sensitivity to the difference.

## D. Imaging through scrambling

We now give details on how the global echo protocol resolves hidden field patterns. Fields and offsets are quoted in units of $10^{-3}J$ in this subsection.

### *1. Accuracy of the reconstructed images*

We apply a field of 50 to the qubits on the outline of a circle, a square or a triangle on the 49-qubit grid at $t = 0.6$ (Fig. 14). For the global echo protocol, we sweep the amplitude of each of the 49 cosine probe patterns and reconstruct the field from the fitted peak positions using the inverse cosine transform (Methods). At a detection threshold of 25 the global echo finds all 44 pixels of the shapes with one false pixel. The root-mean-square (rms) residual across pixels is 8 to 12 for the global echo protocol and about 3 for the echo without couplings. The local readout assigns to each qubit the change of its Bloch vector divided by its response to a uniform field and finds 14 of the 44 pixels with 22 false ones. Its image uses 0.36 million shots, compared with 21 million for the global echo protocol, and its shot-noise error of 13 accounts for a quarter of its squared residual. We attribute the remainder to the fields on neighboring qubits, which this estimate ignores.

For the global echo protocol, the fitted peak positions have a standard deviation of 19 across randomized instances, about five times their shot-noise error. This gives a standard error of 8 to 11 per pixel. A parabolic fit can displace the maximum of an asymmetric sweep, and a probe pattern can respond to field components along other patterns. Together these effects leave an rms residual of about 6 in a noiseless simulation on 20 qubits.

For the six letters of main-text Fig. 4B we repeat each sweep with the hidden field off, using identical randomized instances. The peak displacements with and without the hidden field have a correlation of 0.84, so taking their difference suppresses the variation between instances. To account for the response to other patterns, we use the susceptibility matrix $g_{ij}$ for the site fields to solve for the image from these peak differences (Methods). In the noiseless simulation the residual falls below 1.

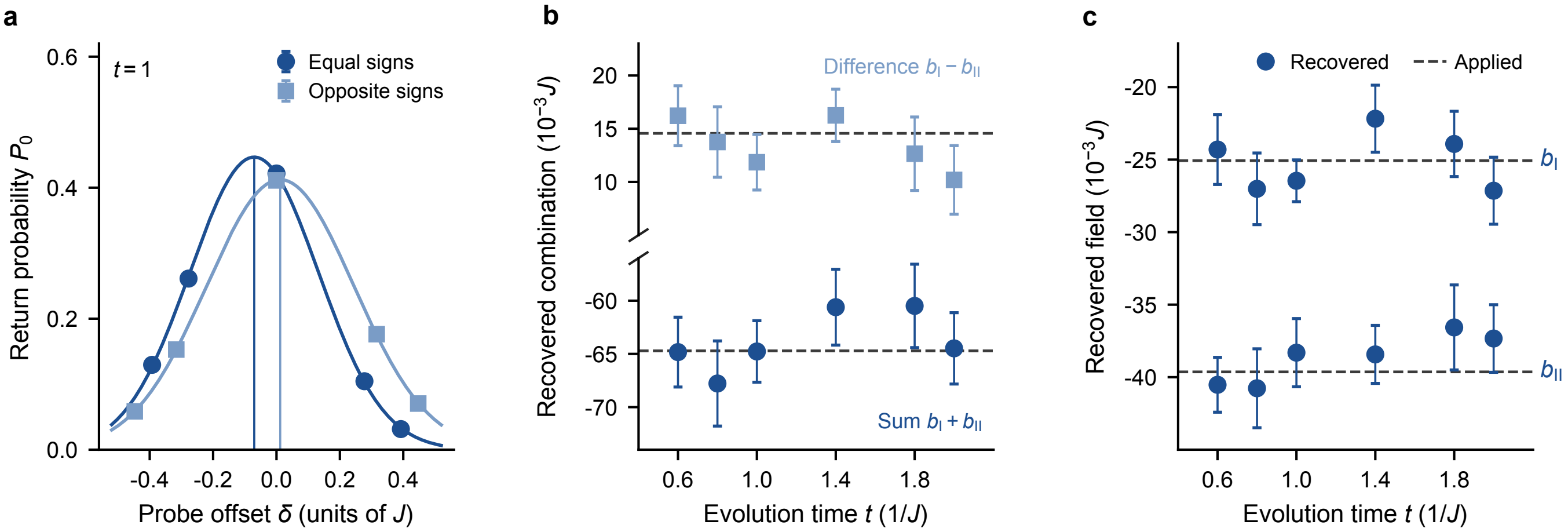


FIG. 13. **Blind recovery of two fields.** **a**, Return probability at $t = 1$ against the probe offset $\delta$ with equal signs (circles) and with opposite signs (squares) on the two blocks. Curves are parabolic fits and vertical lines mark their maxima. **b**, Recovered sum and difference of the two fields against the evolution time. **c**, Recovered fields $b_{\mathrm{I}}$ and $b_{\mathrm{II}}$. Dashed lines are the applied values. Error bars in **b** and **c** are standard deviations over a bootstrap of the randomized instances.

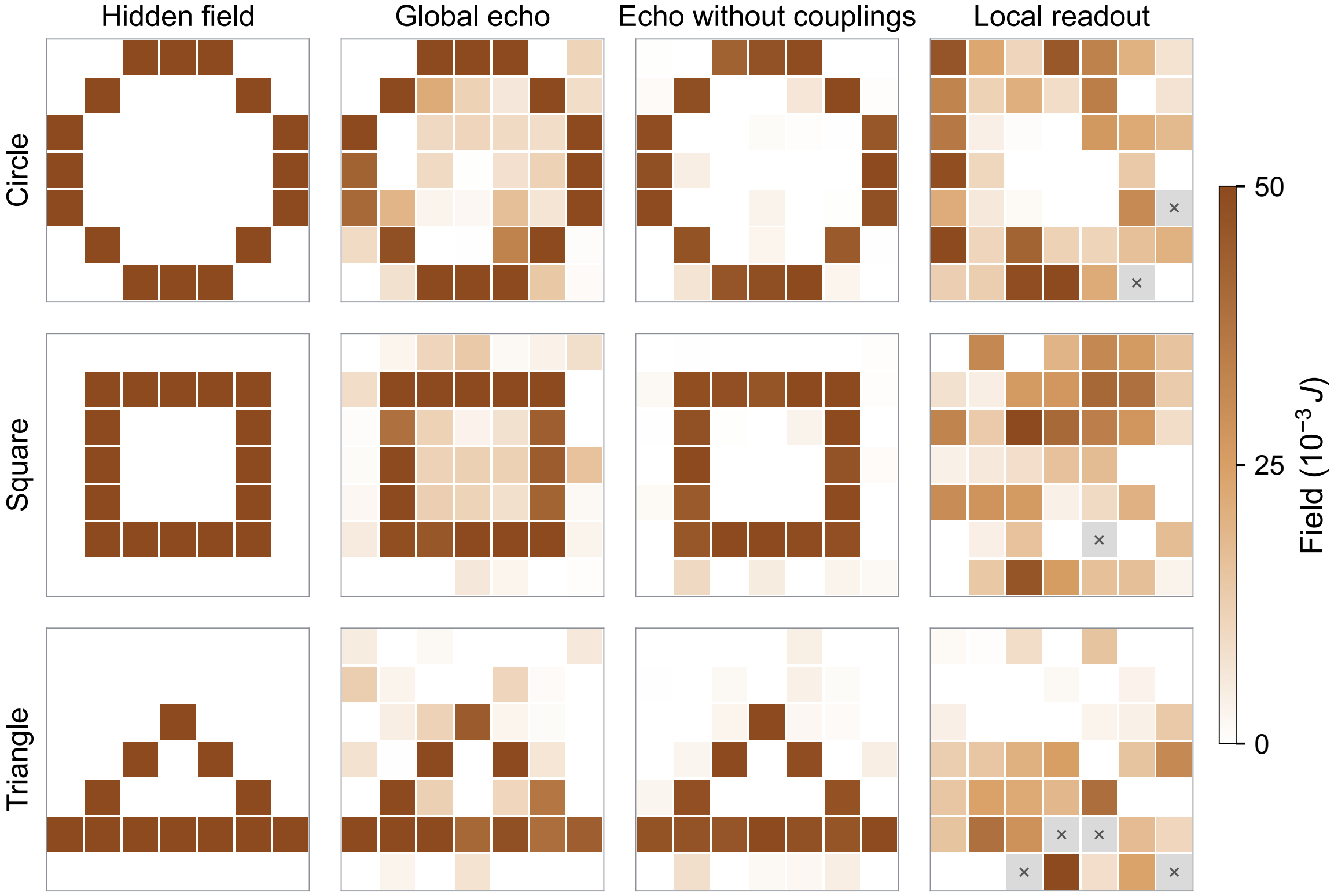


FIG. 14. **Three hidden shapes and their estimates.** Hidden field of $50 \times 10^{-3} J$ on the pixels of a circle, a square and a triangle on the 49-qubit grid at $t = 0.6$ (left column) and the fields estimated by the global echo, by the echo without couplings and by the local readout. Values below zero are drawn white and values above the hidden field saturate. Gray tiles with a cross mark qubits without an estimate.

Figure 15 compares three reconstructions using this linear relation. From sweeps with the field alone and eight instances per pattern, the six letters have an rms residual of 14.1, with 77 of their 78 pixels found and 10 false pixels. The reference with the hidden field off lowers the residual to 7.9, with 77 pixels found and no false pixel. A reference with the sign of the field reversed, for which we use half the difference of the peak positions, yields 4.5 with all 78 pixels found from four instances per pattern. The two references suppress the instance-dependent dis-

placement comparably well, and reversing the field doubles the peak shift between the paired sweeps. In each of the three readings the residual is close to the error expected from the scatter between the instances.

#### 2. *Spatial response and transfer function*

The single-site echo protocol measures how a field at one qubit contributes to the signal at another. A hidden field $b_j$ on site $j$ contributes $2g_{ij}b_j/g_{ii}$ to the peak shift of a probe on site $i$. The weights $g_{ij}/g_{ii}$ give the point-spread function (main text). Figure 16 shows the total shift for the seven qubits of a row that crosses the outline of each shape. Pixels of the outline shift by $135 \pm 9$ on average. This value exceeds the 100 expected for an isolated pixel because each pixel also records the field on the adjacent pixels of the outline. Qubits off the outline shift by $16 \pm 4$ although no field acts on them. The noiseless circuit predicts mean shifts of 129 on the outline and 21 off it. The scatter of the 21 measured shifts about their predictions is 1.5 times their uncertainties. The record of a field is thus shared among neighboring qubits already at $t = 0.6$.

We measure the spatial response at different wavelengths with the cosine probes used to reconstruct the images. For a probe of wavevector $\mathbf{k}$, the transfer function $T(\mathbf{k})$ is the curvature of its global-echo sweep divided by the free-spin curvature for that pattern. The sweeps with the three hidden shapes reproduce the wavevector dependence measured with the hidden letter fields off in main-text Fig. 4C (Fig. 17a). For the six letters we can compare sweeps with and without the hidden field on matched randomized instances. Their curvature ratio averages to within 1% of unity. The rise in sensitivity from intermediate wavevectors to the checkerboard mode reflects the spatial structure of $g_{ij}$ at $t = 0.6$. Its largest off-site contributions connect qubits two bonds apart, for which the checkerboard image has equal signs.

On the 50-qubit grid, we track the sensitivity to fine spatial structure by averaging $T$ over the four shortest-wavelength column patterns and dividing by the uniform response $T(0)$ (Fig. 17b). This relative response decreases with evolution time but remains finite, reaching 0.15 at $t = 2$. It follows the constructed reference at short times and lies above it at $t = 2$, where the reference is only qualitative (Section IV C).

The 20-qubit grid provides an exact check of how noise affects this comparison (Fig. 17c). At $t = 2$, after correcting the curvature fits for their bias on noiseless sweeps, we find that gate noise suppresses the uniform response more strongly than any of the four nonuniform responses. This preferential suppression of $T(0)$ raises the relative short-wavelength response, consistent with the direction of the deviation on the 50-qubit grid. Zero-noise extrapolation brings the four longest-wavelength responses within 3% of their exact values but overestimates the shortest-wavelength response by 26%.

#### 3. *Dependence on the evolution time*

To see how the measured sensitivity translates into image accuracy, we reconstruct the hidden column pattern at each evolution time from the peak positions of the 50-qubit sweeps in main-text Fig. 4D (Fig. 18). The global echo protocol recovers the pattern with residuals of 3 to 7 up to $t = 1.4$, which is two to five times the residual of the echo without couplings. At $t = 2$ its residual of 14 is as large as the rms variation of the applied field about its mean. At that time the zero-offset return probability $P_0(0)$ has fallen to 0.003 and the cosine patterns diagonalize $g_{ij}$ less well. The local readout has rms residuals of 10 to 14, compared with a shot-noise error of about 4.

For $t \leq 1$, the single-qubit states retain, on average, a quarter to a half of the free-spin QFI $4t^2$ about a uniform field [Fig. 19, equation (4)]. The local image can therefore be poor even when individual qubits remain sensitive to the field. The reconstruction uses each qubit's uniform-field response to estimate the field at its own site, although fields on nearby sites also affect it. By $t = 2$ the mean local QFI has fallen to 5% of the free-spin value, while $4\hat{\chi}/n$, the information per qubit inferred from the uniform-echo curvature $\hat{\chi}$, continues to grow. Low return probability limits how much of this sensitivity is accessible per shot. For a Gaussian echo with $P_0(0) \ll 1$, the binary return outcome yields at most a fraction $P_0(0)/e$ of this value to leading order (Section V A). On the 50-qubit grid this gives less information per qubit than the mean local QFI throughout the scan. Measuring the Hamming weight extracts additional information from shots that do not return (Fig. 2).

### E. Entanglement witness

The Fisher information about the field cannot certify entanglement in our experiments as $\chi_F$ stays below the value $nt^2$ that free spins reach in a product state. To probe the entanglement of the scrambled state, we insert a rotation between the two halves of the echo [13, 14] (Fig. 20a). Each qubit $i$ is rotated by an angle $\theta$ about a unit vector $\mathbf{e}_i$, which applies $e^{-i\theta K}$ with $K = \frac{1}{2}\sum_i \mathbf{e}_i \cdot \boldsymbol{\sigma}_i$ to the state $|\psi(h)\rangle$. For a noiseless echo, $P_0(\theta) = 1 - F_\theta\theta^2/4$ to leading order, where $F_\theta = 4\,\mathrm{Var}(K)$ is the quantum Fisher information of the state about $\theta$. A separable state has $F_\theta/n \leq 1$ [15, 16]. On the 20-qubit grid, states with entanglement confined to groups of at most two or three qubits have $F_\theta/n \leq 2$ or 2.9, respectively [16, 17]. At each evolution time we choose the rotation axes that maximize $F_\theta$ for the noiseless state. Figure 20b shows the measured sweeps at $t = 0.6$ and $t = 2$. Near their maxima they follow the noiseless curves scaled to the measured peak heights, $P_{\max} = 0.55$ and 0.14, respectively.

To determine which entanglement depths the measured peaks resolve, we use their curvature to estimate a lower bound on the QFI of the scrambled state before the ro-

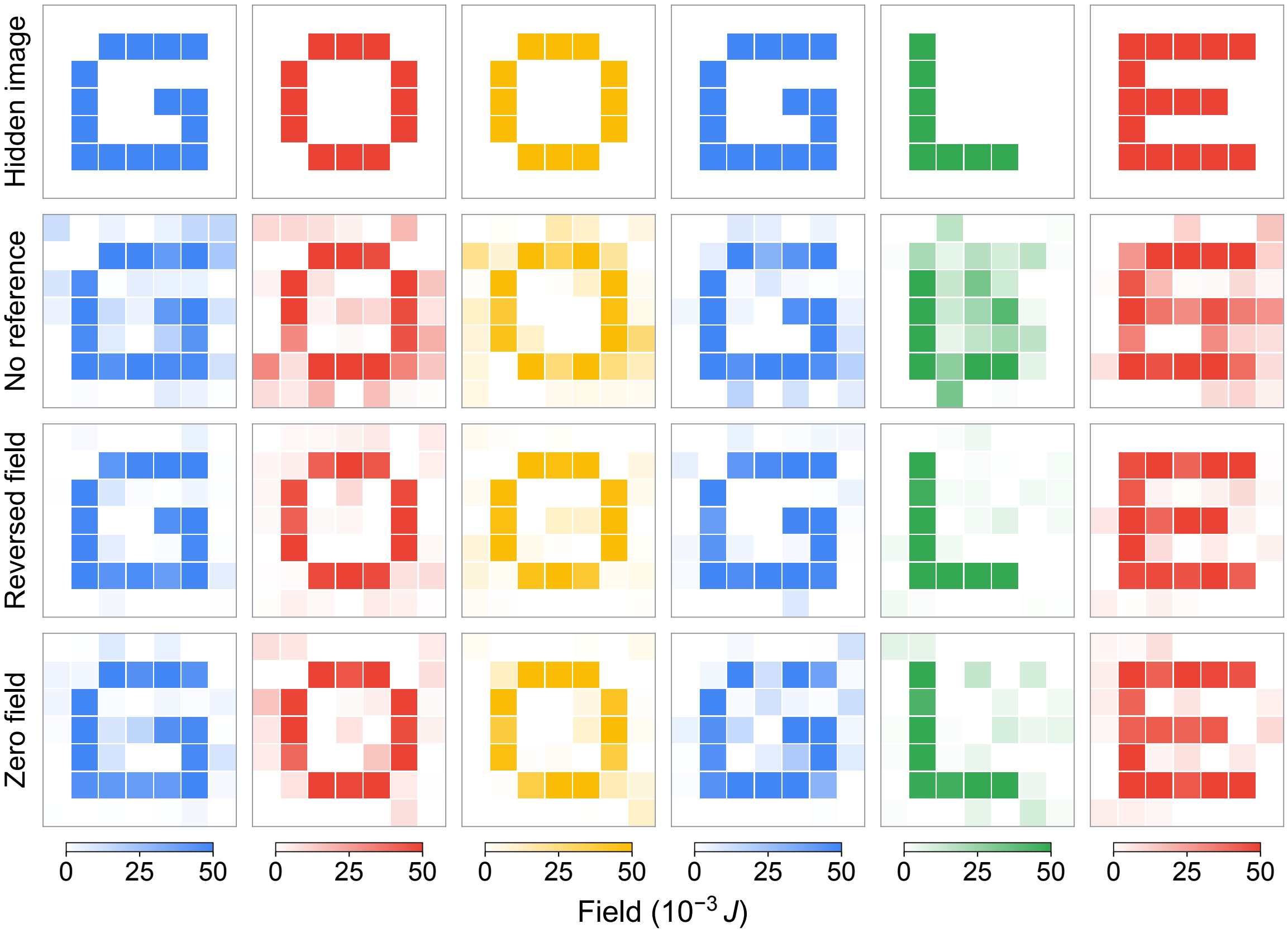


FIG. 15. **Six letters read with and without a reference.** Hidden field of $50 \times 10^{-3} J$ on the pixels of six letters on the 49-qubit grid at $t = 0.6$ (top row) and the fields estimated by the global echo protocol from sweeps with the field alone (second row), with a reference sweep at the reversed field (third row) and with the hidden field off during the reference sweep (bottom row). The estimates use eight, four and eight randomized instances per pattern.

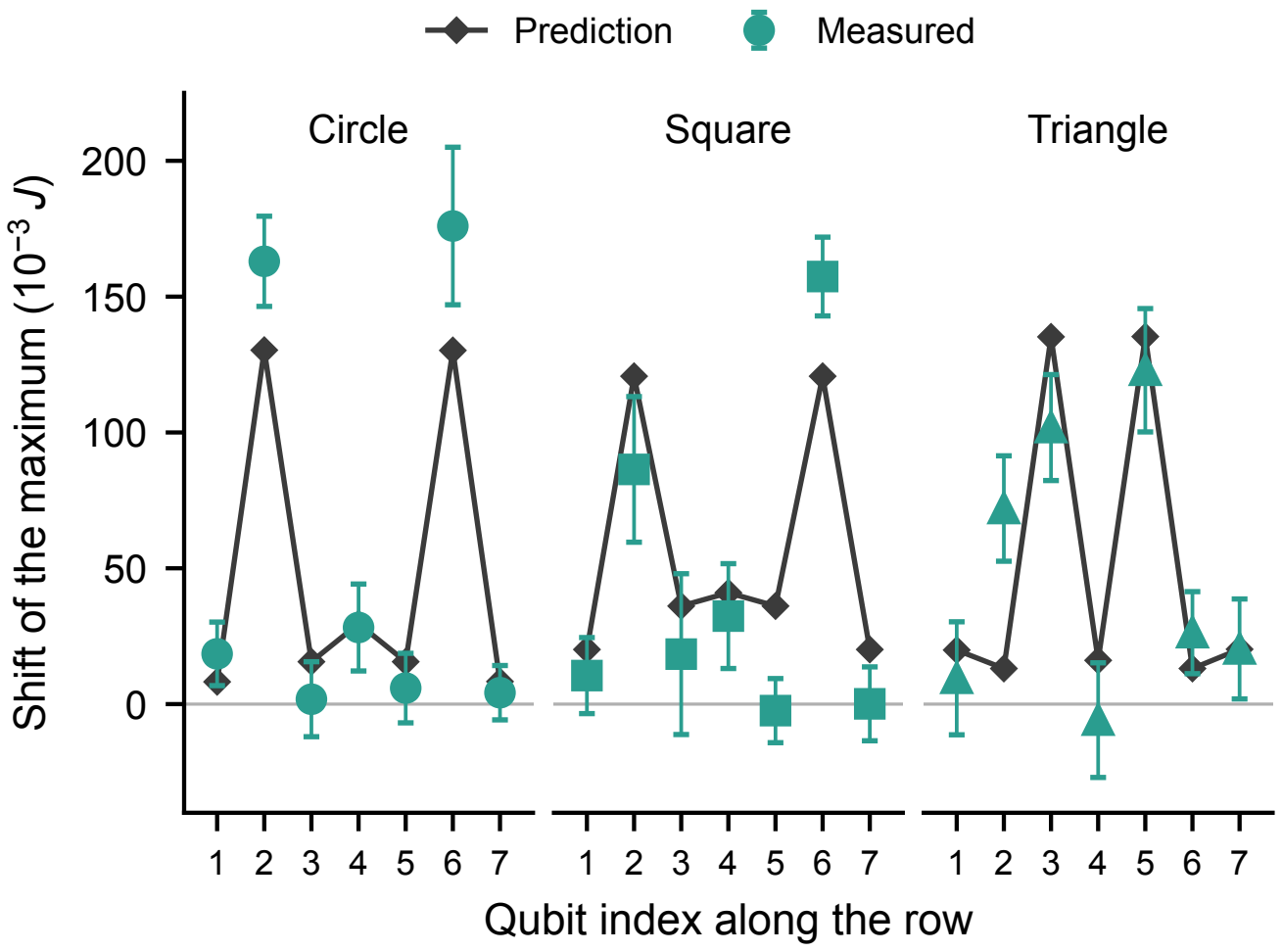


FIG. 16. **Response of the single-site echo protocol across the applied field.** Shift of the maximum of the single-site echo between sweeps with and without the hidden field, for the seven qubits of a row of the 49-qubit grid at $t = 0.6$. The row crosses the outline at qubits 2 and 6 for the circle and the square and at qubits 3 and 5 for the triangle. Diamonds are the prediction of the noiseless circuit. Error bars are standard errors over 12 randomized instances.

tation. Within the depolarizing noise model, the curvature $-2\,\mathrm{d}^2 P_0/\mathrm{d}\theta^2$ at the maximum gives one such estimate [18]. Dividing it by $\sqrt{2P_{\max}}$ gives the purity-corrected bound, which is tighter when $P_{\max} < 1/2$ (Section V E). Figure 20c shows both estimates per qubit. At $t = 0.8$ they reach $2.22 \pm 0.05$ and $2.37 \pm 0.04$. Both exceed the two-qubit threshold of 2 even after allowing for the estimated 5% upward bias in the measured curvature. Within the noise model, the data therefore indicate an entanglement depth of at least three. For comparison, the noiseless $F_\theta/n$ rises from 3.9 at $t = 0.6$ to 6.0 at $t = 2$, implying depths of at least four and seven, respectively (Section V E). As the measured echo peak falls, the witness loses sensitivity. At $t = 2$ the stronger experimental bound is 1.52, which still exceeds the separable limit of 1.

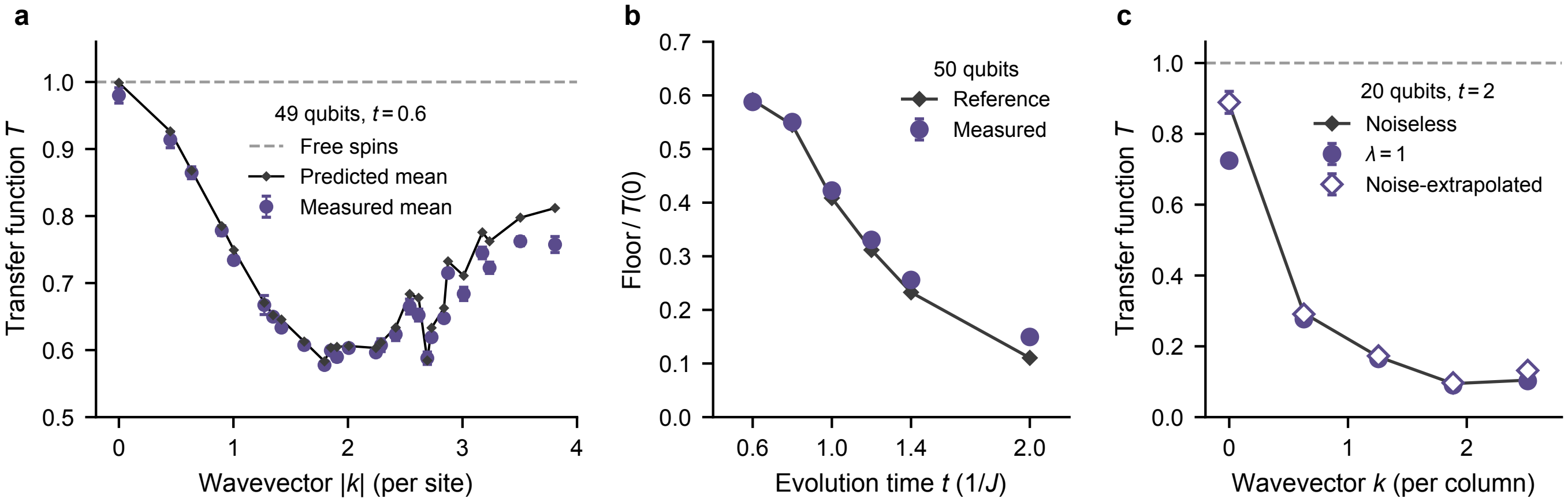


FIG. 17. **Transfer function on three grids.** **a**, Transfer function on 49 qubits at $t = 0.6$ averaged over modes at fixed $|\mathbf{k}|$. Circles and error bars show the mean and standard deviation across the three hidden shapes in Fig. 14. The black line connects the predictions from $g_{ij}$. **b**, Mean transfer function of the four shortest-wavelength column patterns (main-text Fig. 4D) normalized to $T(0)$ on 50 qubits. Circles show measurements at $\lambda = 1$ and the solid line shows the constructed reference. **c**, Transfer function for the five column patterns on 20 qubits at $t = 2$. Filled circles show measurements at $\lambda = 1$, open diamonds show the zero-noise extrapolation and the solid line shows the noiseless values. Dashed lines mark the free-spin value $T = 1$. Error bars in **b** and **c** show shot-noise uncertainties.

# IV. NUMERICAL RESULTS AND REFERENCES

## A. Exact simulation of the echo circuits

We compute noiseless references by simulating the Trotter circuits of Methods on grids of up to 28 qubits. We evolve the full state vector of $2^n$ amplitudes. In the computational basis, the coupling gates multiply each amplitude by a phase, and we apply the field rotations one qubit at a time. We use double precision except for the 28-qubit grid and some matrix calculations on 25 qubits. On the 28-qubit grid the estimated relative precision of $\chi_F$ is $4 \times 10^{-4}$.

We obtain the global susceptibility $\chi_F$ and the regional curvatures $\chi(R)$ from the dependence of the return probability $P_0$ on the field offset. We combine central second differences of $\ln P_0$ at offsets $\pm 0.02J$ and $\pm 0.04J$ to cancel the contribution from the quartic term. As an independent check, we compute the matrix $g_{ij}$ by differentiating the forward state with respect to each site field using the product rule over the field layers. On the 20-qubit grid, $\sum_{i,j} g_{ij}$ agrees with the finite-difference value of $\chi_F$ to within $3 \times 10^{-6}$ in relative terms. The forward state also gives the local QFI through the Bloch vector of each qubit and its derivative with respect to the uniform field $h$ [equation (4)]. For the single-site and regional echoes, we use the noiseless return curves directly in the fits to the data. For the butterfly echo protocol, we evaluate the return probability $P_0$ at the seven experimental offsets and extract the relative slope $s$ with the quadratic fit used for the data (Methods).

To estimate the butterfly velocity $v_B$ used in the main text [19], we track the spread of a flip applied to the central qubit $a$ of the 20-qubit grid between the forward and backward evolutions. In the resulting state $U^\dagger X_a U|0\rangle^{\otimes n}$, the probability of finding qubit $j$ flipped is $(1 - \langle Z_j \rangle)/2$. We average this probability over sites at equal distance from $a$, measured along the grid bonds, and locate the front by linear interpolation between neighboring distances. At the threshold of 0.05 used in Section III B, the front moves from 2.5 sites at $t = 0.6$ to 3.3 sites at $t = 1$, giving $v_B \approx 2$ sites per unit time. Thresholds from 0.02 to 0.10 give speeds from 1.7 to 2.7 sites per unit time over this interval. By $t = 1.4$ the front at the 0.05 threshold reaches the farthest corners of the grid. On the 105-qubit processor we track it up to $t = 1.6$ (Fig. 10).

## B. Column-increment construction for values beyond statevector simulations

At $t = 1$ we construct the noiseless global-echo references for the $4 \times 10$ and $5 \times 10$ grids from exact simulations of shorter grids. At fixed row count and circuit depth, each added column increases the total susceptibility $\chi_F$ by a constant once the two ends of the grid are sufficiently far apart (Section V C). We therefore use the change in $\chi_F$ between the two longest grids simulated in double precision as the increment for each additional column. Figure 21a shows the resulting $\chi_F/n$. For four rows, adding the fifth and sixth columns increases $\chi_F$ by 3.5422 and 3.5420, respectively. Starting from six columns, we predict 25.011 for seven columns, in agreement with the direct 28-qubit simulation within its numerical precision, and 35.64 for ten columns. For five rows, adding the fifth column increases $\chi_F$ by 4.4164. Applying this increment to the five remaining columns gives $\chi_F = 44.43 \pm 0.01$,

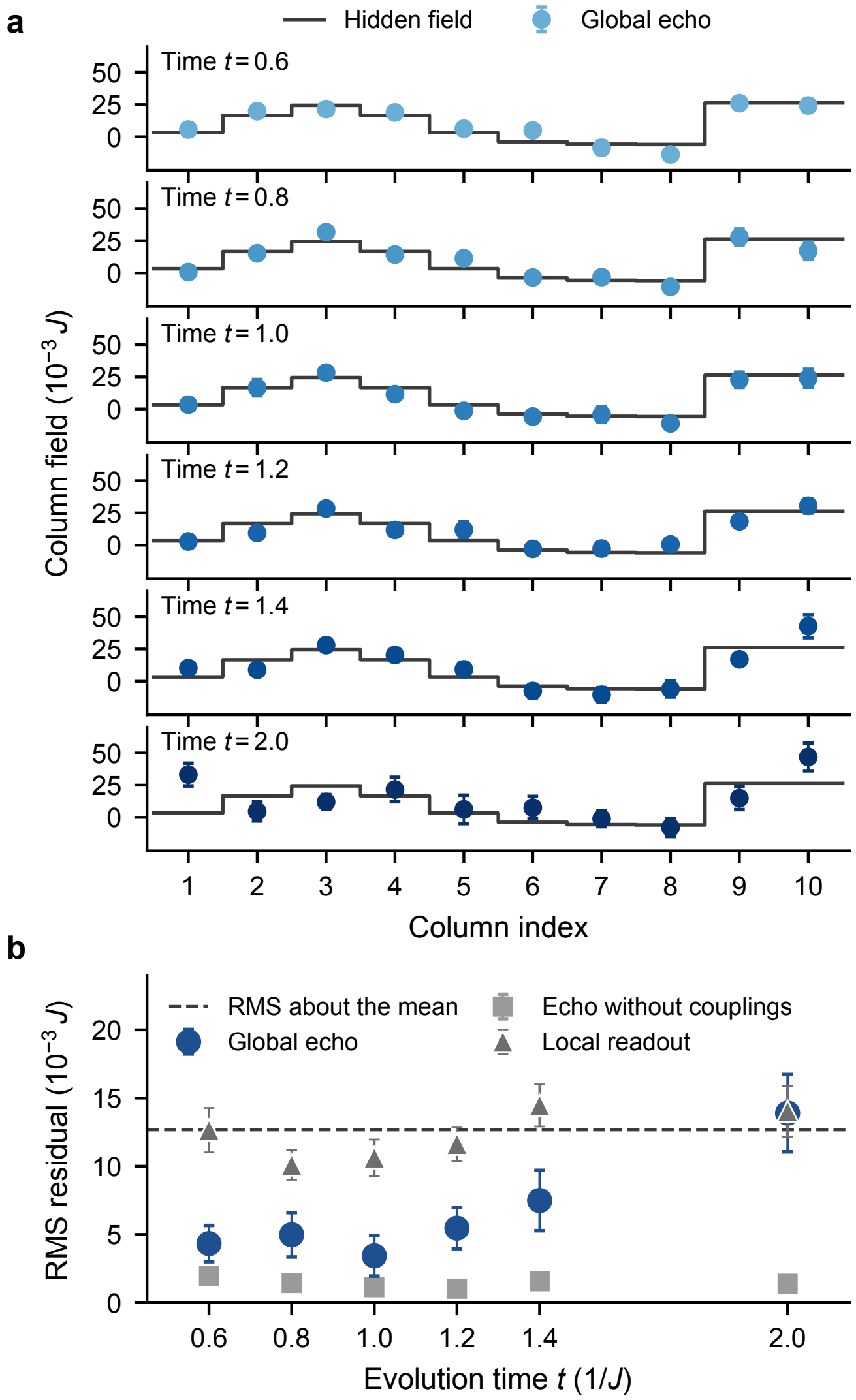


FIG. 18. **Column pattern at six evolution times.** **a**, Hidden field on the ten columns of the 50-qubit grid (line) and its estimate by the global echo protocol at $\lambda = 1$ (circles). Error bars are standard errors over the randomized instances. **b**, Rms residual of the estimates by the global echo protocol, by the echo without couplings and by the local readout. The dashed line is the rms of the hidden pattern about its mean.

where we estimate the uncertainty from the convergence of the four-row increments.

For the butterfly echo, the Fisher information per shot is estimated from $s^2 p/(1-p)$, where $s$ is the relative slope of the return probability $P_0(\delta)$ and $p = P_0(0)$ (Methods). To obtain $s$, we construct the normalized curve $P_0(\delta)/P_0(0)$ for the experimental butterfly site, which has three columns on one side and six on the other on both grids. We start from the exact curve for a central qubit of the $4 \times 7$ or $5 \times 5$ grid. At each of the seven experimental offsets, we add the change in the normalized return probability due to each missing column within the five-step light cone. We obtain these changes by comparing exact grids that differ by one column on the chosen side of the butterfly site. For five rows, we estimate the missing increments by linear extrapolation from three and four rows. We then fit the constructed curve to obtain the slope shown in Fig. 21b.

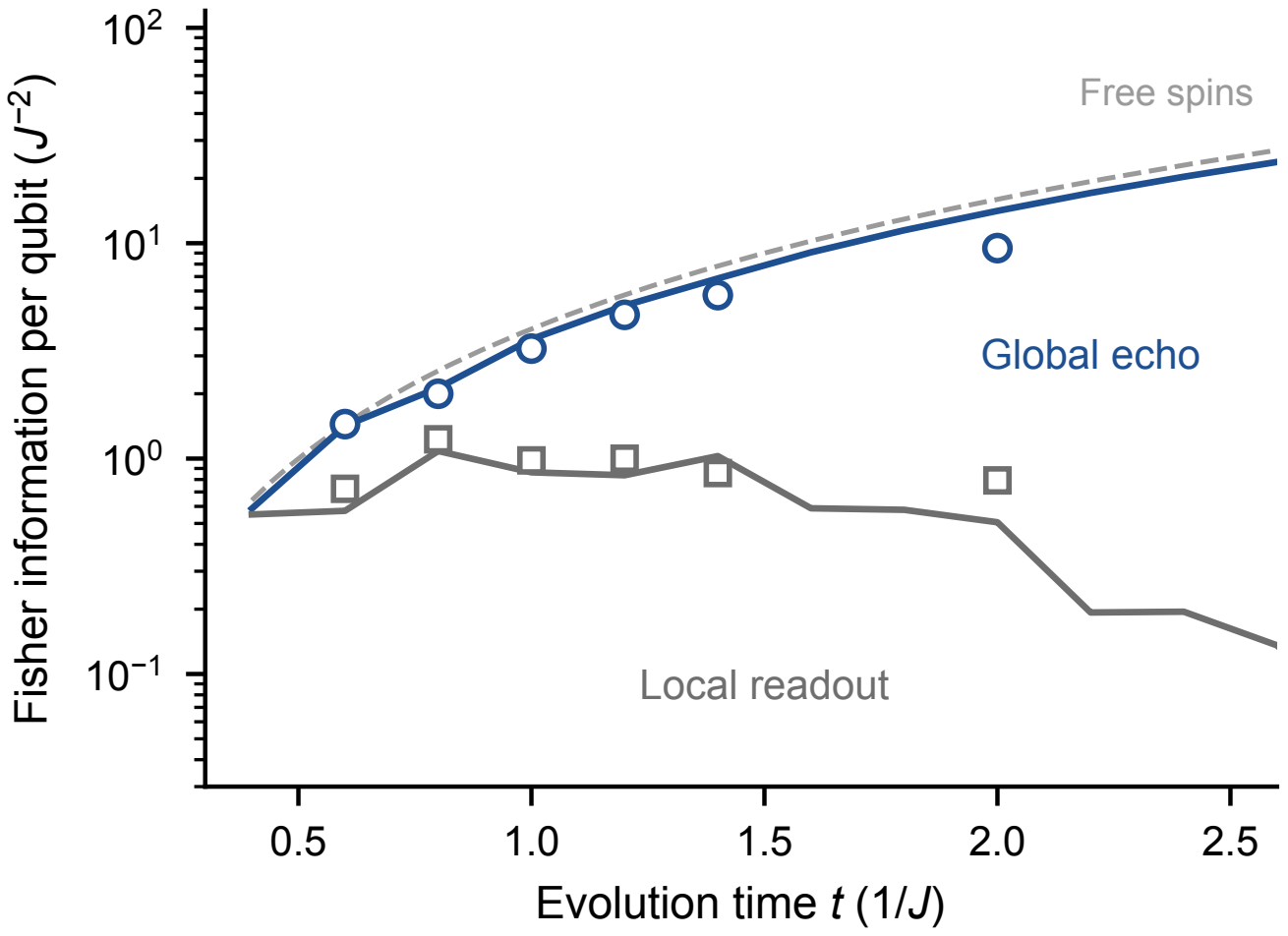


FIG. 19. **Information per qubit about a uniform field.** Measured global echo, $4\hat{\chi}/n$ with the curvature $\hat{\chi}$ at $\lambda = 1$ (circles), and local QFI averaged over the qubits (squares) on the 50-qubit grid. Solid lines are noiseless values of the 20-qubit grid and the dashed line is the free-spin value $4t^2$. Error bars show bootstrap standard deviations for the global echo and standard errors of the mean across qubits for the local QFI.

We test the butterfly construction by predicting the slope on the $4 \times 7$ grid from the $4 \times 6$ grid. This gives $-0.801/J$, compared with the directly simulated value of $-0.804/J$. For the 40- and 50-qubit grids we obtain $s = (-0.817 \pm 0.002)/J$ and $(-1.086 \pm 0.010)/J$, respectively. The uncertainties account for the error in the 28-qubit test, the dependence of a column's contribution on the number of columns on the opposite side, and the extrapolation in row count for the 50-qubit grid. We estimate $p$ separately from the column increments of the unnormalized $P_0(0)$, using the decay from the third to the fourth column to estimate the remaining correction. This gives $p = 0.0807 \pm 0.0003$ for 40 qubits and $0.084 \pm 0.001$ for 50 qubits.

## C. Exact and constructed Fisher information matrix of the site fields

The uniform-field susceptibility $\chi_F$ sums all elements of $g_{ij}$. For a spatial probe pattern $c_i$, the echo curvature is instead $\chi(\mathbf{c}) = \sum_{i,j} c_i g_{ij} c_j$, where $4g_{ij}$ is the quantum Fisher information matrix of the site fields. We compute $g_{ij}$ exactly on the 20-qubit grid up to $t = 3.2$ and on the $5 \times 5$ grid at $t = 0.6$ (Section IV A). For the larger imaging grids, the spatial form of the probes determines which matrix elements we need.

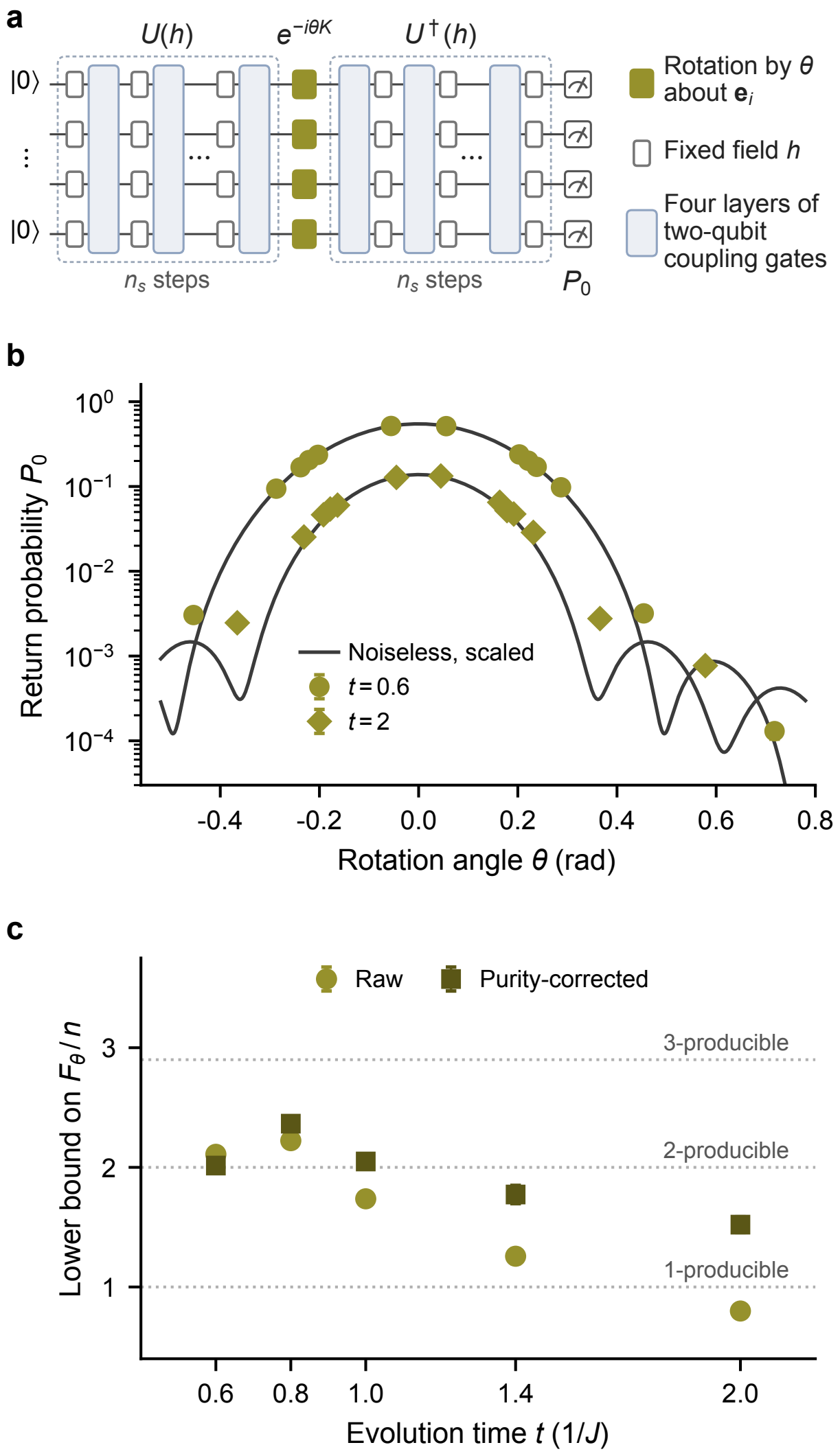


FIG. 20. **Echo with a rotation at the turning point.** **a**, Circuit of the echo, drawn as in main-text Fig. 2A. Between the two halves each qubit $i$ is rotated by an angle $\theta$ about its axis $\mathbf{e}_i$ (olive boxes). **b**, Return probability against the rotation angle $\theta$ on the 20-qubit grid. Lines are the noiseless curves scaled to the measured maxima. **c**, Estimated lower bounds on $F_\theta/n$ within a depolarizing noise model, from the curvature at the maximum (circles) and with the purity correction (squares). Dotted lines are the largest values of 1-, 2- and 3-producible states, in which at most one, two or three qubits are entangled with each other. Error bars in **c** are standard deviations over a bootstrap of the randomized instances.

The two-dimensional patterns on the $7 \times 7$ grid require the site-resolved matrix. At $t = 0.6$ the circuit has only three steps, so $g_{ij}$ vanishes beyond four bonds. Within this range it depends only on the displacement between the sites and on boundaries within two bonds of either site (Proposition 3). We therefore match each pair to a pair on the $5 \times 5$ grid with equal displacement. The match is exact when the local boundaries agree. For the remaining pairs we use the closest boundary match. Tested on a $4 \times 6$ grid, this construction reproduces the exact transfer function within 0.2% at each wavevector. We estimate a relative uncertainty of about 0.3% for the prediction in main-text Fig. 4C.

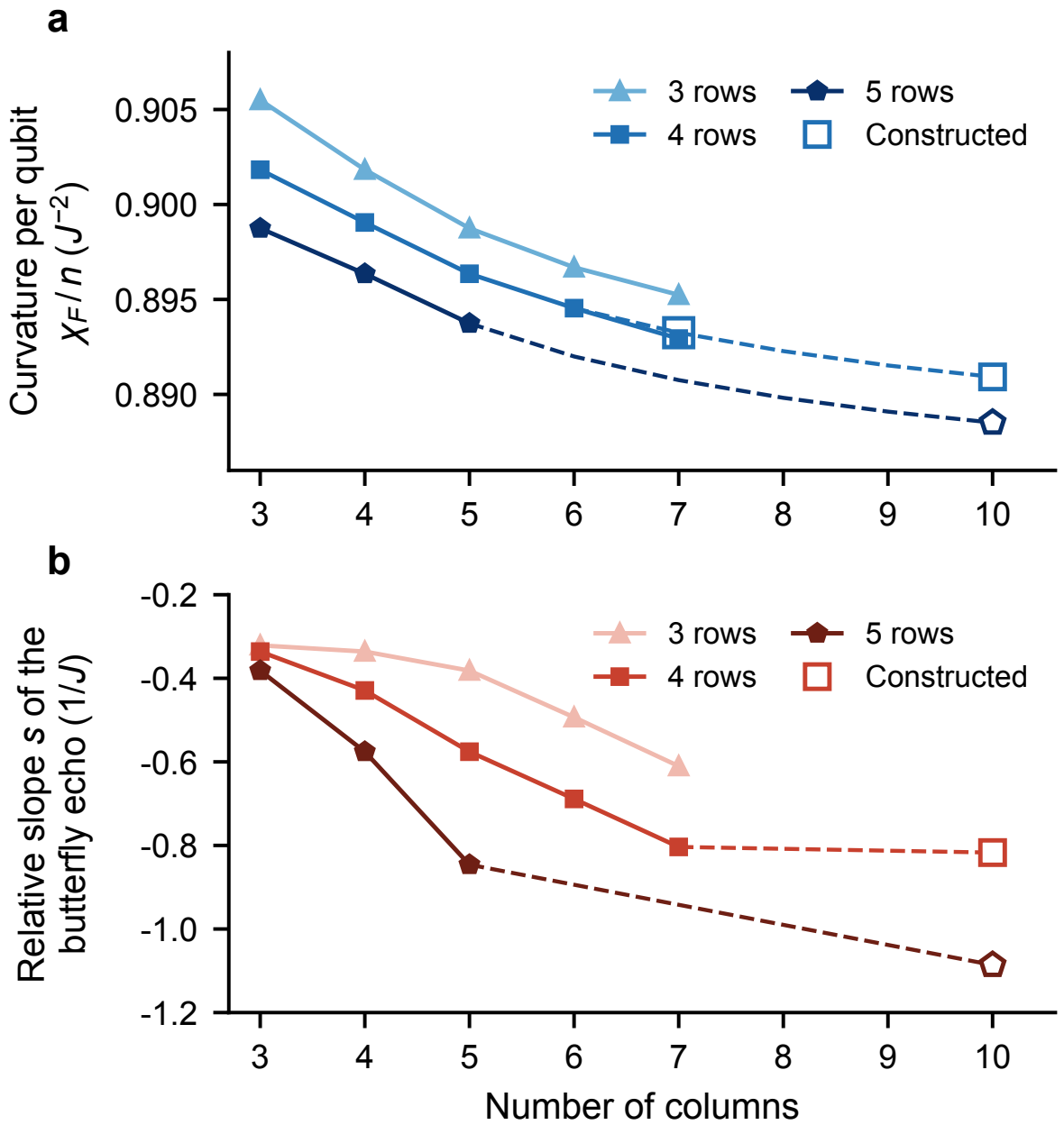


FIG. 21. **Convergence with the number of columns at $t = 1$.** The data points are all from numerical simulations. **a**, $\chi_F/n$ of noiseless grids with three, four and five rows against the number of columns. Dashed lines are constructed values, with open markers for seven columns of the four-row grid and for the 40- and 50-qubit grids. **b**, Relative slope $s$ of the butterfly echo for the center qubit of these grids. Open markers are the values constructed for the butterfly sites of the 40- and 50-qubit grids, which have three columns on one side and six on the other. Dashed lines connect the exact slope for the simulated grid to the estimated slope at ten columns.

On the $5 \times 10$ grid, the field is constant within each column, so we need only the sum of $g_{ij}$ for each pair of columns. We obtain the uniform response from the increment per added column (Section IV B). For the nonuniform patterns at $t \leq 1.4$, we construct the ten-column matrix from the exact five-column matrix. We match column pairs by separation and by their distances to the grid ends within the light-cone radius $v_B t$. Beyond four columns of separation, we continue the last matrix element with a factor $e^{-0.6}$ per additional column. As the light cone grows, the shorter grid captures less of the response. In a test that predicts five columns from four, the largest error among nonuniform modes rises from 1.2% at $t = 0.6$ to 7.5% at $t = 1$ and 21% at $t = 1.4$.

At $t = 2$ the light cone spans more than five columns, so we estimate the nonuniform response directly in wavevector space. The exact $4 \times 5$ and $5 \times 5$ grids agree within 5% at each shared column wavevector. We use the $5 \times 5$ transfer function at the wavevectors it shares with the $5 \times 10$ grid, interpolate linearly at intermedi-

ate wavevectors, and retain the last value at the highest wavevector. Applying this interpolation from four to five columns gives errors of up to 31%. We therefore use the constructed reference in Fig. 17b only for a qualitative comparison at long evolution times.

### D. Continuous-time limit and Trotter errors

We compare the experimental data with noiseless simulations of the implemented circuit at its step size $\Delta t = 0.2/J$. To determine how the finite step size affects the field scan, we extrapolate the global, single-site, and $3 \times 3$ block curvatures to continuous time. For each curvature $\chi$, we combine its values at $n_s$ and $2n_s$ steps at fixed $t$ as $[4\chi(2n_s) - \chi(n_s)]/3$ to cancel the leading error proportional to $\Delta t^2$ [20, 21]. The dotted lines in Fig. 11 show these results. On the 20-qubit grid at $h = 3J$ and $t = 2$, extrapolation from 40 and 80 steps gives $\chi_F = 70.357$. Direct propagation of the state and its field derivative under $H(h)$ gives 70.356. For comparison with the expansion in Section V C, we average $\chi_F/(nt^2)$ over one oscillation period $\pi/(2h)$ centered at $t = 2$, obtaining the value 0.880 quoted in Methods.

At this operating point, the experimental step size gives $\chi_F = 70.63$, only 0.4% above the continuous-time value. The local probes are more sensitive to the step size. Reducing $\Delta t$ from $0.2/J$ to $0.05/J$ lowers the single-site echo curvature $\chi_{\text{center}}$ by about 11%. For the butterfly echo, the fitted relative slope changes from $-0.72/J$ at the experimental step size to $-0.50/J$ in continuous time.

The agreement for the global echo also depends on the field. At $t = 2$ the circuit susceptibility exceeds the continuous-time value by 23.5% at $h = 1.5J$ and falls below it by 8.5% at $h = 5J$ (Fig. 11a). The downturn at larger fields follows from a symmetry of the discrete circuit. Increasing $h$ by $\pi/(2\Delta t)$ adds a global $\pi$ rotation about $X$ to each field layer. These rotations commute with the coupling layers and cancel in the echo, making $\chi_F$ periodic in $h$. Conjugation by $\prod_i Z_i$ reverses the field and preserves both the couplings and the initial state, so $\chi_F$ is also even in $h$. The circuit curve therefore reflects about $h = \pi/(4\Delta t) = 3.93J$, while the continuous-time susceptibility continues to increase over the field range shown.

### E. Classical computability of the quantities measured

We expect the quantities measured in this work to remain within reach of classical computation, and we summarize here how far our own references extend. Exact simulation provides references for $\chi_F$ and the butterfly return-probability sweeps on the grids of 10, 20 and 28 qubits. A state of 28 qubits occupies 2 GB in single precision, and each further qubit doubles this size. For larger grids the measured quantities remain computable because they are sums of local contributions (Section V C). These contributions converge within a few sites, the size of the light cone, so that the cost is set by the evolution time and does not depend on $n$. At $t = 0.6$ a grid of 25 qubits determines the transfer function of the 49-qubit grid within 0.3%. At $t = 1$ grids of 15 to 28 qubits determine $\chi_F$ of the 40- and 50-qubit grids within 0.1% and the slopes of their butterfly references within 1%. For longer evolutions the light cone outgrows the grids that we can simulate exactly. Our references for the 50-qubit grid are then qualitative, and we computed no noiseless values for the frames of the full processor in main-text Fig. 1 other than the written image, to which the ideal sequence returns. Approximate classical methods for the dynamics of this model [22], among them methods that follow the evolution of operators [23, 24], may extend the references to these cases.

## V. THEORY

### A. Fisher information of the echo and the generator autocorrelation

Methods introduces the generator $G$ of the field dependence of the circuit through $\partial_h U = iGU$ [25]. Here we derive the relations between $G$ and the measured quantities, and we resolve the curvature of the echo into correlations between the steps of the evolution.

We first show that the curvature of the global echo is the variance of $G$. Since $\partial_h^2 U = (i\,\partial_h G - G^2)\,U$, the overlap of the two states of the echo is $\langle\psi(h)|\psi(h+\delta)\rangle = 1 + i\delta\langle G\rangle - \frac{1}{2}\delta^2\big(\langle G^2\rangle - i\langle\partial_h G\rangle\big)$ to second order in $\delta$, with expectation values in $|\psi(h)\rangle$. Up to terms of third order in $\delta$ its squared modulus is

$$P_0(\delta) = 1 - \delta^2\,\mathrm{Var}(G), \tag{6}$$

where $\mathrm{Var}(G) = \langle G^2\rangle - \langle G\rangle^2$, and hence $\chi_F = \mathrm{Var}(G)$. The quantum Fisher information of a pure state is $4\big(\langle\partial_h\psi|\partial_h\psi\rangle - |\langle\psi|\partial_h\psi\rangle|^2\big)$ [26]. With $\partial_h|\psi\rangle = iG|\psi\rangle$ this expression equals $4\,\mathrm{Var}(G)$, so that $F_Q = 4\chi_F$ [27].

A single shot provides the Fisher information $F = (\partial_\delta P_0)^2/[P_0(1 - P_0)]$ of its binary outcome (Methods). For a Gaussian return-probability curve $P_0(\delta) = P_0(0)\,e^{-\hat{\chi}\delta^2}$ near the maximum, gate errors reduce $P_0(0)$ below one and inserting this form gives

$$F(\delta) = \frac{4\hat{\chi}^2\delta^2\,P_0(\delta)}{1 - P_0(\delta)}. \tag{7}$$

Without noise this form gives $F \to 4\chi_F$ for $\delta \to 0$ and 58% of this value at $\chi_F\delta^2 = 1$. For $P_0(0) \ll 1$ the denominator is close to one, and $F$ is largest at $\hat{\chi}\delta^2 = 1$, where it amounts to $4\hat{\chi}\,P_0(0)/e$. The information per shot thus falls in proportion to $P_0(0)$ while the curvature remains measurable, which limits this readout on large grids and at long evolution times.

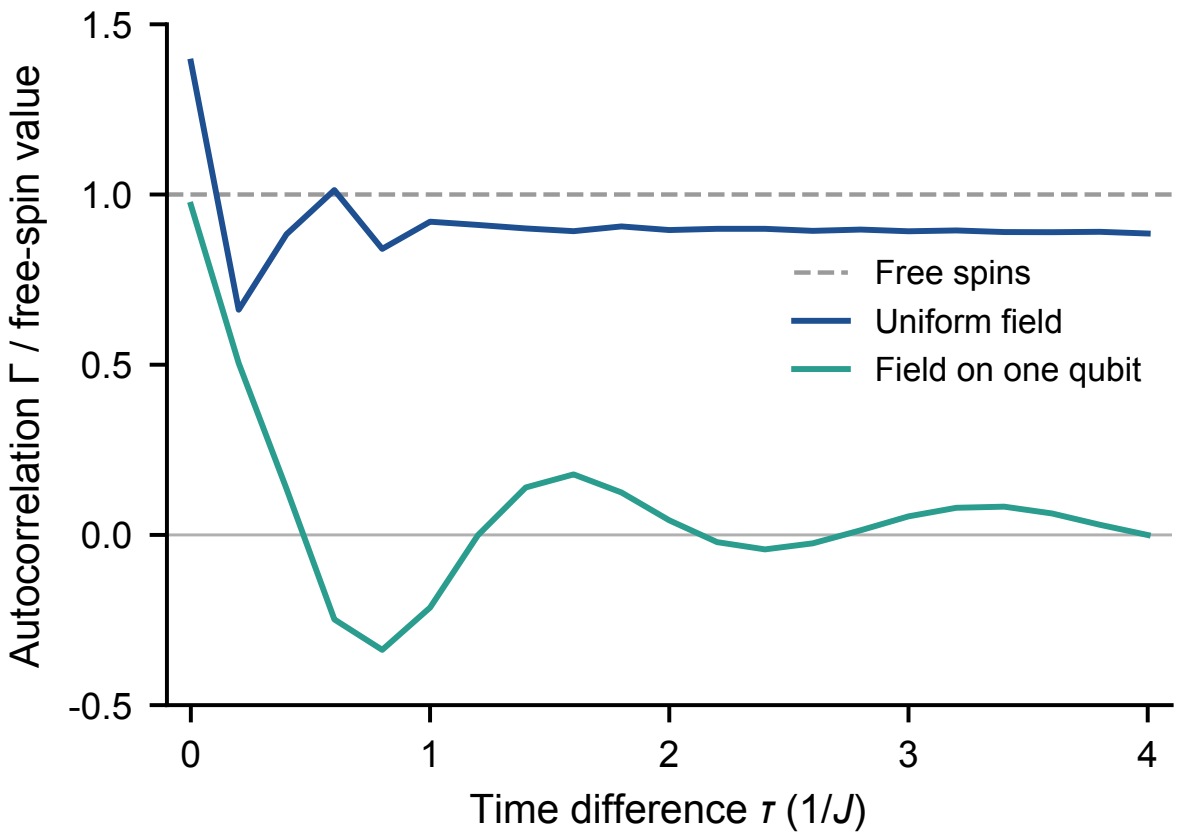


FIG. 22. **Autocorrelation of the echo generators.** Autocorrelation $\Gamma$ normalized by free spin values against the time difference $\tau$ (in units of $1/J$) in the noiseless 20-qubit circuit, for the total transverse magnetization (blue) and for $X_i$ of the center qubit (teal). Each curve is averaged over the earlier of the two times along an evolution of 60 steps and divided by its value for free spins (dashed line).

We now resolve the curvature in time [28, 29]. The generator is a sum over the steps, $G = \Delta t \sum_{m=1}^{n_s} M_m$ with $M_m = S^m M S^{-m}$, where $S$ is one step of the circuit (Methods) and $M = \sum_i X_i$ is the total transverse magnetization. The operator $M_m$ represents $M$ at the field layer of the $m$-th step counted from the end of the evolution. The variance of $G$ is

$$\begin{aligned} \chi_F &= \Delta t^2 \sum_{m,m'=1}^{n_s} \Gamma(m,m'), \\ \Gamma(m,m') &= \tfrac{1}{2}\langle\{M_m, M_{m'}\}\rangle - \langle M_m\rangle\langle M_{m'}\rangle, \end{aligned} \tag{8}$$

in which $\Gamma$ is the autocorrelation of the magnetization between two layers separated by the time $\tau = |m-m'|\Delta t$. The curvature $g_{ii}$ of a single-site echo obeys this relation with $M$ replaced by $X_i$. For free spins $M_m = M$ and $\Gamma = n$ for all pairs of layers, which gives $\chi_F = nt^2$. In general the curvature grows as $t^2$ as long as $\Gamma$ retains a finite value at large $\tau$. If $\Gamma$ decays within a correlation time, only pairs of nearby layers contribute. Their number is proportional to $n_s$, and the curvature grows at most linearly with $t$.

We compute both autocorrelations for the noiseless 20-qubit circuit (Fig. 22). For the uniform offset $\Gamma$ settles after five steps at about 0.90 of the free-spin value. For the offset on one qubit it falls to 0.14 within two steps, changes sign and decays in an oscillation about zero. Pairs of distant layers thus contribute almost fully to the information about a uniform field, whereas their contributions largely cancel for the field on one qubit. This difference underlies the different growth of the global and single-site echo protocols in main-text Fig. 3A. The plateau of the uniform offset reflects the approximate conservation of $M$ [30, 31] (Section V C).

## B. Bounds for the butterfly echo and the local readout

### *1. Bound on the butterfly echo*

The butterfly echo prepares the state $|\psi_B\rangle = U^\dagger B\, U|0\rangle^{\otimes n}$. A measurement on this state provides at most its quantum Fisher information $F_Q[\psi_B]$ about $h$ [26], and Methods outlines that this quantity cannot grow with $n$. The argument rests on the locality of the dynamics alone. We therefore state the result for a general class of circuits and for arbitrary initial states, and we extend it to continuous-time evolution under local Hamiltonians.

We consider $n$ qubits joined by couplers and call two qubits neighbors if a coupler joins them. The distance $d(i,j)$ between qubits $i$ and $j$ in sites is the number of couplers on the shortest path between them, and the set $R_i$ contains the qubits within $n_s$ sites of qubit $i$ and qubit $i$ itself. We assume that the number of qubits within a given distance of a qubit has a bound that does not depend on $n$, as on a lattice of any dimension. The circuits have the form

$$U(h) = W_{n_s}\, e^{ih\Delta t M} \cdots W_2\, e^{ih\Delta t M}\, W_1\, e^{ih\Delta t M}, \tag{9}$$

in which each $W_m$ is a layer of gates that do not depend on $h$. A layer consists of mutually commuting two-qubit gates, each on a pair of neighboring qubits, and it may contain single-qubit gates before and after them. Gates on disjoint pairs commute, so that a layer of arbitrary two-qubit gates on disjoint pairs, as in a brickwork circuit, is included. Conjugation with $W_m$ or $W_m^\dagger$ then maps an operator that acts on a set of qubits to an operator that acts on this set and its neighbors, and it involves only the gates on these qubits. The layers may differ from step to step. The circuit of Methods is the case $W_m = \prod_{\langle i,j\rangle} e^{iJ\Delta t Z_i Z_j}$ on a square grid, in which all two-qubit gates of a step commute and form one layer. A circuit of this form obeys $\partial_h U = iGU$ with $G = \sum_i G_i$ and

$$G_i = \Delta t \sum_{m=1}^{n_s} Q_m X_i Q_m^\dagger, \tag{10}$$

where $Q_m = W_{n_s} e^{ih\Delta t M} W_{n_s-1} \cdots e^{ih\Delta t M} W_m$ is the part of the circuit applied after the field rotations of step $m$. The operator $G_i$ generates the dependence of $U$ on the field of qubit $i$ alone. For the circuit of Methods these operators are the generators given there, in which the steps are counted from the end of the evolution.

**Theorem 1** (Bound on the butterfly echo)**.** *Let $U(h)$ be a circuit of the form of equation (9) with $n_s$ steps, $|\psi_0\rangle$ an arbitrary initial state of the $n$ qubits and $B$ a unitary that acts on the butterfly site $a$. The quantum Fisher information of the state $|\psi_B\rangle = U^\dagger B U|\psi_0\rangle$ about $h$ satisfies*

$$F_Q[\psi_B] \leq 16\, t^2 N_B^2, \tag{11}$$

*where $t = n_s \Delta t$ and $N_B = |R_a|$ is the number of qubits within $n_s$ sites of the butterfly site. By the assumption on the couplers this number has an upper bound that does not depend on $n$, and $N_B \leq 2n_s^2 + 2n_s + 1$ on a square grid.*

*Proof.* Since $\partial_h U = iGU$ and $G$ is Hermitian,

$$\partial_h |\psi_B\rangle = -i\, U^\dagger [G, B]\, U |\psi_0\rangle. \tag{12}$$

The quantum Fisher information of a pure state is at most four times the squared norm of its derivative, and $U$ is unitary, so that $F_Q[\psi_B] \leq 4\, \|[G, B]\|^2$ with the operator norm $\| \cdot \|$. The operator $Q_m$ contains at most $n_s$ layers and field rotations. A layer extends the set of qubits on which an operator acts by the neighbors of this set, and a field rotation leaves this set unchanged. Hence $Q_m X_i Q_m^\dagger$ acts within $n_s$ sites of qubit $i$, and $G_i$ acts on $R_i$. The commutator $[G_i, B]$ therefore vanishes unless $a \in R_i$, which is equivalent to $i \in R_a$. For these qubits $\|[G_i, B]\| \leq 2\, \|G_i\|\, \|B\| \leq 2t$, since $\|G_i\| \leq n_s \Delta t$. Summing over the $N_B$ qubits of $R_a$ gives $\|[G, B]\| \leq 2tN_B$ and the bound of equation (11). On a square grid at most $4\ell$ qubits lie at a distance of $\ell$ sites from a given qubit, so that $N_B \leq 1 + \sum_{\ell=1}^{n_s} 4\ell = 2n_s^2 + 2n_s + 1$. $\square$

The theorem applies to any measurement on $|\psi_B\rangle$, including the return probability $P_0$ and the expectation values $\langle Z_j \rangle$, which for the initial state $|0\rangle^{\otimes n}$ are the out-of-time-order correlators [32] of $U^\dagger B U$ and $Z_j$. Since the proof uses operator norms, it holds for entangled initial states as well. Its assumptions can be relaxed further without a change of the argument. The field may couple to Hermitian single-qubit operators of unit norm other than $X_i$, which may differ between qubits and between steps. If $B$ acts on several qubits, $N_B$ counts the qubits within $n_s$ sites of any of them. If a step consists of several layers that do not commute, the distance $n_s$ in the definition of $R_i$ is multiplied by the number of layers per step. Finally, sequences with several insertions of $B$ measure correlators of higher order [33]. For two insertions separated by a unitary that does not depend on $h$, the derivative of the state contains two commutators of the form of equation (12), and the bound holds with $N_B$ replaced by $2N_B$.

**Corollary 1.1** (Continuous-time evolution)**.** *Let $U(h) = e^{-iH(h)t}$ with $H(h) = H_0 - hM$, where $H_0$ is a sum of terms of finite range and bounded norm, and let the number of qubits at a distance $\ell$ from a qubit grow at most as a power of $\ell$. For an arbitrary initial state and a unitary $B$ on the butterfly site,*

$$F_Q[\psi_B] \leq 16\, t^2\, (N_{\mathrm{LR}} + \epsilon)^2, \tag{13}$$

*where $N_{\mathrm{LR}}$ is the number of qubits within $v_{\mathrm{LR}} t$ sites of the butterfly site, $v_{\mathrm{LR}}$ is a Lieb–Robinson velocity, and $\epsilon$ does not depend on $n$ and grows at most as a power of $t$. The Hamiltonian of the main text is the case $H_0 = -J \sum_{\langle i,j \rangle} Z_i Z_j$ on a square grid.*

*Proof.* The proof of Theorem 1 holds up to $F_Q[\psi_B] \leq 4\, \|[G, B]\|^2$ with $G_i = \int_0^t \mathrm{d}u\, e^{-iHu} X_i\, e^{iHu}$. The Lieb–Robinson bound [34] in the form of Ref. [35] provides constants $\xi$, $\mu$ and $v_{\mathrm{LR}}$ that are set by $H_0$ and the arrangement of the couplers and do not depend on $n$, such that $\|[e^{-iHu} X_i\, e^{iHu}, B]\| \leq \xi\, e^{-\mu[d(i,a) - v_{\mathrm{LR}} u]}$. We apply it to the qubits with $d(i, a) > v_{\mathrm{LR}} t$ and bound the norm of the commutator by 2 for the others. This gives $\|[G, B]\| \leq 2tN_{\mathrm{LR}} + \xi t \sum_i e^{-\mu[d(i,a) - v_{\mathrm{LR}} t]}$, where the sum runs over the qubits with $d(i, a) > v_{\mathrm{LR}} t$. Since the number of qubits at a given distance grows at most as a power of this distance, the sum is bounded by a value that does not depend on $n$ and grows at most as a power of $t$. We write this bound of the second term as $2t\epsilon$. $\square$

For the circuit of the experiment the cones of these bounds are larger than the light cone of radius $v_B t$ drawn in main-text Fig. 2D. The cone of the circuit advances by one site per step, which is five sites per unit time, and contains all qubits whose field can affect the echo. The butterfly velocity $v_B \approx 2$ sites per unit time describes the region in which this effect is substantial [19]. The bounds are obtained by summing the largest possible contribution from each qubit inside the circuit light cone, so that they can be far from tight. For example, on the 20-qubit grid at $t = 1$ the cone contains all qubits and the bound is 6,400, whereas the exact values are $F_Q[\psi_B] = 12.5$ and $4\chi_F = 71.7$. The theorem thus establishes that the information of a butterfly echo cannot grow with $n$ at fixed $t$. The comparison with the global echo at the sizes of the experiment rests on the exact and measured values (Fig. 9).

### *2. Fisher information accessible to local readout*

The local readout measures the qubits of the forward state $|\psi(h)\rangle$. A measurement on qubit $i$ alone provides at most the quantum Fisher information $F_i$ of its reduced state $\rho_i$, the local QFI of equation (4). The locality argument of Theorem 1 limits this quantity as well.

**Proposition 2** (Local readout)**.** *For the circuits and initial states of Theorem 1, the local QFI of qubit $i$ in the state $|\psi(h)\rangle = U|\psi_0\rangle$ satisfies*

$$F_i \leq 4\chi(R_i) \leq 4\, t^2 |R_i|^2, \tag{14}$$

*where $\chi(R) = \sum_{j,j' \in R} g_{jj'}$ is the curvature of the echo with the field offset on the qubits of $R$.*

*Proof.* For an operator $O$ on qubit $i$, $\partial_h \langle O \rangle = -i \langle [G, O] \rangle$ in the state $|\psi(h)\rangle$. Only the generators $G_j$ with $j \in R_i$ contribute, because the others act on sets of qubits that do not contain qubit $i$. The state $\rho_i$ and its derivative $\partial_h \rho_i$ therefore coincide with those obtained when the field is varied on the qubits of $R_i$ alone. The quantum Fisher information is determined by a state and its first derivative, and it does not increase when qubits

are discarded [36]. Hence $F_i$ is at most the quantum Fisher information of $|\psi(h)\rangle$ about a field on $R_i$, which is $4\,\mathrm{Var}\big(\sum_{j\in R_i} G_j\big) = 4\chi(R_i)$. The second inequality follows from $\|G_j\| \leq t$. $\square$

A single qubit thus holds at most the information of the global state about the field on the qubits of $R_i$, and $F_i$ cannot grow with $n$ at fixed $t$. The argument applies to the reduced state of several qubits with $R_i$ replaced by the union of their sets. Since the local readout measures all qubits in each shot, its total information can nevertheless grow with $n$, and it differs from the global echo in its dependence on time. An uncoupled qubit has a Bloch vector of unit length that rotates by $-2ht$ about the $x$-axis, which gives $F_i = 4t^2$. With the couplings the qubit becomes entangled with its surroundings, its Bloch vector shrinks, and the response $\partial_h \mathbf{r}_i$ no longer accumulates over the steps. In the noiseless 20-qubit circuit we find that the mean of $F_i$ over the qubits never exceeds 1.1 in units of $1/J^2$ and falls to 0.14 at $t = 2.6$ (Fig. 19), while $4\chi_F/n$ grows as $3.5\,t^2$.

The mean of $F_i$ is the largest information per qubit that a readout of individual qubits could provide if the outcomes on different qubits were independent. In practice we measure all these qubits in each shot, and their outcomes can fluctuate together. To include their correlations, we consider an estimate of $h$ from the mean of an observable $O$ over many shots, which has an information per shot of $(\partial_h \langle O\rangle)^2/\mathrm{Var}(O)$ [37]. Maximizing this ratio over sums of single-qubit observables bounds the information available from their sample means in any product measurement basis. On the 20-qubit grid at $t = 2$ we obtain 0.09 per qubit, compared with a mean local QFI of 0.51. Its extension to sums of one- and two-qubit operators is the bound shown in Fig. 23a as we will show next.

### 3. *Classical decoding of the forward state*

The local readout measures the qubits of the forward state $|\psi(h)\rangle = U(h)|0\rangle^{\otimes n}$ one at a time. A classical decoder such as a neural network could instead process the measured bitstrings as a whole and exploit the correlations among the qubits. Its precision remains limited by the Fisher information of the statistics that it extracts from the bitstrings. Here we compute this information for a uniform field on noiseless circuits and compare it with the quantum Fisher information $F_Q = 4\chi_F$ of the forward state, which grows as $nt^2$. Our computations lead to three conclusions. Firstly, the statistics of few qubits yield an information per qubit of order one that does not grow with the evolution time. Secondly, the parity of all bits performs better on small grids, but its share of $F_Q$ decreases exponentially with the number of qubits. Thirdly, the remaining information resides in correlations among many qubits, and a decoder can use them only with a model of the scrambled state.

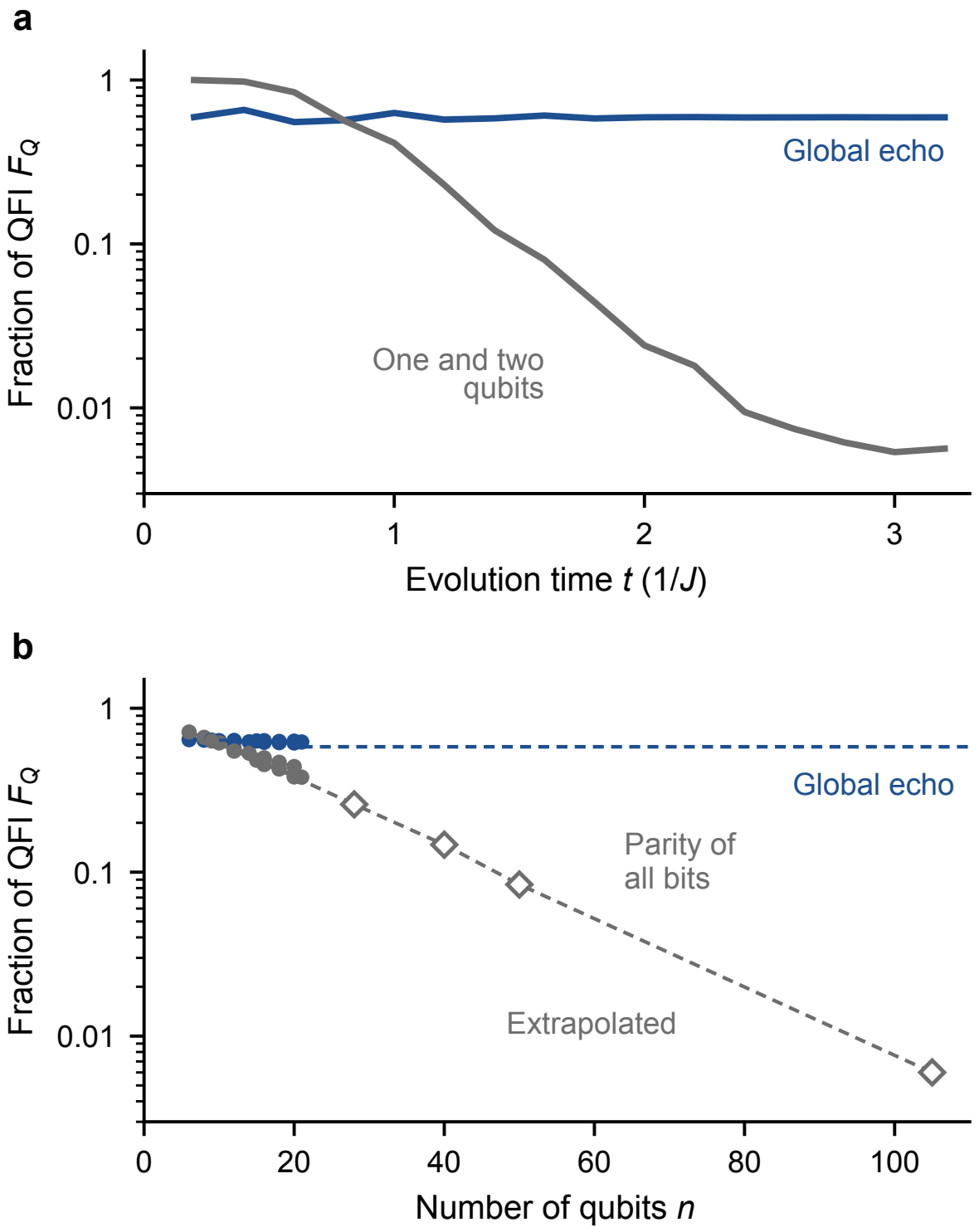


FIG. 23. **Classical decoding of the forward state.** Both panels show the share of the quantum Fisher information $F_Q$ of the forward state about a uniform field that a given statistic holds on noiseless circuits. **a**, Upper bound for the statistics of one and two qubits in any product basis (gray) and return probability of the global echo at $\chi_F\delta^2 = 1$ (blue) on the 20-qubit grid. **b**, Parity of all bits along its optimal readout axis (gray) and return probability of the global echo (blue) at $t = 1$. Filled circles are exact numerical values and open diamonds are extrapolations to the grids used in experiments. The dashed line marks the value for a Gaussian return-probability curve.

We first restrict the decoder to the statistics of one and two qubits. On the 20-qubit grid these statistics hold at most 41% of $F_Q$ at $t = 1$ for any product measurement basis, and this bound falls to 2.4% at $t = 2$ and to 0.5% at $t = 3$ (Fig. 23a). In absolute terms the bound never exceeds 1.5 per qubit in units of $1/J^2$ and falls to 0.17 at $t = 3$, whereas $F_Q$ per qubit grows as $3.5\,t^2$. The return probability of the global echo at an offset with $\chi_F\delta^2 = 1$ holds about 60% of $F_Q$ at each of these times. The global echo therefore reads 25 times more information than this decoder at $t = 2$ and 110 times more at $t = 3$.

The information has not left the bitstrings, since at $t = 2$ the complete distribution of outcomes in a single $Y$-basis still holds 43% of $F_Q$. Yet we find that a decoder needs correlations among at least ten qubits to recover half of this amount. It can use such correlations only with a model of the joint distribution of many qubits as a function of the field. Such a model could require a simulation of the scrambling dynamics or a set of training data that resolves the distribution.

The measured parity of the bitstring along a readout axis is one statistic of all qubits that requires no model of these correlations. In the $Z$ basis the parity expectation equals the overlap of the forward states at $h$ and $-h$. Rotating the readout axis about $X$ inserts a collective $X$ rotation into this overlap. The couplings cancel in this overlap to first order in $J/h$ only, so that the parity amounts to an approximate echo formed in post-processing. We compute the QFI share of the parity along its optimal readout axis on grids of 6 to 21 qubits at $t = 1$ and find that it decreases exponentially with the grid size, from 72% on 6 qubits to 38% on the 20-qubit grid (Fig. 23b). On these grids the share is proportional to the square of the parity expectation value, and the logarithm of this value is linear in the numbers of qubits and couplers. We use these two relations to extrapolate to the grids of the experiment and obtain 8% on 50 qubits and less than 1% on the 105-qubit processor. By contrast, the return probability of the global echo holds between 61% and 64% of $F_Q$ on the computed grids. On larger grids the return-probability curve tends to a Gaussian, for which this share is 58% (equation (7)).

Among the statistics that we examined, only correlations among many qubits give a classical decoder access to the information that grows as $nt^2$ on large grids. Decoding these correlations can amount to simulating the scrambling dynamics. In the global echo the processor performs this decoding itself, because the backward evolution converts these correlations into the return probability of a single outcome. These conclusions apply to noiseless circuits and to the uniform component of the field. We find that a field alternating between neighboring qubits remains visible in single-qubit expectation values, because it drives a current of the transverse magnetization.

## C. Extensive Fisher information of the global echo

### *1. Locality and extensive scaling*

The main text states that the Fisher information of the global echo is extensive. Here we show that the locality of the dynamics makes $\chi_F$ a sum of contributions from the individual qubits, each of which is determined by the surroundings of its qubit. We write $\chi_F = \sum_i \gamma_i$ with $\gamma_i = \sum_j g_{ij}$.

**Proposition 3** (Local contributions to the curvature)**.** *Let $U(h)$ be a circuit of the form of equation (9) and let the initial state $|\psi_0\rangle$ be a product of single-qubit states. Then $g_{ij} = 0$ if $d(i,j) > 2(n_s - 1)$. For the other pairs $|g_{ij}| \leq t^2$, and $g_{ij}$ depends only on the gates and on the initial states of the qubits within $n_s - 1$ sites of qubit $i$ or of qubit $j$.*

*Proof.* Since $|\psi(h)\rangle = U|\psi_0\rangle$, $g_{ij}$ is the covariance of $U^\dagger G_i U$ and $U^\dagger G_j U$ in the initial state. Equation (10) gives $U^\dagger G_i U = \Delta t \sum_{m=0}^{n_s-1} (S_m \cdots S_1)^\dagger X_i \, S_m \cdots S_1$, where $S_m = W_m e^{ih\Delta t M}$ is step $m$ of the circuit and the term with $m = 0$ is $X_i$. As in the proof of Theorem 1, the term with $m$ steps acts within $m$ sites of qubit $i$ and involves only the gates on these qubits. Hence $U^\dagger G_i U$ acts within $n_s - 1$ sites of qubit $i$ and is determined by the gates within this distance. In a product state the covariance of two operators depends only on the states of the qubits on which they act, and it vanishes if the two operators act on disjoint sets of qubits. The two sets are disjoint if $d(i,j) > 2(n_s - 1)$. Finally, the magnitude of a covariance is at most the product of the two operator norms, and $\|G_i\| \leq t$. $\square$

The proposition has three consequences. First, on a square grid at most $8(n_s - 1)^2 + 4(n_s - 1) + 1$ elements $g_{ij}$ differ from zero for a given qubit $i$, so that $\chi_F$ is at most this number times $nt^2$. For a fixed number of steps the information of the global echo therefore grows at most in proportion to $n$, in agreement with the general result for product states that evolve under local Hamiltonians [38]. Second, the circuit of Methods applies identical gates on all couplers to qubits that all start in $|0\rangle$, so that $\gamma_i$ is determined by the grid within $3(n_s - 1)$ sites of qubit $i$. All qubits at this distance or farther from the outermost qubits of the grid contribute an identical amount, to which $\chi_F/n$ converges for grids that grow in both directions. On a grid with a fixed number of rows, no pair of qubits with $g_{ij} \neq 0$ is affected by both ends of the grid once the number of columns reaches $4(n_s - 1)$. From this length on, each added column raises $\chi_F$ by a constant increment. This property underlies the construction of the 40- and 50-qubit references in Methods. Third, $\chi_F \geq n \min_i \gamma_i$, so that the information is extensive if the contributions $\gamma_i$ have a positive lower bound.

Whether this bound is positive depends on the dynamics and on the initial state. For a single step from $|0\rangle^{\otimes n}$, $g_{ij} = \Delta t^2$ for $i = j$ and zero otherwise for any circuit of this class, and $\chi_F = nt^2$ exactly. For the longer evolutions of the experiment we rely on exact computations on the grids that we can simulate. On the 20-qubit grid all $\gamma_i$ lie between $0.63\,t^2$ and $1.24\,t^2$ for $t$ up to 3.2. At $t = 1$ the increment per column amounts to $0.8855\,t^2$ per qubit for four rows and to $0.8833\,t^2$ for five rows. These values converge over shorter distances than the proposition guarantees. At $t = 1$ it guarantees a constant increment from 16 columns on, whereas the increment from five to six columns already reproduces the exact value of the 28-qubit grid within 0.1% (Methods). As for the bound of Section V B, the reason is that the cone of the circuit advances by five sites per unit time, more than twice the butterfly velocity. For continuous-time evolution the Lieb–Robinson bound replaces the strict cone [35]. The elements $g_{ij}$ then decay exponentially with the distance between the two qubits beyond $2v_{\mathrm{LR}}t$, and the increment per column approaches a constant exponentially.

### 2. *Second-order expansion of the retained fraction in $J/h$*

Methods states that $\chi_F/(nt^2) = 1 - (J/h)^2\kappa(t)$ to second order in $J/h$, with a coefficient $\kappa(t)$ of order one. Here we derive this coefficient for continuous-time evolution under $H(h)$ and compare the result with exact values.

We write $Z_i = \sigma_i^+ + \sigma_i^-$, where the operators $\sigma_i^\pm = (Z_i \mp iY_i)/2$ raise and lower the eigenvalue of $X_i$. The couplings then separate into three parts,

$$-J\sum_{\langle i,j\rangle} Z_iZ_j = V_0 + V_+ + V_-, \tag{15}$$

Here $V_0 = -J\sum_{\langle i,j\rangle}(\sigma_i^+\sigma_j^- + \sigma_i^-\sigma_j^+)$ is the exchange term and $V_\pm = -J\sum_{\langle i,j\rangle}\sigma_i^\pm\sigma_j^\pm$ are the pair terms. The exchange term commutes with $M$, whereas $[M, V_\pm] = \pm 4V_\pm$. The Schrieffer–Wolff transformation of Methods [39, 40] eliminates the pair terms order by order in $J/h$ [41]. To second order it yields the dressed magnetization

$$\tilde{M} = M - \frac{V_+ + V_-}{h} + \frac{[V_+ - V_-, V_0] - [V_+, V_-]}{4h^2}, \tag{16}$$

whose commutator with $H$ is of order $J^3/h^2$ and contains no term that commutes with $M$ at this order. The magnetization in the Heisenberg picture, $M(u) = e^{iHu}Me^{-iHu}$, then consists of a slowly varying part and of terms that oscillate at multiples of the frequency $4h$,

$$M(u) = \tilde{M} - \frac{1}{4h^2}\, e^{iV_0u}\,[V_+, V_-]\,e^{-iV_0u} + \ldots \tag{17}$$

In the second term the exchange dynamics acts on the operator $[V_+, V_-]$, which commutes with $M$.

The curvature is $\chi_F = \int_0^t\!\int_0^t \Gamma(u, u')\,\mathrm{d}u\,\mathrm{d}u'$, where $\Gamma(u, u')$ is the autocorrelation of $M(u)$ and $M(u')$ in the initial state, the continuous-time form of equation (8). Averaged over the oscillating terms, equation (17) gives to second order

$$\Gamma(u, u') = n - \frac{J^2}{4h^2}\Big[\sum_i \frac{z_i(2 - z_i)}{2} + \Phi(u) + \Phi(u')\Big], \tag{18}$$

where $z_i$ is the number of neighbors of qubit $i$ and

$$\Phi(u) = \frac{1}{J^2}\,\mathrm{Re}\,\langle 0|^{\otimes n} e^{iV_0u} M\,[V_+, V_-]\,e^{-iV_0u}|0\rangle^{\otimes n}. \tag{19}$$

The first term in the brackets stems from the variance of $\tilde{M}$ and the other two from the covariance of $M$ with the second term of equation (17). Integration over the two times yields

$$\kappa(t) = \frac{1}{4n}\Big[\sum_i \frac{z_i(2 - z_i)}{2} + \frac{2}{t}\int_0^t \Phi(u)\,\mathrm{d}u\Big]. \tag{20}$$

This result holds for $t \gg 1/h$ and for $\chi_F/(nt^2)$ averaged over one period $\pi/(2h)$ of the oscillation.

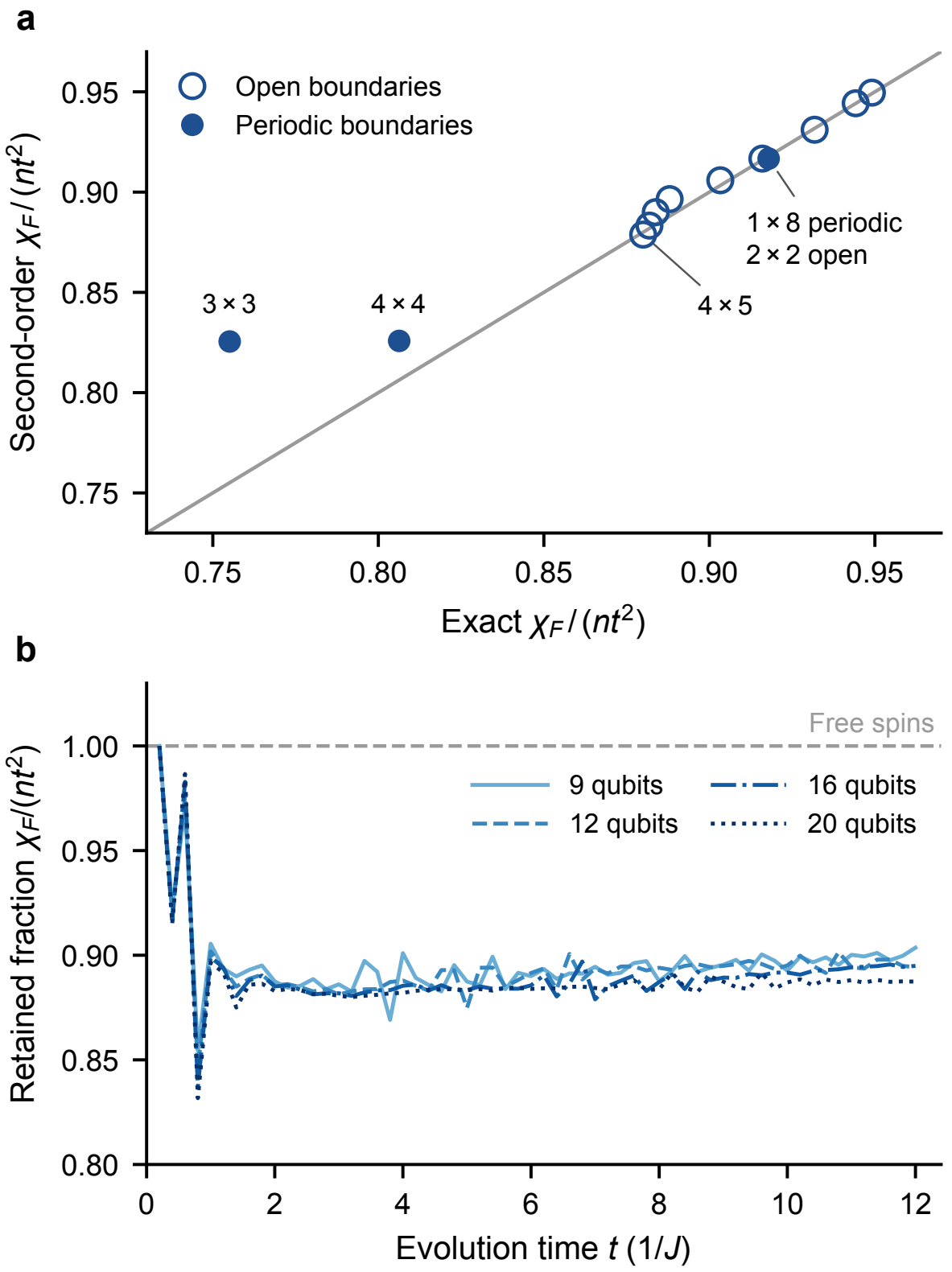


FIG. 24. **Retained fraction of the free-spin value.** The data points are numerical results. **a**, Second-order expansion against the exact value of $\chi_F/(nt^2)$ for continuous-time evolution at $h = 3J$ and $t = 2$, on twelve grids of 3 to 20 qubits with open (open) and periodic (filled) boundaries. Unlabeled points represent open grids of sizes $1 \times 3$, $1 \times 4$, $1 \times 8$, $2 \times 3$, $3 \times 3$, $3 \times 4$ and $4 \times 4$. Exact values are averaged over one period of the fast oscillation, and the line marks equality. **b**, Exact value of $\chi_F/(nt^2)$ of the discrete-time circuit against the evolution time (in units of $1/J$) on four grids.

At $u = 0$ we find $\Phi = \sum_i z_i(z_i + 1)/4$ and therefore $\kappa = 3\sum_i z_i/(8n)$ for $Jt \ll 1$. In this limit each coupler lowers $\chi_F$ by $\frac{3}{4}(J/h)^2t^2$. On the open grids of 9 to 20 qubits the exchange dynamics changes $\Phi$ by about 10% at most. On the 20-qubit grid $\kappa$ decreases from 1.16 to 1.09 at $t = 2$, which gives the value of 0.879 quoted in Methods.

We compare the above expansion with exact values of the continuous-time evolution at $h = 3J$ and $t = 2$ on different grids (Fig. 24a). Firstly, we find that on the grids with open boundaries and on a periodic chain of 8 qubits the two agree within 0.01. Secondly, on the periodic grids of 9 and 16 qubits each qubit has four neighbors. There the expansion exceeds the exact value by 0.07 and 0.02 at $h = 3J$ as shown in Fig. 24a, which we attribute to terms of higher order, and it agrees with the exact value within about 0.01 for fields of $4J$ and above. Thirdly, on the 20-qubit grid the exact value of $(1 - \chi_F/nt^2)(h/J)^2$ at $t = 2$ stays within 7% of $\kappa$ for fields from $2.25J$ to $10J$ and departs from it at smaller

fields. The expansion thus gives a good approximation to the deficit from the free-spin value for $h \gtrsim 2J$ on open grids and for $h \gtrsim 4J$ on periodic grids.

As $\kappa(t)$ approaches a constant, the expansion predicts that $\chi_F$ grows as $t^2$ with a reduced prefactor. Higher-order terms limit this prediction at long times. In the exact continuous-time evolution of the 20-qubit grid at $h = 3J$, the retained fraction decreases slowly from 0.880 at $t = 2$ to 0.869 at $t = 5$. We also examine this behavior in the discrete-time circuit with $\Delta t = 0.2/J$. On grids of 9 to 20 qubits, $\chi_F/(nt^2)$ remains between 0.87 and 0.90 from $t = 2$ to $t = 12$ (Fig. 24b). This range extends to four times the longest evolution of the experiment.

## D. Fisher information matrix of the site fields and the transfer function

In Methods we give the return probability of an echo with probe offsets $c_i\delta$ and a static field $b_i$ in terms of the matrix $g_{ij}$. Here we derive this relation, the condition under which a set of probe patterns returns the image of the field, and the properties of the transfer function. We use the bilinear form $\chi(c, c') = \sum_{i,j} c_i g_{ij} c'_j$, so that $\chi(\mathbf{c}) = \chi(c, c)$ is the curvature of the echo with the pattern $c_i$.

With a separate field $h_i$ on each qubit the circuit obeys $\partial U/\partial h_i = iG_iU$. An offset $c_i\delta$ of these fields is generated by $\sum_i c_i G_i$, and the argument of Section V A gives the quantum Fisher information $4\chi(\mathbf{c})$ about $\delta$. In this sense $4g_{ij}$ is the quantum Fisher information matrix of the fields $h_i$ [42]. The echo of Methods compares two states of this family whose fields differ by $c_i\delta - 2b_i$ on qubit $i$. Expanding their overlap as in equation (6), we obtain to second order in the offsets and fields

$$P_0(\delta) = 1 - \chi(\mathbf{c})\,(\delta - \delta^*)^2 - 4\left[\chi(b) - \frac{\chi(c, b)^2}{\chi(\mathbf{c})}\right] \tag{21}$$

with $\delta^* = 2\chi(c, b)/\chi(\mathbf{c})$. A static field thus shifts the maximum of the sweep and leaves its curvature unchanged. It also lowers the maximum unless $b_i$ is proportional to $c_i$, because a probe compensates only the component of the field along its own pattern. Since the field acts during both halves, the derivative of the echo state with respect to $b_i$ is $2iU^\dagger G_i U|0\rangle^{\otimes n}$ to leading order, and its quantum Fisher information matrix about the static field is $16g_{ij}$.

We now expand the field in a set of $n$ patterns, $b_i = \sum_{\mathbf{k}} b_{\mathbf{k}} c_{\mathbf{k},i}$. For the sweep with the pattern $c_{\mathbf{k}}$, equation (21) gives

$$\frac{\delta^*_{\mathbf{k}}}{2} = b_{\mathbf{k}} + \sum_{\mathbf{k}' \neq \mathbf{k}} \frac{\chi(c_{\mathbf{k}}, c_{\mathbf{k}'})}{\chi(c_{\mathbf{k}})}\, b_{\mathbf{k}'}. \tag{22}$$

If the probe patterns diagonalize $g_{ij}$, the cross terms vanish and each sweep returns one coefficient of the field, $\delta^*_{\mathbf{k}} = 2b_{\mathbf{k}}$, whatever the curvatures $\chi(c_{\mathbf{k}})$. The curvatures then affect the precision of the coefficients and leave their mean values unchanged. Otherwise equation (22) is a linear relation between the maxima and the coefficients, which we solve with a known $g_{ij}$ for the letters (Section III D).

For the noiseless circuit the transfer function of Methods is $T(\mathbf{k}) = \chi(c_{\mathbf{k}})/(t^2 \sum_i c^2_{\mathbf{k},i})$. Two of its properties follow from the structure of $g_{ij}$.

**Proposition 4** (Transfer function)**.** *For any $n$ mutually orthogonal patterns, the mean of $T$ over the patterns equals the mean of $g_{ii}/t^2$ over the qubits and is at most one. Let further $(x_i, y_i)$ be the integer coordinates of qubit $i$ on a grid of $L_x$ by $L_y$ qubits and $g_{ij} = \sum_{j'} g(x_i - x_{j'}, y_i - y_{j'})$, where the kernel $g(x, y)$ is even in each coordinate and $j'$ runs over qubit $j$ and its repeated mirror images with respect to the lines half a site outside the grid. Then the cosine patterns of Methods diagonalize $g_{ij}$ and*

$$T(\mathbf{k}) = \frac{1}{t^2} \sum_{x,y} g(x, y) \cos(k_x x) \cos(k_y y), \tag{23}$$

*where the sum runs over all integer separations.*

*Proof.* The normalized patterns form an orthonormal basis, so that the sum of $\chi(c_{\mathbf{k}})/\sum_i c^2_{\mathbf{k},i}$ over the patterns is the trace of $g_{ij}$, and $g_{ii} = \mathrm{Var}(G_i) \leq t^2$. For the second statement we continue $c_{\mathbf{k}}$ beyond the grid. With the wavevectors of Methods the function $\cos[k_x(x + \frac{1}{2})]$ is even about the lines $x = -\frac{1}{2}$ and $x = L_x - \frac{1}{2}$, which lie half a site outside the grid, and the corresponding statement holds in $y$. The mirror images of the qubits fill the infinite lattice, and the continued pattern takes equal values on a qubit and on its images. The sum of $g_{ij} c_{\mathbf{k},j}$ over $j$ is therefore the sum of $g(x_i - x, y_i - y)\, c_{\mathbf{k}}(x, y)$ over all sites of the infinite lattice. Since the kernel is even in each coordinate, this sum equals $c_{\mathbf{k},i}$ times the sum of equation (23). $\square$

The first statement links the transfer function to the single-site echoes. The uniform pattern has $T(0) = \chi_F/(nt^2)$, the retained fraction of Section V C, whereas the mean over all patterns is the mean curvature of the single-site echoes relative to its free-spin value. On the 20-qubit grid this mean falls from 0.72 at $t = 0.6$ to 0.17 at $t = 2$ while $T(0)$ changes from 0.99 to 0.88, so that the 19 other patterns average 0.71 and 0.13 (compare main-text Fig. 3C). We remark that the bound of one only applies to the mean, and a single pattern can exceed it when the generators of different qubits are correlated.

The second statement identifies the transfer function with the Fourier transform of the kernel, whose normalized form is the point-spread function of the single-site echo protocol (Section III D). An imaging system obeys this relation between its transfer function and its point-spread function [43]. The kernel extends over the light cone, so that $T$ falls from $T(0)$ at wavevectors of about the inverse of the radius $v_B t$. On the open grids of the

experiment $g_{ij}$ has the mirror form only approximately, and the cross terms of equation (22) remain.

Finally we relate the transfer function to the precision of an image. The return probability depends on $\delta$ through $\delta - \delta^*$, so that a shot provides the information of equation (7) about $\delta^*$. We write this information as $4\chi(c_{\mathbf{k}})\,\eta$, where the factor $\eta \leq 1$ depends on $\chi(c_{\mathbf{k}})(\delta - \delta^*)^2$ and on the maximum of $P_0$. For probe patterns that diagonalize $g_{ij}$, $N$ shots with a given $\eta$ yield an estimate $\hat{b}_{\mathbf{k}}$ of the coefficient $b_{\mathbf{k}} = \delta^*_{\mathbf{k}}/2$ with a variance of at least

$$\mathrm{Var}(\hat{b}_{\mathbf{k}}) \geq \frac{1}{16N\eta\, t^2\, T(\mathbf{k}) \sum_i c_{\mathbf{k},i}^2}. \tag{24}$$

For $\eta = 1$ the right-hand side is the inverse of $N$ times the quantum Fisher information $16\chi(c_{\mathbf{k}})$ of the echo state about $b_{\mathbf{k}}$. At equal $\eta$ the number of shots required for a given precision of a coefficient is $1/T(\mathbf{k})$ times that of free spins, as stated in the main text.

### E. Bounds for the entanglement witness

Section III E compares two quantities derived from the measured curve $P_0(\theta)$ with the largest values of $F_\theta$ for states of limited entanglement. Here we derive the two lower bounds and state the assumption on the noise under which the measured curve provides them.

Let $\rho$ be the state of the processor after the forward half, with eigenvalues $q_\alpha$ and eigenvectors $|\alpha\rangle$, and let $\rho_\theta = e^{-i\theta K} \rho\, e^{i\theta K}$ with the generator $K$ of Section III E. The quantum Fisher information of $\rho$ about $\theta$ is [26]

$$F_\theta[\rho] = 2 \sum_{\alpha,\beta} \frac{(q_\alpha - q_\beta)^2}{q_\alpha + q_\beta} \, |\langle \alpha | K | \beta \rangle|^2, \tag{25}$$

where the sum runs over the pairs with $q_\alpha + q_\beta > 0$.

**Proposition 5** (Bounds from the overlap)**.** *Let $\mathcal{C} = -2\,\partial_\theta^2 \,\mathrm{Tr}[\rho\rho_\theta]$ at $\theta = 0$. Then*

$$F_\theta[\rho] \geq \mathcal{C} \qquad \textit{and} \qquad F_\theta[\rho] \geq \frac{\mathcal{C}}{\sqrt{2\,\mathrm{Tr}\rho^2}}. \tag{26}$$

*Proof.* Differentiating the overlap twice gives $\mathcal{C} = 4\,\mathrm{Tr}[\rho^2 K^2] - 4\,\mathrm{Tr}[\rho K \rho K] = 2\sum_{\alpha,\beta} (q_\alpha - q_\beta)^2 \, |\langle \alpha | K | \beta \rangle|^2$. The terms with $\alpha = \beta$ vanish in this sum and in equation (25). For $\alpha \neq \beta$ we have $q_\alpha + q_\beta \leq 1$, which yields the first bound [18, 44]. The second follows from $(q_\alpha + q_\beta)^2 \leq 2(q_\alpha^2 + q_\beta^2) \leq 2\,\mathrm{Tr}\rho^2$. $\square$

For a pure state the first bound is exact and $\mathcal{C} = 4\,\mathrm{Var}(K)$. The second bound is tighter for $\mathrm{Tr}\rho^2 < 1/2$. We use the raw and purity-corrected echo curvatures to estimate lower bounds on the noisy forward state's QFI within the depolarizing model. The measured return probability is $P_0(\theta) = \mathrm{Tr}[\Pi\rho_\theta]$, where $\Pi$ describes the return measurement including errors in the backward evolution. Matched Pauli error channels after each forward step and before its inverse give $\Pi = \rho$ [18]. The echo then measures the overlap of the forward state with its rotated copy. Its peak gives the purity and its curvature gives $\mathcal{C}$, providing the two bounds in equation (26). In our simulations with depolarizing errors after each step in both halves, the different ordering makes $\Pi \neq \rho$ and slightly raises the curvature above the symmetric-overlap value. Both curvature-based estimates remain below the QFI computed directly for the noisy forward state.

We can then infer an entanglement depth of at least $w+1$ when a QFI lower bound exceeds the limit for states built from groups of at most $w$ qubits. A $w$-producible state is a mixture of products of such groups. For the generator $K$, the QFI adds over independent groups, and each group contributes at most the square of its number of qubits. The largest sum follows from forming as many groups of $w$ qubits as possible and placing the remaining qubits in one group. Convexity extends this limit to mixtures, giving $F_\theta \leq \lfloor n/w \rfloor w^2 + (n - \lfloor n/w \rfloor w)^2$ [16, 17].

## VI. SUPPLEMENTARY VIDEOS

Here we give the captions for the supplementary videos. Both videos use measurements corrected for state-preparation and readout errors, and times are given in units of $1/J$.

**Supplementary Video 1. Scrambling and recovery of a checkerboard image on 105 qubits.** The video shows the site-resolved $\langle Z_i \rangle$ measurements of main-text Fig. 1B during forward evolution to $t = 1.6$ and the subsequent reversal. Each backward frame appears below the forward frame that it would reproduce under ideal reversal.

**Supplementary Video 2. Checkerboard contrast, single-qubit purity, and local QFI on 105 qubits.** The upper row shows $\langle Z_i \rangle$, the purity of each qubit, and its local QFI for a uniform field during forward evolution to $t = 2$ and the subsequent reversal. The local QFI is normalized to its free-spin value, with values above one shown at the top of the color scale. The lower row shows the initial checkerboard and purity at $t = 0$ and the local QFI at $t = 0.2$, the first forward step for which this normalization is defined.

## VII. TABLE OF SYMBOLS USED IN TEXT

We summarize the notation used in this work in Tables II and III.

TABLE II. **Symbols of the main text, Methods and Supplementary Information.** Model, circuit and echo protocols.

| Symbol | Meaning |
| --- | --- |
| *Model and circuit* | |
| $n$ | Number of qubits of a grid |
| $J$ | Coupling strength. Fields are quoted in units of $J$ and times in units of $1/J$ |
| $h$ | Transverse field, equal to $3J$ unless stated otherwise |
| $h_i$ | Field on qubit $i$ where the fields differ between qubits |
| $\delta_i$ | Independently tunable offset to the transverse field on qubit $i$ |
| $X_i$, $Y_i$, $Z_i$ | Pauli operators of qubit $i$ |
| $\sigma$, $\boldsymbol{\sigma}_i$ | A Pauli operator and the vector of the Pauli operators of qubit $i$ |
| $H(h)$ | Hamiltonian of the transverse-field Ising model |
| $\Delta t$ | Duration of one step of the circuit, $0.2/J$ |
| $n_s$ | Number of steps of an evolution |
| $t$ | Evolution time, $n_s \Delta t$ |
| $S$, $S_m$ | One step of the circuit of Methods and step $m$ of a general circuit |
| $\mathrm{CPHASE}_{ij}$ | Controlled-phase gate on qubits $i$ and $j$, which multiplies their state $\lvert 11\rangle$ by a phase factor |
| $U(h)$ | Forward evolution, $S^{n_s}$ for the circuit of Methods |
| $W_m$, $Q_m$ | Layer of gates of step $m$ and part of a circuit that follows the field rotations of step $m$ |
| $\lvert\psi_0\rangle$, $\lvert\psi(h)\rangle$ | Initial state, $\lvert 0\rangle^{\otimes n}$ in the experiment, and forward state $U(h)\lvert\psi_0\rangle$ |
| $M$, $M_m$ | Total transverse magnetization $\sum_i X_i$ and this operator at the field layer of step $m$ |
| $H_0$ | Part of a Hamiltonian that does not depend on $h$, $H(h) = H_0 - hM$ |
| $d(i,j)$ | Distance between qubits $i$ and $j$ in sites, the number of couplers on the shortest path |
| $R$, $n_R$ | Set of qubits and its number of qubits |
| $R_i$ | Set of qubits within $n_s$ sites of qubit $i$ |
| $v_B$ | Butterfly velocity |
| $z_i$ | Number of neighbors of qubit $i$ |
| $\sigma_i^{\pm}$ | Operators that raise and lower the eigenvalue of $X_i$, $(Z_i \mp iY_i)/2$ |
| $V_0$, $V_{\pm}$ | Parts of the couplings that conserve $M$ and that change it by $\pm 4$ |
| $\tilde{M}$ | Magnetization dressed to second order in $J/h$ |
| *Echo protocols* | |
| $\delta$ | Field offset of an echo, added in the backward evolution and, in the butterfly echo, in both halves |
| $P_0(\delta)$ | Return probability to $\lvert 0\rangle^{\otimes n}$ for the specified echo |
| $\chi_F$ | Fidelity susceptibility, defined by $P_0(\delta) = 1 - \chi_F \delta^2$ at small $\delta$ in the global echo protocol |
| $\chi(R)$ | Corresponding curvature of the echo with the offset on the qubits of $R$ |
| $\chi_{\mathrm{center}}$ | Curvature of the single-site echo on the center qubit |
| $\hat{\chi}$, $\hat{\chi}_F$ | Fitted curvature of a sweep and its extrapolation to zero noise for the global echo protocol |
| $\lambda$, $\lambda_2$ | Noise amplification factor and its second value in the extrapolation |
| $f$, $L$ | Fraction of the layers that are folded, $\lambda = 1 + 2f$, and a layer, which the folding replaces by $LL^{\dagger}L$ |
| $B$, $a$, $\phi_B$ | Butterfly rotation, butterfly site and rotation angle |
| $\lvert\psi_B\rangle$ | State prepared by the butterfly echo, $U^{\dagger} B\, U\lvert\psi_0\rangle$ |
| $s$, $p$ | Relative slope in $\delta$ and noiseless value $P_0(0)$ for the butterfly echo |
| $N_B$ | Number of qubits within $n_s$ sites of the butterfly site |

TABLE III. **Symbols, continued.** Fisher information, imaging and entanglement witness.

| Symbol | Meaning |
| --- | --- |
| *Fisher information* | |
| $N$ | Number of shots |
| $\Delta h$ | Standard deviation of an unbiased estimator of $h$ |
| $F$ | Fisher information per shot of a measurement |
| $F_B(\delta)$ | Fisher information per shot about $\delta$ from the return probability of the butterfly echo |
| $F_Q$ | Quantum Fisher information. Without an argument, that of $\lvert\psi(h)\rangle$ about $h$, equal to $4\chi_F$ |
| $G$, $G_i$ | Generators of the dependence of $U$ on the uniform field and on the field of qubit $i$ |
| $g_{ij}$ | Covariance of $G_i$ and $G_j$ in $\lvert\psi(h)\rangle$, a quarter of the quantum Fisher information matrix of the site fields |
| $\Gamma$, $\tau$ | Autocorrelation of $M$ or $X_i$ between two field layers or two times and their time difference |
| $u$ | Time variable of continuous-time evolution |
| $\gamma_i$ | Contribution of qubit $i$ to $\chi_F$, $\sum_j g_{ij}$ |
| $\kappa(t)$ | Coefficient of the expansion $\chi_F/(nt^2) = 1 - (J/h)^2\kappa(t)$ |
| $\Phi(u)$ | Correlation of $M$ with $[V_+, V_-]/J^2$ under the exchange dynamics |
| $\eta$ | Fisher information per shot of the return probability about $\delta^*$, divided by $4\chi(\mathbf{c})$ |
| $\rho_i$, $\mathbf{r}_i$ | Reduced state and Bloch vector of qubit $i$ |
| $F_i$ | Local QFI, the quantum Fisher information of $\rho_i$ about a uniform field |
| $O$ | Observable composed of one- and two-qubit terms |
| $v_{\mathrm{LR}}$, $N_{\mathrm{LR}}$ | Lieb–Robinson velocity and number of qubits within $v_{\mathrm{LR}}t$ sites of the butterfly site |
| $\xi$, $\mu$ | Constants of the Lieb–Robinson bound |
| $\epsilon$ | Contribution of the qubits beyond $v_{\mathrm{LR}}t$ sites to the bound for continuous-time evolution |
| *Field recovery and imaging* | |
| $\mathbf{b}$, $b_i$ | Static field pattern and its value on qubit $i$ |
| $b_{\mathrm{I}}$, $b_{\mathrm{II}}$ | Static fields on the blocks I and II of the blind experiment |
| $\mathbf{c}$, $c_i$, $c_{\mathbf{k}}$ | Spatial probe pattern, its component on qubit $i$ and the cosine pattern of wavevector $\mathbf{k}$ |
| $\chi(\mathbf{c})$, $\chi(c, c')$ | Curvature of the echo with the pattern $c_i$ and the bilinear form $\sum_{i,j} c_i g_{ij} c'_j$ |
| $b_{\mathbf{k}}$ | Coefficient of the static field along the pattern $c_{\mathbf{k}}$ |
| $(x_i, y_i)$, $L_x$, $L_y$ | Integer coordinates of qubit $i$ and numbers of columns and rows of a grid |
| $g(x, y)$ | Kernel of $g_{ij}$ as a function of the separation of two qubits |
| $\mathbf{k} = (k_x, k_y)$ | Wavevector of a cosine pattern, with $k_x$ and $k_y$ multiples of $\pi/L_x$ and $\pi/L_y$ |
| $k$ | Component of $\mathbf{k}$ along the long axis of the 50-qubit grid |
| $\delta^*$ | Offset at which $P_0$ is maximal |
| $\delta^*_{\mathbf{k}}$ | Field-induced shift of the $P_0$ peak for the probe pattern $c_{\mathbf{k}}$ |
| $T(\mathbf{k})$ | Transfer function |
| $\hat{b}$ | Reconstructed field |
| *Checkerboard image and entanglement witness* | |
| $n_f$, $n_b$ | Numbers of forward and backward steps of a frame of the checkerboard image |
| $\delta_{\mathrm{f}}$, $\delta_{\mathrm{f},0}$ | Uniform field offset applied only during the forward steps and its magnitude |
| $p_{0,i}$, $p_{1,i}$ | Probabilities of an incorrect readout of qubit $i$ prepared in $\lvert 0\rangle$ and in $\lvert 1\rangle$ |
| $\theta$, $\mathbf{e}_i$, $K$ | Angle, axes and generator of the rotation applied between the two halves of the echo |
| $F_\theta$ | Quantum Fisher information of a state about $\theta$. Without an argument, that of $\lvert\psi(h)\rangle$ |
| $P_{\max}$ | Maximum of the return probability in a sweep of $\theta$ |
| $\rho$, $\rho_\theta$ | State of the processor after the forward half and this state rotated by $\theta$ |
| $q_\alpha$, $\lvert\alpha\rangle$ | Eigenvalues and eigenvectors of $\rho$ |
| $\mathcal{C}$ | Second derivative of the overlap $\mathrm{Tr}[\rho\rho_\theta]$ at $\theta = 0$, multiplied by $-2$ |
| $\Pi$ | Operator of the backward half with its errors and the final projection |
| $w$ | Largest number of qubits entangled with each other in a $w$-producible state |



\end{document}